\pdfoutput=1
\documentclass[acmsmall,screen,nonacm]{acmart}
\setcopyright{none}

\usepackage{amsmath}
\usepackage{mathtools}
\usepackage{braket}
\usepackage{xcolor}
\usepackage{pifont}
\newcommand{\cmark}{\textcolor{green!45!black}{\ding{51}}}
\newcommand{\xmark}{\textcolor{red!80!black}{\ding{55}}}

\usepackage{balance}
\usepackage{tikz}
\usepackage{wrapfig}
\usetikzlibrary{arrows.meta,positioning,quantikz2}

\newtheorem{theorem}{Theorem}[section]
\newtheorem{lemma}[theorem]{Lemma}

\theoremstyle{definition}

\theoremstyle{remark}

\DeclareMathOperator{\CX}{CX}

\newcommand{\INC}{\mathrm{INC}}
\newcommand{\INCt}{\widetilde{\mathrm{INC}}}
\newcommand{\PHASEUP}{\mathrm{PHASEUP}}
\newcommand{\STAIR}{\mathrm{STAIR}}
\newcommand{\RIPPLE}{\mathrm{RIPPLE}}
\newcommand{\TOGGLE}{\mathrm{TOGGLE}}
\newcommand{\LOWINC}{\mathrm{LOWINC}}
\newcommand{\CARRY}{\mathrm{CARRY}}
\newcommand{\RETURN}{\mathrm{RETURN}}
\newcommand{\RTOF}{\mathrm{RTOF}}
\newcommand{\RTOFE}{\mathrm{RTOF}_{\mathrm{end}}}
\newcommand{\ADD}{\mathrm{ADD}}
\newcommand{\AND}{\mathrm{AND}}

\title[Line Connectivity Is All You Need]{Line Connectivity Is All You Need to Compile Quantum Conditionals}
\author{John Zhuoyang Ye}
\affiliation{%
  \institution{University of California, Los Angeles}
  \city{Los Angeles}
  \state{CA}
  \country{USA}}
\email{yezhuoyang@cs.ucla.edu}
\author{Jens Palsberg}
\affiliation{%
  \institution{University of California, Los Angeles}
  \city{Los Angeles}
  \state{CA}
  \country{USA}}
\email{palsberg@cs.ucla.edu}
\begin{document}
\begin{abstract}

Quantum conditionals (multi-controlled X gates) are widely used in
quantum algorithms, but restricted qubit connectivity makes their
compilation costly. Previously known circuits without helper qubits
either require quadratically many CNOTs on a line or achieve a linear
CNOT count only with unrestricted connectivity. We overcome this
limitation with an exact $N$-qubit conditional using at most
$66(N-1)$ CNOTs, all between adjacent qubits on a line, and no helper
qubits. It runs on any path of $N$ qubits without routing. It also
needs fewer T gates than the state of the art: at most $36(N-1)$
T gates and $4N-1$ rotations, where the linear-size scheme of Huang
and Palsberg~\cite{huang2024conditional} uses about $100N$ T gates.
With one clean helper qubit, we give a line circuit with $10n-12$
CNOTs for $n$ controls. We formalize the correctness and resource
bounds of both circuits in Lean 4.
Compared with the best quadratic scheme placed on a line by hand, our
circuit
uses $1.8\times$ fewer CNOTs on geometric mean over 8--33 qubits,
reaching $3.0\times$ at 33 qubits. Against the best of four existing
schemes after compilation, the geometric-mean reductions are $2.6\times$
on a line, $2.7\times$ on a heavy-hex lattice, and $2.1\times$
on a square grid. These savings extend to Grover's search and
quantum walks, and the estimated T count after rotation synthesis is
$2.1\times$ below the best existing scheme. We also show that our
scheme works better than the baselines on real IBM quantum hardware.
On four processors, it achieves a higher fidelity than the scheme of
Huang and Palsberg for conditionals on 4 to 6 qubits, Grover's
search, a qubitization step, and table lookup: for example, $0.45$
against $0.09$ for Grover's search on five qubits, $0.74$ against
$0.56$ for qubitization, and $0.51$ against $0.30$ for table lookup.
It is also ahead of the scheme of da Silva and
Park~\cite{dasilva2022linear} on Grover's search, qubitization, and
table lookup.
\end{abstract}
\ccsdesc[500]{Theory of computation~Quantum computation theory}
\ccsdesc[500]{Software and its engineering~Formal software verification}
\keywords{quantum conditionals, multi-controlled gates, Toffoli gate, circuit synthesis, line connectivity, linear nearest-neighbor layout}
\maketitle
\raggedbottom

\section{Introduction}

Quantum algorithms offer speedups for factoring~\cite{shor1997},
search~\cite{grover1997}, and simulating quantum
systems~\cite{babbush2018spectra,childs2021trotter}.
A common building block in these algorithms is the
\emph{quantum conditional}, also called a multi-controlled X gate,
which flips a target qubit if and
only if all control qubits are one. With two controls, this
is the Toffoli gate, used in quantum
adders~\cite{cuccaro2004ripple} and hence in the modular
arithmetic of Shor's algorithm. Grover's search uses two
$N$-qubit conditionals per iteration, while oracles for
Hubbard-model simulation use conditionals to select
terms~\cite{babbush2018spectra}. For example, a 15-qubit instance of
Grover's search uses 284 conditionals, whose implementations account for
all of its CNOTs.

Two factors make CNOT gates expensive on current quantum hardware.
First, two-qubit operations are less accurate and slower than
single-qubit rotations. Reported native-gate error rates illustrate
the difference: $0.33\%$ for CZ gates versus $0.035\%$ for
single-qubit gates on Google's Willow~\cite{willow2024spec}, about
nine times higher, and $0.079\%$ versus $0.0025\%$ on Quantinuum's
Helios~\cite{ransford2026helios}, about thirty times higher.
We therefore use the \emph{CNOT count} as our primary measure of
circuit cost, and examine T-gate cost separately in
Section~\ref{sec:t-complexity}.

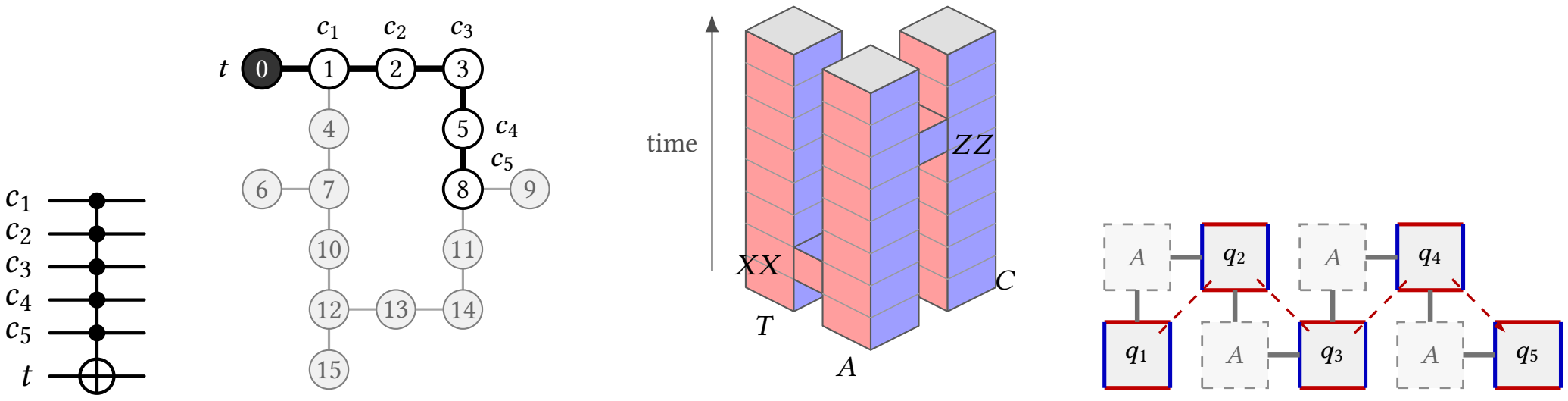
\begin{figure*}[t]
  \centering
  \begin{minipage}[b]{0.12\textwidth}
    \centering
    \small
    \begin{quantikz}[row sep=0.14cm, column sep=0.25cm]
      \lstick{$c_1$} & \ctrl{1} & \\
      \lstick{$c_2$} & \ctrl{1} & \\
      \lstick{$c_3$} & \ctrl{1} & \\
      \lstick{$c_4$} & \ctrl{1} & \\
      \lstick{$c_5$} & \ctrl{1} & \\
      \lstick{$t$}   & \targ{}  &
    \end{quantikz}\par\smallskip
    (a) $C^5X$
  \end{minipage}\hfill
  \begin{minipage}[b]{0.24\textwidth}
    \centering
    \begin{tikzpicture}[x=0.78cm,y=0.70cm,
      qubit/.style={circle,draw=black!50,fill=black!6,text=black!60,
        minimum size=0.34cm,inner sep=0pt,line width=0.4pt,font=\scriptsize},
      path qubit/.style={qubit,draw=black,fill=white,text=black,line width=0.7pt},
      target qubit/.style={qubit,draw=black,fill=black!80,text=white,line width=0.7pt}]
      \foreach \q/\x/\y in {0/0/3.30,1/0.75/3.30,2/1.50/3.30,
        3/2.25/3.30,4/0.75/2.55,5/2.25/2.55,6/0/1.80,
        7/0.75/1.80,8/2.25/1.80,9/3.00/1.80,10/0.75/1.05,
        11/2.25/1.05,12/0.75/0.30,13/1.50/0.30,
        14/2.25/0.30,15/0.75/-0.45}
        \coordinate (q\q) at (\x,\y);
      \foreach \a/\b in {0/1,1/2,1/4,2/3,3/5,4/7,5/8,6/7,
        7/10,8/9,8/11,10/12,11/14,12/13,12/15,13/14}
        \draw[black!35,line width=0.6pt] (q\a) -- (q\b);
      \foreach \a/\b in {0/1,1/2,2/3,3/5,5/8}
        \draw[black,line width=1.6pt] (q\a) -- (q\b);
      \foreach \q in {0,...,15}
        \node[qubit] at (q\q) {\q};
      \foreach \q in {1,2,3,5,8}
        \node[path qubit] at (q\q) {\q};
      \node[target qubit] at (q0) {0};
      \node[font=\scriptsize,anchor=east] at (-0.2,3.30) {$t$};
      \node[font=\scriptsize,anchor=south] at (0.75,3.5) {$c_1$};
      \node[font=\scriptsize,anchor=south] at (1.5,3.5) {$c_2$};
      \node[font=\scriptsize,anchor=south] at (2.25,3.5) {$c_3$};
      \node[font=\scriptsize,anchor=west] at (2.45,2.55) {$c_4$};
      \node[font=\scriptsize,anchor=south west] at (2.4,1.85) {$c_5$};
    \end{tikzpicture}\par\smallskip
    (b) IBM Guadalupe
  \end{minipage}\hfill
  \begin{minipage}[b]{0.31\textwidth}
    \centering
    
% Spacetime (pipe) diagram of a lattice-surgery CNOT in the red/blue cuboid
% style, viewed from the front right. Target T and control C sit at opposite
% corners of a 2x2 block of square patches, ancilla A at the corner adjacent
% to both. Time runs upward; XX merge of A with T first (along x), then ZZ
% merge of A with C (along y). Depth increases with y - x, so A is nearest.
\begin{tikzpicture}[x={(0.42cm,-0.21cm)}, y={(0.42cm,0.21cm)}, z={(0cm,0.28cm)},
  line join=round, line cap=round]
  \colorlet{zbl}{red!38}
  \colorlet{xbl}{blue!38}
  % column: x0 x1 y0 y1 z0 z1; visible faces are y=y0 (red), x=x1 (blue), top
  \newcommand{\column}[6]{%
    \fill[zbl,draw=black!65,line width=0.4pt]
      (#1,#3,#5)--(#2,#3,#5)--(#2,#3,#6)--(#1,#3,#6)--cycle;
    \fill[xbl,draw=black!65,line width=0.4pt]
      (#2,#3,#5)--(#2,#4,#5)--(#2,#4,#6)--(#2,#3,#6)--cycle;
    \fill[black!12,draw=black!65,line width=0.4pt]
      (#1,#3,#6)--(#2,#3,#6)--(#2,#4,#6)--(#1,#4,#6)--cycle;
    \foreach \k in {1,...,7}
      \draw[black!40,line width=0.3pt] (#1,#3,\k)--(#2,#3,\k) (#2,#3,\k)--(#2,#4,\k);}
  % back corners first: control (back right) and target (back left)
  \column{1.6}{2.6}{1.6}{2.6}{0}{8}
  \column{0}{1}{0}{1}{0}{8}
  % ZZ bar from the back face of A to the front face of C
  \fill[xbl,draw=black!65,line width=0.4pt]
    (2.6,1,5)--(2.6,1.6,5)--(2.6,1.6,6)--(2.6,1,6)--cycle;
  \fill[zbl,draw=black!65,line width=0.4pt]
    (1.6,1,6)--(2.6,1,6)--(2.6,1.6,6)--(1.6,1.6,6)--cycle;
  % XX bar from the right face of T to the left face of A
  \fill[zbl,draw=black!65,line width=0.4pt]
    (1,0,1)--(1.6,0,1)--(1.6,0,2)--(1,0,2)--cycle;
  \fill[xbl,draw=black!65,line width=0.4pt]
    (1,0,2)--(1.6,0,2)--(1.6,1,2)--(1,1,2)--cycle;
  % ancilla column last: it is nearest the viewer and overlaps T and the bar
  \column{1.6}{2.6}{0}{1}{0}{8}
  \draw[-{Latex[length=1.6mm]},black!70] (-0.7,0,0) -- (-0.7,0,8)
    node[midway,left,font=\scriptsize] {time};
  \node[font=\scriptsize,anchor=north] at (0.4,0,-0.15) {$T$};
  \node[font=\scriptsize,anchor=north] at (2.1,0,-0.15) {$A$};
  \node[font=\scriptsize,anchor=west] at (2.7,2.2,0.6) {$C$};
  \node[font=\scriptsize,anchor=east] at (1.05,0,1.5) {$XX$};
  \node[font=\scriptsize,anchor=west] at (2.7,1.3,5.5) {$ZZ$};
\end{tikzpicture}
\par\smallskip
    (c) Lattice-surgery CNOT
  \end{minipage}\hfill
  \begin{minipage}[b]{0.30\textwidth}
    \centering
    \resizebox{\linewidth}{!}{
% A 2x5 layout of surface-code patches. Data qubits zig-zag between the two
% rows; each consecutive pair occupies opposite corners of a local 2x2 block
% whose adjacent corner holds the ancilla patch that connects them.
\begin{tikzpicture}[x=1cm,y=1cm]
  \newcommand{\datapatch}[3]{%
    \fill[black!6] (#1,#2) rectangle ++(0.66,0.66);
    \draw[red!75!black,line width=1.1pt] (#1,#2) -- ++(0.66,0)
      (#1,#2+0.66) -- ++(0.66,0);
    \draw[blue!75!black,line width=1.1pt] (#1,#2) -- ++(0,0.66)
      (#1+0.66,#2) -- ++(0,0.66);
    \node[font=\scriptsize] at (#1+0.33,#2+0.33) {#3};}
  \newcommand{\ancpatch}[2]{%
    \fill[black!3] (#1,#2) rectangle ++(0.66,0.66);
    \draw[black!45,dashed,line width=0.6pt] (#1,#2) rectangle ++(0.66,0.66);
    \node[font=\scriptsize,text=black!60] at (#1+0.33,#2+0.33) {$A$};}
  % data qubits: q1,q3,q5 in the bottom row, q2,q4 in the top row
  \datapatch{0}{0}{$q_1$}
  \datapatch{0.98}{0.98}{$q_2$}
  \datapatch{1.96}{0}{$q_3$}
  \datapatch{2.94}{0.98}{$q_4$}
  \datapatch{3.92}{0}{$q_5$}
  % ancilla patches at the adjacent corner of each local 2x2 block
  \ancpatch{0}{0.98}
  \ancpatch{0.98}{0}
  \ancpatch{1.96}{0.98}
  \ancpatch{2.94}{0}
  % merges: vertical between a data patch and the ancilla above or below it,
  % horizontal between that ancilla and the next data patch
  \foreach \x/\y in {0.33/0.66,1.31/0.66,2.29/0.66,3.27/0.66}
    \draw[black!55,line width=1.4pt] (\x,\y) -- ++(0,0.32);
  \foreach \x/\y in {0.66/1.31,1.64/0.33,2.62/1.31,3.60/0.33}
    \draw[black!55,line width=1.4pt] (\x,\y) -- ++(0.32,0);
  % the zig-zag order of the data qubits
  \draw[red!70!black,dashed,line width=0.7pt,-{Latex[length=1.3mm]}]
    (0.55,0.55) -- (1.09,1.09) (1.53,1.09) -- (2.07,0.55)
    (2.51,0.55) -- (3.05,1.09) (3.49,1.09) -- (4.03,0.55);
\end{tikzpicture}
}\par\smallskip
    (d) Zig-zag layout of patches
  \end{minipage}
  \caption{Layout constraints at the physical level, for (a) a
  conditional with five controls on (b) the coupling graph of IBM
  Guadalupe~\cite{ibmGuadalupeConfiguration}, and at the logical level,
  for (c) a CNOT by lattice surgery in (d) a two-row layout of
  surface-code patches.}
  \label{fig:conditional-mapping}
  \Description{Four panels. A six-qubit circuit with five controls and one
  target. The sixteen-qubit Guadalupe coupling graph with a highlighted
  path. A three-dimensional pipe diagram of three vertical red and blue
  columns at three corners of a square, the front two joined by a low
  bar and the right two by a high bar, representing a lattice-surgery
  CNOT through an ancilla patch, and a two-row, five-column layout of
  square patches in which five data patches zig-zag between the rows
  and four dashed ancilla patches connect consecutive pairs.}
\end{figure*}

Second, hardware connectivity restricts which pairs of qubits can
interact directly. Superconducting devices have fixed, sparse
coupling graphs, in which each qubit is connected only to a few
nearby qubits (Figure~\ref{fig:conditional-mapping}(b)).
Trapped-ion and neutral-atom devices can move
qubits~\cite{pino2021qccd,bluvstein2024logical}, but transport
takes time and can cause heating, making distant interactions
more expensive than local ones. This constraint persists after
error correction: in lattice surgery, a logical CNOT merges and
splits the patches of its target $T$ and its control $C$ through an
ancilla patch
$A$~\cite{horsman2012lattice,litinski2019game}
(Figure~\ref{fig:conditional-mapping}(c), where time runs upward).
Interactions between logical qubits are therefore also local: on a
two-row layout, the data patches form a zig-zag line in which only
consecutive patches interact
(Figure~\ref{fig:conditional-mapping}(d)).

% Coupling graph: all 16 qubits and couplings of IBM Guadalupe, from the
% archived configuration distributed with Qiskit IBM Runtime (schematic geometry):
% https://raw.githubusercontent.com/Qiskit/qiskit-ibm-runtime/main/
% qiskit_ibm_runtime/fake_provider/backends/guadalupe/conf_guadalupe.json

\begin{figure}[t]
  \centering
  \begin{minipage}[b]{0.47\linewidth}
    \centering
    \resizebox{\linewidth}{!}{%
    \begin{quantikz}[row sep=0.22cm, column sep=0.08cm]
      \lstick{$A$} & \qw      & \qw      & \qw              & \ctrl[style={color=orange!85!black},wire style={draw=orange!85!black}]{2} & \qw       & \qw      & \qw              & \ctrl[style={color=orange!85!black},wire style={draw=orange!85!black}]{2} & \qw       & \qw      & \ctrl{1} & \gate{P}         & \ctrl{1} & \qw \\
      \lstick{$B$} & \qw      & \ctrl{1} & \qw              & \qw     & \qw       & \ctrl{1} & \qw              & \qw     & \gate{P} & \qw      & \targ{}  & \gate{P^\dagger} & \targ{}  & \qw \\
      \lstick{$C$} & \gate{H} & \targ{}  & \gate{P^\dagger} & \targ[style={color=orange!85!black}]{} & \gate{P} & \targ{}  & \gate{P^\dagger} & \targ[style={color=orange!85!black}]{} & \gate{P} & \gate{H} & \qw      & \qw              & \qw      & \qw
    \end{quantikz}}\par\smallskip
    {\small (a) All pairs connected: six CNOTs}
  \end{minipage}\hfill
  \begin{minipage}[b]{0.51\linewidth}
    \centering
    \resizebox{\linewidth}{!}{%
    \begin{quantikz}[row sep=0.22cm, column sep=0.08cm]
      \lstick{$A$} & \qw      & \gate{P} & \ctrl{1} & \qw              & \qw       & \qw      & \ctrl{1} & \qw       & \qw              & \ctrl{1} & \qw       & \qw              & \ctrl{1} & \qw       & \qw      & \qw \\
      \lstick{$B$} & \qw      & \gate{P} & \targ{}  & \gate{P^\dagger} & \ctrl{1}  & \qw      & \targ{}  & \ctrl{1}  & \qw              & \targ{}  & \ctrl{1}  & \qw              & \targ{}  & \ctrl{1}  & \qw      & \qw \\
      \lstick{$C$} & \gate{H} & \gate{P} & \qw      & \qw              & \targ{}   & \gate{P} & \qw      & \targ{}   & \gate{P^\dagger} & \qw      & \targ{}   & \gate{P^\dagger} & \qw      & \targ{}   & \gate{H} & \qw
    \end{quantikz}}\par\smallskip
    {\small (b) On a line: eight CNOTs}
  \end{minipage}
  \caption{Two exact implementations of the Toffoli gate with target
  $C$: (a) the standard circuit with six CNOTs, two of which (orange)
  join the non-adjacent qubits $A$ and $C$, and (b) a circuit with
  eight CNOTs on the line $A$--$B$--$C$.}
  \label{fig:toffoli-motivation}
  \Description{Two three-qubit circuits side by side, with control
  qubits A and B and target qubit C. The first uses six CNOTs, two of
  which are orange connections between the nonadjacent qubits A and C.
  The second uses eight CNOTs that alternate between A to B and B to C,
  so it is valid on a line.}
\end{figure}
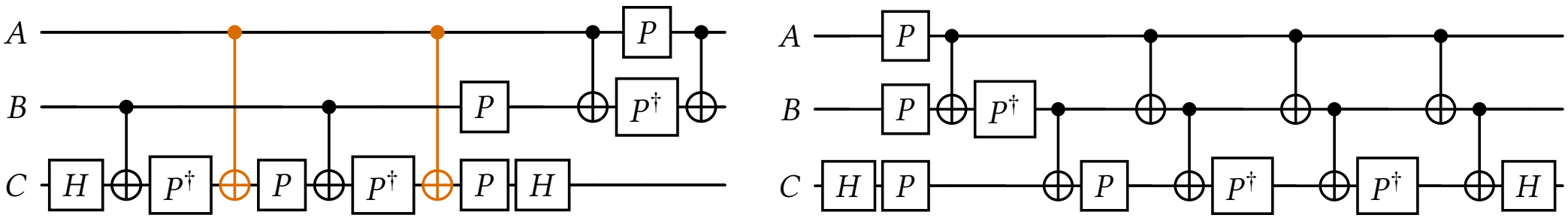

Connectivity constraints complicate circuit compilation, since
standard circuit decompositions often assume that arbitrary pairs
of qubits can interact. The Toffoli gate illustrates the problem.
Its standard decomposition uses six CNOTs
(Figure~\ref{fig:toffoli-motivation}(a)), two of which act
between qubits $A$ and $C$. If the qubits are arranged on a line
$A$--$B$--$C$, these two CNOTs are not permitted. The exact
line circuit that we use as a reference has eight CNOTs
(Figure~\ref{fig:toffoli-motivation}(b) and
Section~\ref{sec:small-widths}). In both circuits, $H$ is the
Hadamard gate and $P$ is the phase gate
$\operatorname{diag}(1,e^{i\frac{\pi}{4}})$.

This example suggests that restricted connectivity increases
CNOT count, and that the cost may grow with the number of
controls. Existing constructions appear to support this intuition.
Without helper qubits, known circuits designed for a line use
quadratically many CNOTs~\cite{saeedi2013linear,arsoski2024qft},
whereas the helper-free constructions with a linear CNOT count assume
unrestricted connectivity. For example, the scheme of Huang and Palsberg
uses about $124N$ CNOTs for $N$ qubits~\cite{huang2024conditional},
but routing it onto a line roughly triples the count
(Section~\ref{sec:evaluation}).

Compiling for a restricted layout can therefore incur two costs:
the CNOTs required by the circuit itself and the additional CNOTs
introduced by routing. This raises a fundamental question:
\begin{quote}
\emph{How little connectivity does a quantum conditional require?
In particular, can we achieve a linear CNOT count using only a
line of qubits and no helper qubit?}
\end{quote}
A line, also called linear nearest-neighbor (LNN) connectivity,
is the sparsest connected layout. Our main result concerns the
setting without helper qubits, as in a search or a reflection over a
full register. With a helper qubit, a line is again enough for a
small linear count: about $12N$ CNOTs with a borrowed
qubit~\cite{zindorf2025lnn}, and $10n-12$ CNOTs for $n$ controls with
a clean one (Section~\ref{sec:helper}).

\paragraph{Our answer: line connectivity is all you need.}
The Toffoli example does not extrapolate to larger
conditionals. We construct an exact circuit for the $N$-qubit
conditional using at most $66(N-1)$ CNOTs, all between adjacent
qubits on a line, without any helper qubits
(Theorem~\ref{thm:general-construction}).
Our result has three important implications, listed as follows.

\emph{A line is sufficient for a linear-size circuit.}
Our construction uses only linearly many CNOTs, with a leading
coefficient roughly half that of Huang and Palsberg's scheme,
which assumes unrestricted connectivity.
The construction also needs fewer T gates: at most $36(N-1)$ T gates
and $4N-1$ single-qubit rotations, where Huang and Palsberg's scheme
uses about $100N$ T gates and $6N$ to $14N$ rotations. Synthesizing
our rotations to precision $\varepsilon$ gives a total T-gate
complexity of $O(N\log\frac{N}{\varepsilon})$
(Section~\ref{sec:t-complexity}), and at $\varepsilon=10^{-6}$ our
estimated T count is $2.1\times$ below the best existing scheme, on
geometric mean (Section~\ref{sec:t-evaluation}).

\begin{table}[t]
\caption{Our circuit against four existing schemes without helper
qubits and a line version of one of them: CNOT counts of the emitted
circuits (top) and savings of ours on geometric mean (bottom).}
\label{tab:summary}
\footnotesize
\setlength{\tabcolsep}{4pt}
\begin{tabular}{@{}llcl@{}}
\toprule
Scheme & Method & Line & CNOT count\\
\midrule
HP24~\cite{huang2024conditional} & rotations around an increment & \xmark & $124N-214$ ($N$ even), $132N-358$ ($N$ odd)\\
Vale~\cite{vale2024decomposition} & chain of multi-controlled $R_z$ gates & \xmark & $8N^2-32N-36$\\
dSP22~\cite{dasilva2022linear} & controlled roots of $X$ on all pairs & \xmark & $4N^2-12N+10$\\
Cirq & recursion of Barenco et al.~\cite{barenco1995elementary} & \xmark & $21N^2-120N+164$ ($N$ even), $21N^2-126N+181$ ($N$ odd)\\
dSP22 by hand & dSP22 with SWAP chains~\cite{saeedi2013linear} & \cmark & $6N^2-19N+18$ ($N\le22$)\\
Ours & increment that may add phases & \cmark & $66N-198$ ($N$ even), $66N-180$ ($N$ odd)\\
\bottomrule
\end{tabular}

\vspace{2pt}
\setlength{\tabcolsep}{5.5pt}
\begin{tabular}{@{}lrrrrrrr@{}}
\toprule
 & \multicolumn{4}{c}{One conditional, by layout} & \multicolumn{2}{c}{Programs} & \\
\cmidrule(lr){2-5}\cmidrule(lr){6-7}
Saving of ours against & unrestricted & grid & heavy-hex & line & Grover & walk & T count\\
\midrule
HP24 & $1.50\times$ & $2.86\times$ & $3.80\times$ & $4.94\times$ & $2.88\times$ & $2.40\times$ & $4.87\times$\\
Vale & $2.10\times$ & $3.49\times$ & $4.04\times$ & $4.39\times$ & $2.94\times$ & $2.50\times$ & $3.22\times$\\
dSP22 & $1.14\times$ & $2.07\times$ & $2.72\times$ & $2.64\times$ & $1.98\times$ & $1.92\times$ & $17.81\times$\\
Cirq & $5.09\times$ & $7.54\times$ & $10.70\times$ & $13.28\times$ & $7.00\times$ & $5.62\times$ & $2.43\times$\\
\midrule
Best of the four at each width & $1.14\times$ & $2.07\times$ & $2.72\times$ & $2.64\times$ & $1.98\times$ & $1.92\times$ & $2.14\times$\\
\bottomrule
\end{tabular}
\end{table}

\emph{The circuit needs only a path.}
Our circuit places minimal demands on the hardware. Between
Hadamard gates on its target, a conditional only changes the sign of
the all-ones basis state, an operation that is symmetric in all
qubits. The order of the qubits along the line is therefore arbitrary,
and any qubit can serve as the target. Consequently, our circuit runs
unchanged on any device whose coupling graph contains a path through
the $N$ qubits, without layout synthesis, routing, or SWAP gates,
and likewise on logical qubits in a lattice-surgery layout. For the
conditional of Figure~\ref{fig:conditional-mapping}(a), a compiler
only needs one path through six qubits of the device, such as
$0$--$1$--$2$--$3$--$5$--$8$ in
Figure~\ref{fig:conditional-mapping}(b), on which our exact circuit
uses $95$ CNOTs.

\emph{More connectivity does not help the existing schemes.}
We evaluate whether existing constructions can achieve comparable
CNOT counts with greater connectivity, using four existing schemes
that also require no helper qubits. The upper part of
Table~\ref{tab:summary} marks whether every CNOT of a scheme joins
neighbors on a line and gives the exact CNOT count of the emitted
circuit, for ours after local cancellations. The lower part gives the
geometric mean of each scheme's count divided by ours, for
conditionals on 8 to 33 qubits. On a
square grid and a heavy-hex lattice, our circuit uses fewer CNOTs than
every baseline at every tested width, with geometric-mean reductions
of $2.1\times$ and $2.7\times$ relative to the best baseline. On a
line, the reduction is $2.6\times$. Even with unrestricted
connectivity, our circuit uses fewer CNOTs from 17 qubits onward. Four
layout synthesizers improve the best baseline by at most $17\%$. A
hand-placed version of the best quadratic construction, following
Saeedi and Pedram~\cite{saeedi2013linear}, reduces its CNOT count by
a further $26\%$--$32\%$. Our circuit still uses fewer CNOTs at every
tested width, $3.0\times$ fewer at 33 qubits
(Section~\ref{sec:evaluation}).

Our results have limits (Section~\ref{sec:limitations}). Additional
connectivity cannot increase the minimum CNOT count, and our
comparison concerns known constructions rather than optimal circuits:
with unrestricted connectivity, the best existing scheme remains
smaller up to 16 qubits.

The key to our result is an arithmetic operation whose carry
propagation follows the structure of a line. Viewing the qubits
as a binary number, an increment advances each value to its successor,
and only the all-ones value wraps around to zero. Applying phases
before and after an increment, followed by its inverse, restores the
original number but leaves a minus sign precisely on the wraparound
input. Together with a phase correction and Hadamard gates on the
target, this implements the conditional. Importantly, the increment
need not preserve the phases of individual basis states, because any
additional phases cancel when we apply its inverse. This freedom
allows a substantially cheaper increment using only adjacent CNOTs
(Section~\ref{sec:library}).

\paragraph{Contributions.}
This paper makes three contributions:
\begin{itemize}
\item \emph{Construction.} An exact circuit for the $N$-qubit
  conditional with at most $66(N-1)$ CNOTs, all between adjacent
  qubits on a line, without helper qubits, and with at most $36(N-1)$
  T gates and $4N-1$ single-qubit rotations. Huang and Palsberg's
  construction requires $124N-214$ or $132N-358$ CNOTs with
  unrestricted connectivity. With one clean helper qubit, we give an
  exact line circuit with $10n-12$ CNOTs for $n$ controls
  (Sections~\ref{sec:library} and~\ref{sec:t-complexity}).
\item \emph{Formalization.} A Lean~4 proof of the correctness theorem,
  of the CNOT, T-gate, and rotation bounds, of the helper-qubit
  circuit, and of the four baseline circuits
  (Section~\ref{sec:verification}).
\item \emph{Evaluation.} For conditionals with 8 to 33 qubits,
  geometric-mean reductions of $2.6\times$, $2.7\times$, and
  $2.1\times$ on a line, a heavy-hex lattice, and a square grid
  relative to the best of four existing schemes, and fewer CNOTs from
  17 qubits onward under unrestricted connectivity. For complete
  programs on a line, reductions of $2.0\times$ for Grover's search and
  $1.9\times$ for quantum walks. An estimated T count $2.1\times$
  below the best existing scheme. On four IBM quantum processors, a
  higher fidelity than Huang and Palsberg's scheme for conditionals on
  4 to 6 qubits, Grover's search, qubitization, and table lookup
  (Section~\ref{sec:evaluation}).
\end{itemize}

\section{Background}\label{sec:model}
We follow the notation of Huang and
Palsberg~\cite{huang2024conditional}. We write $N$ for the total
number of qubits, consisting of $N-1$ \emph{control qubits} and one
\emph{target qubit}. The quantum conditional $C^{N-1}(X)$ applies $X$
to the target if and only if all controls are one. In particular,
$C^2(X)$ is the Toffoli gate. We name every other composite gate by a
capitalized word, as in $\CX$.

\paragraph{Gates.}
A quantum circuit denotes a unitary matrix $U$, satisfying
$U^\dagger U=UU^\dagger=I$, where $\dagger$ denotes the conjugate
transpose. We use the following single-qubit gates:
\[
 X=\begin{pmatrix}0&1\\1&0\end{pmatrix},\quad
 Z=\begin{pmatrix}1&0\\0&-1\end{pmatrix},\quad
 H=\frac1{\sqrt2}\begin{pmatrix}1&1\\1&-1\end{pmatrix},\quad
 P(\theta)=\operatorname{diag}(1,e^{i\theta}).
\]
A controlled-NOT (CNOT) gate flips its target qubit when its control
qubit is one. We write $\CX(c,t)$ for a CNOT with control $c$ and
target $t$. Circuit diagrams are read from left to right, whereas in a
matrix product $UV$, $V$ acts first.

Since $HXH=Z$, conjugating the target of $C^{N-1}(X)$ by Hadamard
gates gives
\[
 C^{N-1}(Z)=I-2\ket{1^N}\!\bra{1^N},
\]
which negates the all-ones basis state and leaves every other
basis state unchanged. For $N=3$, this is the CCZ gate $C^2(Z)$.
Unlike $C^{N-1}(X)$, the gate $C^{N-1}(Z)$ is symmetric in all its
qubits. Thus, a circuit for $C^{N-1}(Z)$ implements $C^{N-1}(X)$ with
any chosen target by applying Hadamard gates before and after that
qubit. It therefore suffices to construct $C^{N-1}(Z)$.

\paragraph{Basis states and phases.}
We establish circuit identities by examining their action on
computational basis states $\ket{x}$, where $x\in\{0,1\}^N$.
A circuit is \emph{diagonal} if it maps each basis state to itself
up to a phase:
$\ket{x}\mapsto e^{i\phi(x)}\ket{x}$.
More generally, a circuit is a \emph{permutation up to phases}
if its action has the form
$\ket{x}\mapsto e^{i\phi(x)}\ket{\pi(x)}$,
where $\pi$ is a permutation of the basis states.
Since the computational basis spans the state space, two circuits
are equal if they agree on every basis state.

\paragraph{Registers, bit order, and arithmetic.}\label{sec:arithmetic-basics}
A \emph{register} is a designated group of qubits. We interpret
an $r$-qubit basis state $\ket{x_{r-1}\cdots x_0}$ as the binary
representation of the integer
$x=\sum_{j=0}^{r-1}2^jx_j$, with $x_0$ the least significant bit.
An \emph{increment} $\INC_r$ adds one modulo $2^r$:
\[
 \INC_r\ket{x}=\ket{x+1\bmod 2^r}.
\]
For example, on three bits, $011\mapsto100$ and $111\mapsto000$.
A \emph{decrement} subtracts one modulo $2^r$ and is the inverse
of an increment.
To invert a gate sequence, we reverse the order of its gates and
replace each gate by its inverse. In particular, $X$, $H$, and
CNOT are self-inverse, while $P(\phi)^\dagger=P(-\phi)$.

\paragraph{Carries and ripple-carry addition.}
In binary arithmetic, adding one to a bit already set to one
changes that bit to zero and propagates a \emph{carry} to the
next more significant bit. For example, $011+1=100$ propagates
the carry through two bit positions. A \emph{ripple-carry adder}
propagates carries successively through the register: at bit
position $j$, with input bits $u_j$ and $t_j$ and incoming carry
$c_j$, the sum bit is $u_j\oplus t_j\oplus c_j$, and the outgoing
carry $c_{j+1}$ is one exactly when at least two of the three bits
are one. In a
reversible implementation, the temporary information used for the
carries must also be uncomputed. A standard construction is due to
Cuccaro et al.~\cite{cuccaro2004ripple}. Our increment uses a
modified version of the no-helper adder of Takahashi, Tani, and
Kunihiro~\cite{takahashi2010addition} for its low-register
arithmetic. The modifications are detailed in Appendix~\ref{sec:increment-details}.

\paragraph{Bit operations and phases.}
For bits $u$ and $v$, $u\oplus v$ denotes exclusive OR (XOR),
which is one exactly when the bits differ. The \emph{parity} of
a collection of bits is their XOR, while their Boolean AND is
one exactly when every bit is one. When interpreted as integers,
Boolean AND corresponds to multiplication. We use \emph{toggle}
to mean XORing a value into a target bit, as in
$b\leftarrow b\oplus f$.

An input-dependent phase can affect interference and must be
accounted for when proving circuit equivalence. An
\emph{overall phase} multiplies every basis state by the same factor
$e^{i\alpha}$ and does not affect measurement probabilities. We
retain overall phases explicitly in our circuit identities.

\section{Exact Conditional Circuits on a Line}\label{sec:library}
This section proves the main theorem of the paper: an exact
conditional on $N$ qubits, where we call $N$ the \emph{width} of the
conditional, from at most $66(N-1)$ adjacent CNOTs and no helper
qubit. We first fix the two operations that its circuit uses.
Let $m=N-1$, $D=2^m$, and $\theta=\frac{\pi}{D}$. We designate one
endpoint qubit of the line as $b$ and interpret the remaining $m$
qubits, the \emph{address qubits}, as a binary address
$x\in\{0,\ldots,D-1\}$. Define a phase operation $\PHASEUP$ and an
increment $\INC$, both controlled by $b$, by

\[
 \PHASEUP\ket{x,b}=e^{i\theta bx}\ket{x,b},\qquad
 \INC\ket{x,1}=\ket{x+1\bmod D,\,1}.
\]
The increment preserves $b$ and advances the address when $b=1$. On
the inactive branch $b=0$, where $\PHASEUP$ is the identity, it may apply
any permutation of the addresses. An \emph{increment up to phases} is
a circuit $\INCt=\INC\,E'$ for such an
increment $\INC$ and some diagonal operator $E'$: it may
also multiply every basis state by a phase.

\begin{theorem}[Main theorem: exact conditional on a line]\label{thm:general-construction}
Let $N\ge4$, let $b$ be an endpoint qubit of the line, and let
$P_b(\phi)$ be the phase gate $P(\phi)$ on that qubit. For the
circuits $\PHASEUP$ of Lemma~\ref{lem:phase-operation} and
$\INCt$ of Lemma~\ref{lem:increment},
\[
 \INCt^\dagger \PHASEUP^\dagger\,\INCt\,\PHASEUP
 =C^{N-1}(Z)\,P_b(-\theta),\qquad\theta=\frac{\pi}{2^{N-1}} .
\]
Consequently the circuit
\[
 H_b\,P_b(\theta)\,
 \INCt^\dagger \PHASEUP^\dagger\,\INCt\,\PHASEUP\,H_b
\]
has no helper qubit, uses at most $66(N-1)$ adjacent CNOTs, and equals
the conditional $C^{N-1}(X)$ with target qubit $b$.
\end{theorem}

We call this circuit the \emph{linear construction}. The other
statements of Sections~\ref{sec:general-library}--\ref{sec:together}
are lemmas that support this theorem, which
Section~\ref{sec:together} proves.

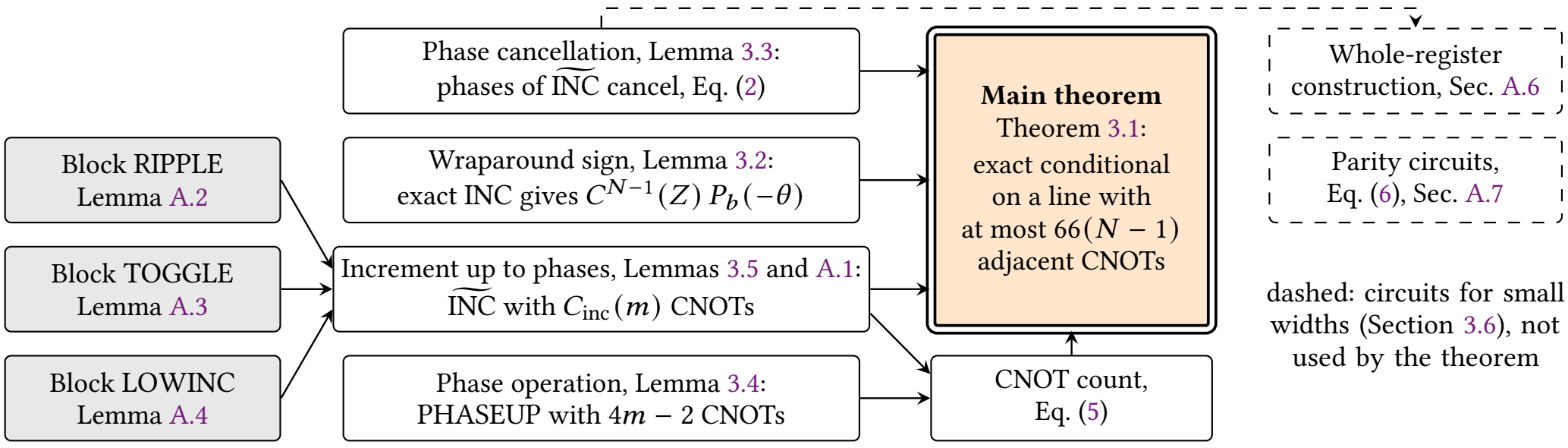
\begin{figure}[t]
\centering
\begin{tikzpicture}[x=1cm,y=1cm,font=\scriptsize,>=stealth,
  box/.style={draw,rounded corners=1.5pt,align=center,inner sep=2pt,
              minimum height=0.74cm,fill=white},
  app/.style={box,fill=black!9},
  side/.style={box,dashed},
  main/.style={box,double,double distance=1.2pt,fill=orange!20,
               line width=0.7pt},
  arr/.style={->,line width=0.45pt}]
% Column 1: the blocks of the increment (Appendix A).
\node[app,minimum width=2.4cm] (K) at (1.2,1.9)
  {Block $\RIPPLE$\\Lemma~\ref{lem:block-K}};
\node[app,minimum width=2.4cm] (M) at (1.2,0.95)
  {Block $\TOGGLE$\\Lemma~\ref{lem:block-M}};
\node[app,minimum width=2.4cm] (R) at (1.2,0)
  {Block $\LOWINC$\\Lemma~\ref{lem:block-R}};
% Column 2: the four supporting lemmas.
\node[box,minimum width=4.5cm] (wrap) at (5.2,1.9)
  {Wraparound sign, Lemma~\ref{lem:wraparound}:\\
   exact $\INC$ gives $C^{N-1}(Z)\,P_b(-\theta)$};
\node[box,minimum width=4.5cm] (can) at (5.2,2.85)
  {Phase cancellation, Lemma~\ref{lem:cancellation}:\\
   phases of $\INCt$ cancel,
   Eq.~\eqref{eq:commutator}};
\node[box,minimum width=4.5cm] (inc) at (5.2,0.95)
  {Increment up to phases,
   Lemmas~\ref{lem:increment} and~\ref{lem:generalized:sector-increment}:\\
   $\INCt$ with $C_{\rm inc}(m)$ CNOTs};
\node[box,minimum width=4.5cm] (F) at (5.2,0)
  {Phase operation, Lemma~\ref{lem:phase-operation}:\\
   $\PHASEUP$ with $4m-2$ CNOTs};
% Column 3: the count and the main theorem.
\node[main,minimum width=2.45cm,minimum height=2.6cm] (thm) at (9.3,1.9)
  {\textbf{Main theorem}\\Theorem~\ref{thm:general-construction}:\\[1pt]
   exact conditional\\on a line with\\
   at most $66(N-1)$\\adjacent CNOTs};
\node[box,minimum width=2.45cm] (cnt) at (9.3,0)
  {CNOT count,\\Eq.~\eqref{eq:general-cost}};
% Column 4: small widths, outside the proof.
\node[side,minimum width=2.55cm] (whole) at (12.3,2.85)
  {Whole-register\\construction,
   Sec.~\ref{sec:cyclic-variant}};
\node[side,minimum width=2.55cm] (par) at (12.3,1.9)
  {Parity circuits,\\Eq.~\eqref{eq:seven-parities},
   Sec.~\ref{sec:parity-details}};
\node[align=center,text width=2.6cm] at (12.3,0.62)
  {dashed: circuits for small widths
   (Section~\ref{sec:small-widths}), not used by the theorem};
% Edges: an arrow from X to Y means that X is used to establish Y.
\draw[arr] (K.east)--([yshift=5pt]inc.west);
\draw[arr] (M.east)--(inc.west);
\draw[arr] (R.east)--([yshift=-5pt]inc.west);
\draw[arr] (wrap.east)--(wrap.east-|thm.west);
\draw[arr] (can.east)--(can.east-|thm.west);
\draw[arr] (inc.east)--(inc.east-|thm.west);
\draw[arr] ([yshift=-6pt]inc.east)--([yshift=6pt]cnt.west);
\draw[arr] (F.east)--(cnt.west);
\draw[arr] (cnt.north)--(thm.south);
\draw[arr,dashed] (can.north)-- ++(0,0.17)-|(whole.north);
\end{tikzpicture}
\caption{Structure of the proof of the main theorem. An arrow from one
box to another means that the first statement is used to establish
the second. Every arrow of the proof leads into
Theorem~\ref{thm:general-construction}. The shaded lemmas are proved
in Appendix~\ref{sec:increment-details}.}
\Description{A dependency diagram. Three shaded boxes, the blocks RIPPLE,
TOGGLE, and LOWINC, point to the increment lemma.
The increment lemma and the phase-operation lemma point to the CNOT
count. The wraparound-sign lemma, the phase-cancellation lemma, the
increment lemma, and the CNOT count point to the main theorem, which
has a double frame. Two dashed boxes, the whole-register construction
and the parity circuits, stand apart. The phase-cancellation lemma
points to the whole-register construction.}
\label{fig:proof-structure}
\end{figure}

\paragraph{What the Proof Needs.}
Figure~\ref{fig:proof-structure} shows the supporting statements.
The theorem claims an identity and a CNOT bound, and each claim rests
on two lemmas. For the identity, the wraparound sign
(Lemma~\ref{lem:wraparound}) evaluates the four operations for an
exact increment: they change the sign of the all-ones state and add a
phase on $b$. Phase cancellation (Lemma~\ref{lem:cancellation}) shows
that the phases $E'$ drop out of the product, so that a cheap
increment up to phases may replace the exact one. For the bound, both
operations must be circuits on a line: the phase operation
(Lemma~\ref{lem:phase-operation}) takes $4m-2$ adjacent CNOTs, and the
increment up to phases (Lemma~\ref{lem:increment}) takes at most
$29m$, assembled from three blocks that
Appendix~\ref{sec:increment-details} constructs. Adding these costs
gives Equation~\eqref{eq:general-cost}, the bound of the theorem.
We first present the idea on the Toffoli gate
(Section~\ref{sec:key-idea}).

\subsection{The Key Idea: A Sign Change from a Wraparound}\label{sec:key-idea}
\begin{figure}[t]
\centering
\begin{tikzpicture}[x=1cm,y=1cm,font=\scriptsize,
g/.style={draw,fill=white,inner sep=2pt,minimum height=.32cm},
box/.style={g,minimum height=1.45cm,minimum width=1.05cm},
cost/.style={text=orange!55!black,font=\scriptsize\bfseries}]
\foreach \yy/\name in {0/A,-.55/B,-1.1/C}{
 \draw (0,\yy)--(1.0,\yy);\node[left] at (0,\yy) {$\name$};
 \draw (3.1,\yy)--(12.8,\yy);}
\draw (.5,0)--(.5,-1.1);\fill (.5,0) circle(1.5pt);\fill (.5,-.55) circle(1.5pt);
\draw[fill=white] (.5,-1.1) circle(.065);
\draw (.435,-1.1)--(.565,-1.1);\draw (.5,-1.165)--(.5,-1.035);
\node at (2.05,-.55) {$=\ e^{i\pi/8}\ \times$};
\node[g] at (3.45,-1.1) {$H$};
\node[g] at (4.6,0) {$P(\frac\pi2)$};
\node[g] at (4.6,-.55) {$P(\frac\pi4)$};
\node[g] at (4.6,-1.1) {$P(\frac\pi8)$};
\node[above,cost] at (4.6,.25) {$\PHASEUP_3$: 0};
\node[box] at (6.2,-.55) {$\INCt_3$};\node[above,cost] at (6.2,.25) {6};
\node[g] at (8,0) {$P(-\frac\pi2)$};
\node[g] at (8,-.55) {$P(-\frac\pi4)$};
\node[g] at (8,-1.1) {$P(-\frac\pi8)$};
\node[above,cost] at (8,.25) {$\PHASEUP_3^\dagger$: 0};
\node[box] at (10,-.55) {$\INCt_3^\dagger$};\node[above,cost] at (10,.25) {6};
\node[g] at (11.8,-1.1) {$H$};
% Two inputs followed through the four operations between the Hadamards.
\foreach \xx in {3.95,5.4,7.1,9.0,10.9}{\draw[densely dotted,gray] (\xx,.18)--(\xx,-1.45);}
\node[left] at (3.3,-1.72) {input $011$:};
\node at (3.95,-1.72) {$\ket{011}$};
\node at (5.4,-1.72) {$e^{3i\pi/8}\ket{011}$};
\node at (7.1,-1.72) {${\color{gray}i}\,e^{3i\pi/8}\ket{100}$};
\node at (9.0,-1.72) {${\color{gray}i}\,e^{-i\pi/8}\ket{100}$};
\node[right] at (10.25,-1.72) {$e^{-i\pi/8}\ket{011}$};
\node[left,text=orange!55!black] at (3.3,-2.14) {input $111$:};
\node[text=orange!55!black] at (3.95,-2.14) {$\ket{111}$};
\node[text=orange!55!black] at (5.4,-2.14) {$e^{7i\pi/8}\ket{111}$};
\node[text=orange!55!black] at (7.1,-2.14) {${\color{gray}-i}\,e^{7i\pi/8}\ket{000}$};
\node[text=orange!55!black] at (9.0,-2.14) {${\color{gray}-i}\,e^{7i\pi/8}\ket{000}$};
\node[right,text=orange!55!black] at (10.25,-2.14) {$e^{7i\pi/8}\ket{111}$};
\node[anchor=west,font=\small\bfseries] at (-.45,.55) {(a)};
\end{tikzpicture}
\par\smallskip
\begin{tikzpicture}[x=1cm,y=1cm,font=\scriptsize,
g/.style={draw,fill=white,inner sep=2pt,minimum height=.32cm}]
\foreach \yy/\name in {0/A,-.55/B,-1.1/C}{\draw (0,\yy)--(12,\yy);\node[left] at (0,\yy) {$\name$};}
\draw[dashed,orange!65!black] (.36,.3) rectangle (9.9,-1.4);
\node[above,text=orange!55!black] at (5.1,.3) {relative-phase Toffoli: 5 adjacent CNOTs};
\node[anchor=west,font=\small\bfseries] at (-.45,.55) {(b)};
\node[g] at (0.800,-0.0) {$H$};
\node[g] at (1.670,-0.0) {$P(\frac{\pi}{4})$};
\draw (2.540,-0.0)--(2.540,-0.55);
\fill (2.540,-0.0) circle (1.5pt);
\draw[fill=white] (2.540,-0.55) circle (.065);
\draw (2.475,-0.55)--(2.605,-0.55);
\draw (2.540,-0.615)--(2.540,-0.48500000000000004);
\node[g] at (3.410,-0.55) {$P(-\frac{\pi}{4})$};
\draw (4.280,-0.55)--(4.280,-0.0);
\fill (4.280,-0.55) circle (1.5pt);
\draw[fill=white] (4.280,-0.0) circle (.065);
\draw (4.215,-0.0)--(4.345,-0.0);
\draw (4.280,-0.065)--(4.280,0.065);
\draw (5.150,-1.1)--(5.150,-0.55);
\fill (5.150,-1.1) circle (1.5pt);
\draw[fill=white] (5.150,-0.55) circle (.065);
\draw (5.085,-0.55)--(5.215,-0.55);
\draw (5.150,-0.615)--(5.150,-0.48500000000000004);
\node[g] at (6.020,-0.55) {$P(\frac{\pi}{4})$};
\draw (6.890,-0.55)--(6.890,-0.0);
\fill (6.890,-0.55) circle (1.5pt);
\draw[fill=white] (6.890,-0.0) circle (.065);
\draw (6.825,-0.0)--(6.955,-0.0);
\draw (6.890,-0.065)--(6.890,0.065);
\node[g] at (7.760,-0.0) {$P(-\frac{\pi}{4})$};
\draw (8.630,-0.0)--(8.630,-0.55);
\fill (8.630,-0.0) circle (1.5pt);
\draw[fill=white] (8.630,-0.55) circle (.065);
\draw (8.565,-0.55)--(8.695,-0.55);
\draw (8.630,-0.615)--(8.630,-0.48500000000000004);
\node[g] at (9.500,-0.0) {$H$};
\draw (10.370,-1.1)--(10.370,-0.55);
\fill (10.370,-1.1) circle (1.5pt);
\draw[fill=white] (10.370,-0.55) circle (.065);
\draw (10.305,-0.55)--(10.435,-0.55);
\draw (10.370,-0.615)--(10.370,-0.48500000000000004);
\node[g] at (11.240,-1.1) {$X$};
\end{tikzpicture}
\caption{The Toffoli gate from an increment. (a) The circuit on the
right differs from Toffoli only by the displayed overall phase. Each
arithmetic box has its CNOT count above it. Single-qubit gates cost
no CNOTs. Below the circuit, two inputs are followed through the four
operations between the Hadamard gates: $011$ returns with the phase
$e^{-i\pi/8}$, as does every input other than $111$, whereas $111$,
whose increment wraps around to $000$, returns with the opposite
sign (Equation~\eqref{eq:worked-phase-trace}). The gray factors are
added by the circuit for $\INCt_3$ and removed by its inverse. (b) The
six-CNOT increment used in (a), on the line $A$--$B$--$C$. Its bit
changes are $(a,b,c)\mapsto(a\oplus bc,b\oplus c,c\oplus1)$.}
\Description{Three-qubit circuit equality: Toffoli equals Hadamards
surrounding single-qubit phases, a six-CNOT increment, inverse phases,
and the inverse increment, times a stated overall phase. Two rows
below the circuit list the state after each operation for the inputs
011 and 111. The first ends with phase minus pi over eight, the second
with the opposite sign. Below, the increment is expanded into
Hadamards, phase gates, six adjacent CNOTs, and a final X.}
\label{fig:toffoli-increment}
\end{figure}
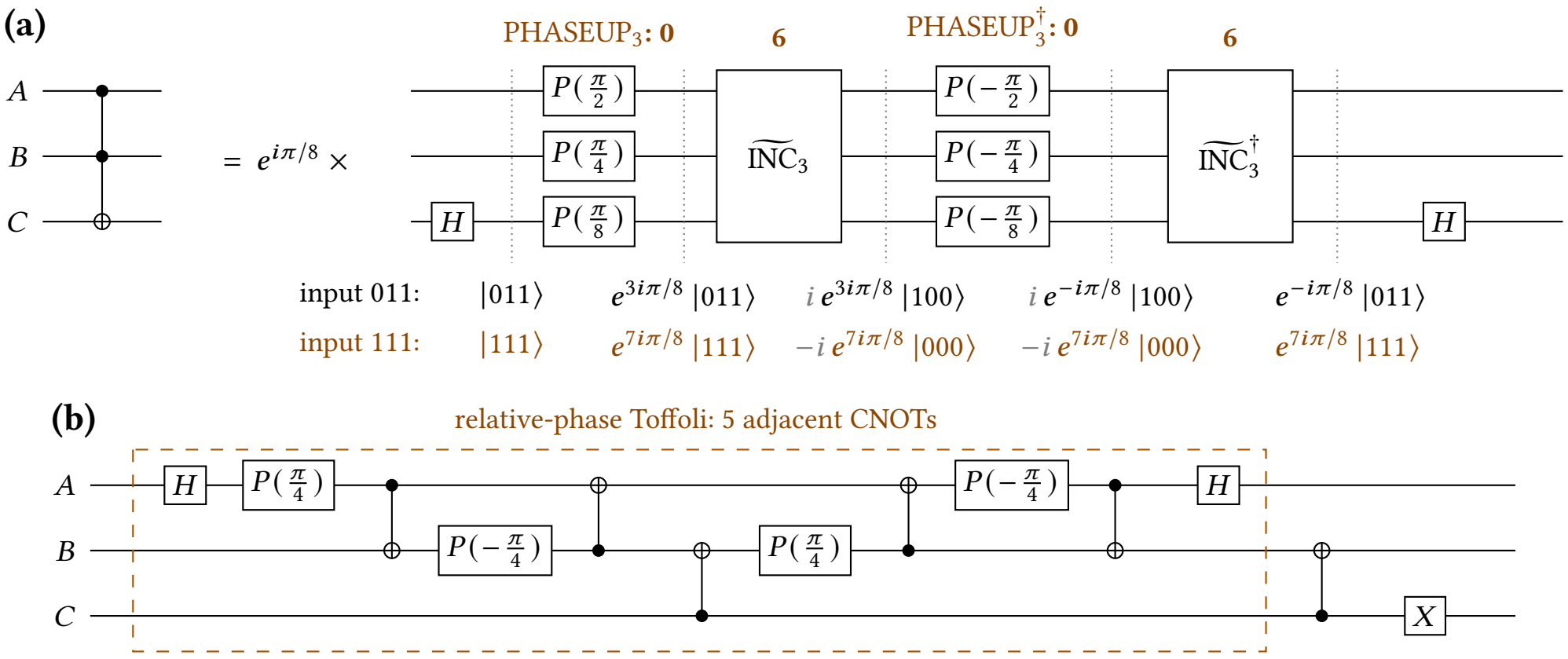

Read the qubits as a binary number. An increment sends every number
to its successor, and exactly one number, all ones, wraps around to
zero. If each number receives a phase proportional to its value
before the increment and the opposite phase after it, the two phases
differ by one step for an ordinary input, but by one step and a factor
of $-1$ for the wraparound input. Undoing the increment then restores
every number, and the all-ones input alone has changed sign. We show
this on three qubits $A,B,C$, where the conditional is the Toffoli
gate $C^2(X)$ and the outer Hadamards on $C$ turn it into the sign
change $C^2(Z)$ (Figure~\ref{fig:toffoli-increment}).

\paragraph{The Four Operations.}
Let $x=4a+2b+c$ be the number held by $A,B,C$, and let
$\alpha=\pi/8$. The single-qubit gates $P_A(\pi/2)$, $P_B(\pi/4)$,
and $P_C(\pi/8)$ form a phase operation
$\PHASEUP_3\ket{x}=e^{i\alpha x}\ket{x}$, which performs no
arithmetic. An increment adds one modulo $8$: it flips $a$ if $b$ and
$c$ are both one, then flips $b$ if $c$ is one, then flips $c$, so
that each control is read before it changes. For example,
$011\to111\to101\to100$. We write $\INCt_3$ for a circuit that
increments up to phases. The circuit executes $\PHASEUP_3$,
$\INCt_3$, $\PHASEUP_3^\dagger$, and $\INCt_3^\dagger$.

\paragraph{Following Two Inputs.}
Figure~\ref{fig:toffoli-increment}(a) follows the inputs $011$ and
$111$ through the four operations. The input $011$, the number 3,
acquires $e^{3i\pi/8}$, becomes $100$, the number 4, loses
$e^{4i\pi/8}$, and returns to $011$ with $e^{-i\pi/8}$. The input
$111$ acquires $e^{7i\pi/8}$ and wraps around to $000$, which
$\PHASEUP_3^\dagger$ leaves alone. It returns with
$e^{7i\pi/8}=-e^{-i\pi/8}$. In general, with $y=x+1\bmod8$ and
$\INCt_3\ket{x}=e^{i\eta_x}\ket{y}$,
\begin{equation}\label{eq:worked-phase-trace}
 \ket{x}\xrightarrow{\scriptscriptstyle\PHASEUP_3}e^{i\alpha x}\ket{x}
 \xrightarrow{\scriptscriptstyle\INCt_3}e^{i\alpha x+i\eta_x}\ket{y}
 \xrightarrow{\scriptscriptstyle\PHASEUP_3^\dagger}e^{i\alpha(x-y)+i\eta_x}\ket{y}
 \xrightarrow{\scriptscriptstyle\INCt_3^\dagger}e^{i\alpha(x-y)}\ket{x},
\end{equation}
where $x-y=-1$ for $x<7$ and $x-y=7$ for $x=7$. Hence
$\INCt_3^\dagger\,\PHASEUP_3^\dagger\,\INCt_3\,\PHASEUP_3
=e^{-i\pi/8}\,C^2(Z)$ and
$C^2(X)=e^{i\pi/8}H_C\,\INCt_3^\dagger\,\PHASEUP_3^\dagger\,
\INCt_3\,\PHASEUP_3\,H_C$ on every basis state, and therefore on
every superposition.

\paragraph{Why the Increment May Add Phases.}
An exact increment would set every $\eta_x$ to zero, which is costly
on a line: its first gate is a Toffoli. A \emph{relative-phase
Toffoli}~\cite{maslov2016relative} has Toffoli's bit action but may
multiply different inputs by different phases, and the one in the
dashed box of Figure~\ref{fig:toffoli-increment}(b) needs only five
adjacent CNOTs. With it, $\INCt_3$ sends $011$ to $i\ket{100}$ and
$111$ to $-i\ket{000}$. These factors, gray in
Figure~\ref{fig:toffoli-increment}(a), pass through the diagonal
operation $\PHASEUP_3^\dagger$ unchanged, and $\INCt_3^\dagger$
removes exactly what $\INCt_3$ added, provided that it is the inverse
of this very
circuit. The example uses 12 adjacent CNOTs, four more than the
parity circuit of Figure~\ref{fig:toffoli-motivation}(b), but its
pattern extends to every width.

\paragraph{From Three Qubits to $N$.}
The linear construction repeats these steps with one change: it
increments only the $m=N-1$ address qubits, and the endpoint $b$
controls the phase operation. The overall phase $e^{-i\pi/8}$ of the
example thereby becomes a phase on $b$, which $P_b(\theta)$ removes.
The arithmetic starting point is due to Gidney, who reorganizes
controlled phase gates into phase gates, an increment, and a
decrement~\cite{gidney2015quantum} and constructs increments that
borrow bits in arbitrary states~\cite{gidney2015increment}. We
additionally permit input-dependent phases and leave the increment
unconstrained when $b=0$.

\subsection{Correctness: A Conditional from a Phase-Controlled Increment}\label{sec:general-library}
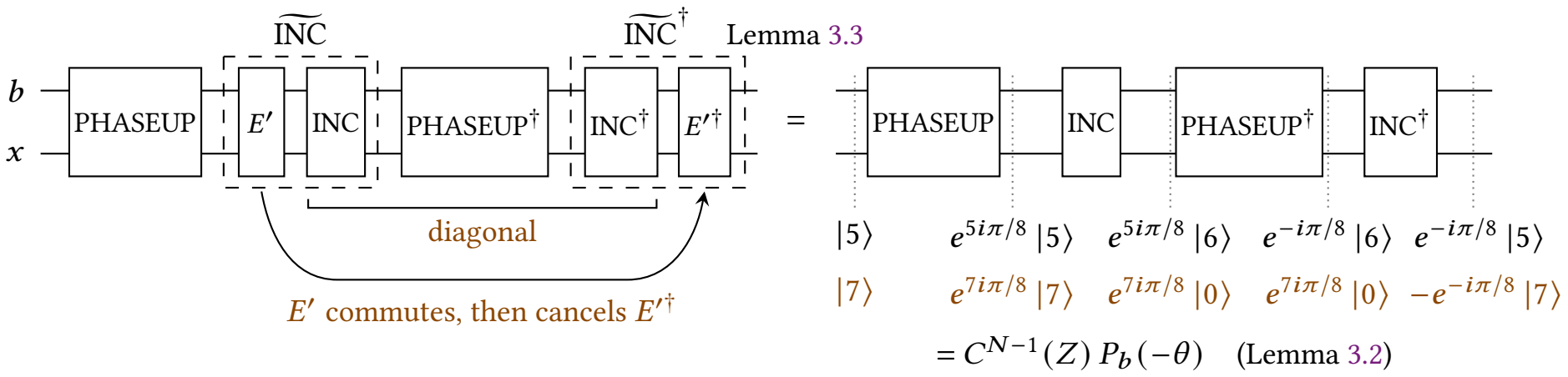
\begin{figure}[t]
\centering
\begin{tikzpicture}[x=1cm,y=1cm,font=\scriptsize,>=stealth,
  blk/.style={draw,fill=white,inner sep=1.2pt,minimum width=.36cm,
              minimum height=.86cm,font=\tiny},
  note/.style={text=orange!55!black}]
% Left circuit: the product with the increment up to phases.
\foreach \yy/\name in {0/b,-.5/x}{
  \draw (.1,\yy)--(5.78,\yy);\node[left] at (.1,\yy) {$\name$};
  \draw (6.4,\yy)--(11.6,\yy);}
\node[blk] at (.85,-.25) {$\PHASEUP$};
\node[blk] at (1.85,-.25) {$E'$};
\node[blk] at (2.44,-.25) {$\INC$};
\node[blk] at (3.54,-.25) {$\PHASEUP^\dagger$};
\node[blk] at (4.7,-.25) {$\INC^\dagger$};
\node[blk] at (5.36,-.25) {$E'^\dagger$};
\draw[dashed] (1.55,.27) rectangle (2.77,-.77);
\node[above] at (2.16,.24) {$\INCt$};
\draw[dashed] (4.3,.27) rectangle (5.68,-.77);
\node[above] at (4.99,.24) {$\INCt^\dagger$};
\draw[note] (2.22,-.86)--(2.22,-.93)--(4.98,-.93)--(4.98,-.86);
\node[note,below] at (3.6,-.9) {diagonal};
\draw[note,->] (1.85,-.8) to[out=-80,in=180] (2.45,-1.5)--(4.75,-1.5)
   to[out=0,in=-100] (5.36,-.8);
\node[note,below] at (3.6,-1.48) {$E'$ commutes, then cancels $E'^\dagger$};
\node at (6.08,-.25) {$=$};
\node at (6.08,.45) {Lemma~\ref{lem:cancellation}};
% Right circuit: the product with the exact increment, and two inputs.
\foreach \xx/\lab in {7.175/\PHASEUP,8.425/\INC,9.675/\PHASEUP^\dagger,
                      10.875/\INC^\dagger}{
  \node[blk] at (\xx,-.25) {$\lab$};}
\foreach \xx in {6.55,7.8,9.05,10.3,11.45}{
  \draw[densely dotted,gray] (\xx,.12)--(\xx,-.95);}
\node at (6.55,-1.15) {$\ket{5}$};
\node at (7.8,-1.15) {$e^{5i\pi/8}\ket{5}$};
\node at (9.05,-1.15) {$e^{5i\pi/8}\ket{6}$};
\node at (10.3,-1.15) {$e^{-i\pi/8}\ket{6}$};
\node at (11.5,-1.15) {$e^{-i\pi/8}\ket{5}$};
\node[note] at (6.55,-1.6) {$\ket{7}$};
\node[note] at (7.8,-1.6) {$e^{7i\pi/8}\ket{7}$};
\node[note] at (9.05,-1.6) {$e^{7i\pi/8}\ket{0}$};
\node[note] at (10.3,-1.6) {$e^{7i\pi/8}\ket{0}$};
\node[note] at (11.55,-1.6) {$-e^{-i\pi/8}\ket{7}$};
\node at (9.0,-2.08)
  {$=C^{N-1}(Z)\,P_b(-\theta)$\quad(Lemma~\ref{lem:wraparound})};
\end{tikzpicture}
\caption{The two identities behind the correctness of
Theorem~\ref{thm:general-construction}, as circuits read from left to
right. Each box acts on the endpoint $b$ and the address $x$.
Right: with an exact increment, the four operations change the sign
of the all-ones state and add a phase on $b$. The two rows follow the
addresses $5$ and $7$ for $N=4$ and $b=1$, where $D=8$ and
$\theta=\frac{\pi}{8}$. Only $7$ wraps around and returns with
$e^{7i\pi/8}=-e^{-i\pi/8}$. Left: an increment up
to phases, $\INCt=\INC\,E'$, gives the
same product. }
\Description{Two circuits on two wires joined by an equals sign. The
left circuit applies PHASEUP, E prime, INC, PHASEUP inverse, INC
inverse, and E prime inverse. A bracket marks INC, PHASEUP inverse,
INC inverse as diagonal and an arrow moves E prime to its inverse. The
right circuit applies PHASEUP, INC, PHASEUP inverse, INC inverse.
Below it the address 5 goes to 6 and back with phase minus pi over
eight, and the address 7 goes to 0 and back with the opposite sign. A
formula below states that the product is the sign change on all N
qubits times a phase gate on b.}
\label{fig:correctness}
\end{figure}

The example suggests two statements for general $N$, which we prove
in the same order: the four operations with an exact increment
produce the sign change, and phases in the increment do not matter.
Figure~\ref{fig:correctness} shows both as circuit identities.

\paragraph{Stage 1: The Wraparound Sign.}
This stage evaluates the product of the four operations when the
increment is exact.

\begin{lemma}[Wraparound sign]\label{lem:wraparound}
For the operations $\PHASEUP$ and $\INC$ defined above,
\[
 \INC^\dagger\,\PHASEUP^\dagger\,\INC\,\PHASEUP=C^{N-1}(Z)\,P_b(-\theta).
\]
\end{lemma}
\begin{proof}
We read the right circuit of Figure~\ref{fig:correctness} from left
to right on a basis state $\ket{x,b}$. If $b=0$, both phase
operations are identities and $\INC^\dagger$ reverses
$\INC$, leaving the state unchanged. If $b=1$, the state
acquires $e^{i\theta x}$, the address advances to $x+1\bmod D$, the
inverse phase operation contributes $e^{-i\theta(x+1\bmod D)}$, and
the address is restored. For $x\ne D-1$ the resulting phase is
$e^{-i\theta}$, as for the address $5$ in the figure. For $x=D-1$
the address wraps around to zero, as for the address $7$, and the
phase is instead $e^{i\theta(D-1)}=-e^{-i\theta}$, since
$\theta D=\pi$. Thus the product acts as the identity when $b=0$,
multiplies a state by $e^{-i\theta}$ when $b=1$ and some address bit
is zero, and multiplies the all-ones state by $-e^{-i\theta}$. This
is exactly the action of $C^{N-1}(Z)\,P_b(-\theta)$.
\end{proof}

An exact increment therefore yields the sign change, up to a phase
on $b$.

\paragraph{Stage 2: Cancellation of the Increment's Phases.}
Stage~1 assumed an increment without phases. This stage removes the
assumption, which is what allows a cheap circuit in Stage~4.

\begin{lemma}[Phase cancellation]\label{lem:cancellation}
Let $\INCt=\INC\,E'$, where $\INC$
permutes the computational basis states and $E'$ is diagonal. Then,
for $\PHASEUP$ and for every other diagonal operator in its place,
\begin{equation}\label{eq:commutator}
 \INCt^\dagger \PHASEUP^\dagger\,\INCt\,\PHASEUP
 =\INC^\dagger \PHASEUP^\dagger\,\INC\,\PHASEUP .
\end{equation}
\end{lemma}
\begin{proof}
The left circuit of Figure~\ref{fig:correctness} is the left-hand
side: $\PHASEUP$, then $E'$ and $\INC$, then $\PHASEUP^\dagger$, then
$\INC^\dagger$ and $E'^\dagger$. The bracketed part
$\INC$, $\PHASEUP^\dagger$, $\INC^\dagger$ is diagonal: it
moves each basis state to another one, multiplies it by a phase, and
moves it back. Diagonal operators commute, so $E'$ can be moved to
the right of the bracket, where it cancels $E'^\dagger$. The right
circuit remains.
\end{proof}

Lemmas~\ref{lem:wraparound} and~\ref{lem:cancellation} together give
the identity of Theorem~\ref{thm:general-construction} for every
increment up to phases.

\subsection{Implementation with Adjacent CNOTs}\label{sec:counting}
It remains to realize the two operations on a line and to count
their CNOTs: Stage~3 treats $\PHASEUP$, and Stage~4 treats
$\INCt$.

\begin{figure}[t]
\centering
\begin{tikzpicture}[x=1cm,y=1cm,font=\scriptsize,
  g/.style={draw,fill=white,inner sep=1.5pt,minimum height=.3cm},
  val/.style={fill=white,inner sep=.6pt,text=orange!55!black},
  cost/.style={text=orange!55!black,font=\scriptsize\bfseries},
  cnot/.pic={\draw (0,0)--(0,#1);\fill (0,0) circle (1.3pt);
     \draw[fill=white] (0,#1) circle (.065);
     \draw (-.065,#1)--(.065,#1);\draw (0,#1-.065)--(0,#1+.065);}]
% (a) One controlled phase as two CNOTs and three phase gates.
\node[anchor=west,font=\small\bfseries] at (-.25,.8) {(a) One controlled phase};
\foreach \yy/\name in {-.25/b,-.85/q}{
  \draw (0,\yy)--(1.15,\yy);\node[left] at (0,\yy) {$\name$};
  \draw (1.75,\yy)--(5.75,\yy);}
\draw (.55,-.25)--(.55,-.85);\fill (.55,-.25) circle (1.3pt);
\node[g] at (.55,-.85) {$P(2\alpha)$};
\node at (1.45,-.55) {$=$};
\node[g] at (2.3,-.25) {$P(\alpha)$};
\node[g] at (2.3,-.85) {$P(\alpha)$};
\pic at (3.05,-.25) {cnot=-.6};
\node[val] at (3.55,-.85) {$b{\oplus}q$};
\node[g] at (4.45,-.85) {$P(-\alpha)$};
\pic at (5.35,-.25) {cnot=-.6};
\node[val] at (5.62,-1.08) {$q$};
\begin{scope}[xshift=-.3cm]
% (b) The phase operation for three address qubits.
\node[anchor=west,font=\small\bfseries] at (6.45,.8)
  {(b) The phase operation $\PHASEUP$ for $m=3$};
\foreach \yy/\name in {0/b,-.42/q_1,-.84/q_2,-1.26/q_3}{
  \draw (6.8,\yy)--(13.45,\yy);\node[left] at (6.8,\yy) {$\name$};}
\node[g] at (7.45,0) {$P(\beta)$};
\foreach \yy/\j in {-.42/1,-.84/2,-1.26/3}{
  \node[g] at (7.45,\yy) {$P(\alpha_\j)$};
  \node[val] at (10.35,\yy) {$b{\oplus}q_\j$};
  \node[g] at (11.45,\yy) {$P(-\alpha_\j)$};}
\pic at (8.3,-.84) {cnot=-.42};
\pic at (8.62,-.42) {cnot=-.42};
\pic at (8.94,0) {cnot=-.42};
\pic at (9.26,-.42) {cnot=-.42};
\pic at (9.58,-.84) {cnot=-.42};
\draw[dashed] (8.1,.17) rectangle (9.78,-1.45);
\node[above,cost] at (8.94,.14) {$\STAIR$: 5};
\node[draw,dashed,fill=white,minimum width=.9cm,minimum height=1.62cm]
  at (12.75,-.64) {$\STAIR$};
\node[above,cost] at (12.75,.14) {5};
\end{scope}
\end{tikzpicture}
\caption{The circuit for the phase operation
(Lemma~\ref{lem:phase-operation}). (a) A phase $e^{2i\alpha bq}$
between $b$ and one address bit $q$ equals two CNOTs and three
single-qubit phase gates, because the second qubit holds the parity
$b\oplus q$ between the CNOTs. (b) All address bits at once, for
$m=3$: the staircase $\STAIR$ of $2m-1=5$ adjacent CNOTs leaves the parity
$b\oplus q_j$ on every address qubit, the phases $-\alpha_j$ are
applied, and a second copy of $\STAIR$ restores the bits. Orange numbers
count CNOTs: $4m-2=10$ in total.}
\Description{Two circuits. The first shows a controlled phase gate on
two wires equal to a phase gate on each wire, a CNOT, an inverse phase
gate on the second wire, and a CNOT. The second shows four wires: a
phase gate on each, a staircase of five adjacent CNOTs after which
each lower wire holds its bit exclusive-or the top bit, inverse phase
gates on the three lower wires, and the staircase again.}
\label{fig:phase-operation}
\end{figure}
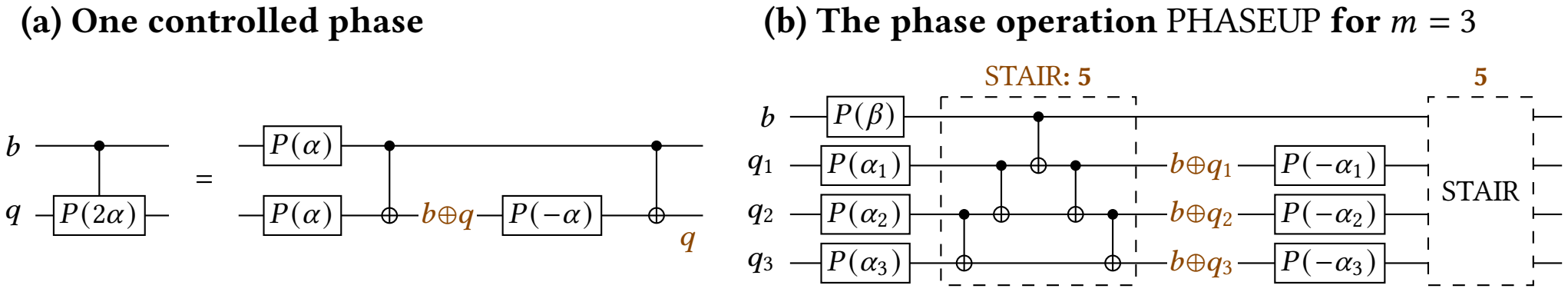

\paragraph{Stage 3: The Phase Operation.}
The operation $\PHASEUP$ applies a controlled phase between $b$ and every
address qubit, most of which are not adjacent to $b$.

\begin{lemma}[Phase operation]\label{lem:phase-operation}
The operation $\PHASEUP$ is implemented by single-qubit phase gates and
$4m-2$ adjacent CNOTs.
\end{lemma}
\begin{proof}
For bits $b,q$, the identity $bq=(b+q-(b\oplus q))/2$ expresses a
controlled phase through single-qubit phases on $b$, on $q$, and on
their parity $b\oplus q$
(Figure~\ref{fig:phase-operation}(a)). We apply it to every address
bit at once, as Figure~\ref{fig:phase-operation}(b) shows for $m=3$.
Number the address qubits $q_1,\ldots,q_m$ by physical position
starting from $b$. If $q_j$ has binary weight $w_j$ in $x$, let
$\alpha_j=\pi w_j/2^{m+1}$ and $\beta=\sum_j\alpha_j$. The circuit
applies $P(\beta)$ to $b$ and $P(\alpha_j)$ to $q_j$. A staircase of CNOTs, $\STAIR$,
then applies $\CX(q_j,q_{j+1})$ for $j=m-1,\ldots,1$, then
$\CX(b,q_1)$, then $\CX(q_j,q_{j+1})$ for $j=1,\ldots,m-1$, after
which every $q_j$ holds the parity $b\oplus q_j$. The circuit applies
$P(-\alpha_j)$ to $q_j$, and a second copy of $\STAIR$ restores the bits.
The phases add up to
$\sum_j\alpha_j(b+q_j)-\sum_j\alpha_j(b\oplus q_j)=\theta bx$, and
the two staircases use $2(2m-1)=4m-2$ adjacent CNOTs.
\end{proof}

The phase operation is thus available on a line, at a cost that is
linear in $m$.

\paragraph{Stage 4: The Increment up to Phases.}
The only missing circuit is the increment. By Stage~2 it may add
phases, and by its definition it is unconstrained when $b=0$. The
following lemma uses both freedoms.

\begin{lemma}[Increment up to phases]\label{lem:increment}
Let $m\ge3$. On a line of $m$ address qubits and an endpoint $b$,
with the significance order of Equation~\eqref{eq:layout}, the four
blocks $\RIPPLE$, $\TOGGLE$, $\RIPPLE^\dagger$, $\LOWINC$ described below give a circuit that
maps each basis state to one basis state times a phase, keeps $b$,
and adds one modulo $2^m$ when $b=1$. Its number of adjacent CNOTs is
$C_{\rm inc}(m)=29m-50$ for even $m$, $29m-59$ for odd $m\ge5$, and
$30$ for $m=3$.
\end{lemma}

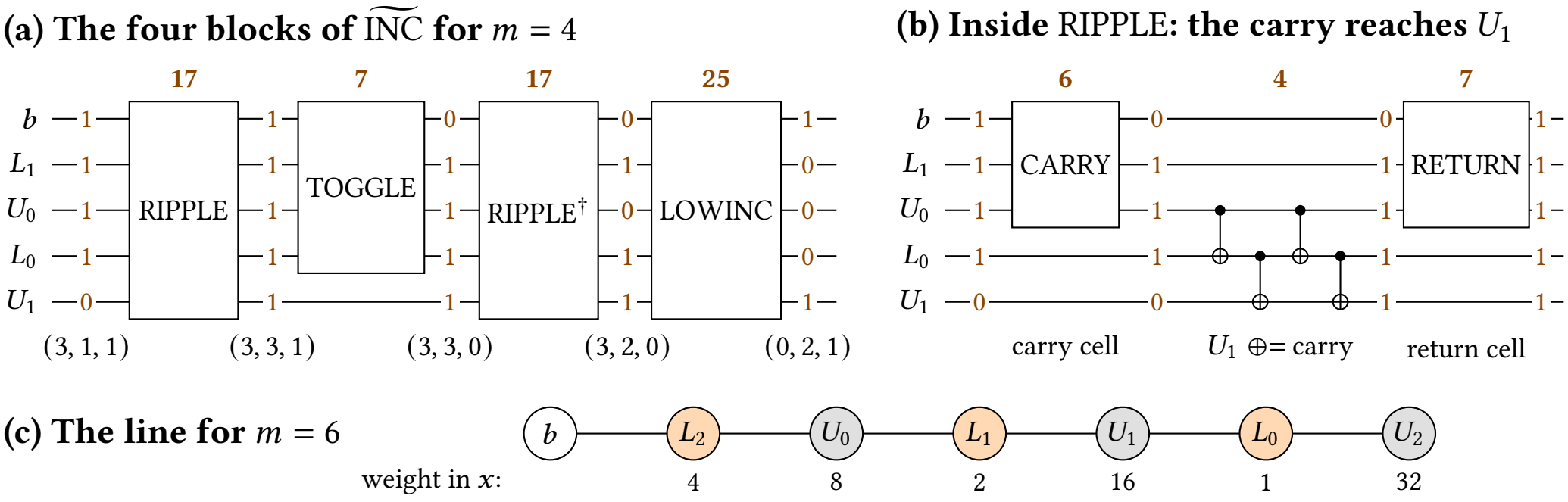
\begin{figure}[t]
\centering
\begin{tikzpicture}[x=1cm,y=1cm,font=\scriptsize,
  g/.style={draw,fill=white,align=center,inner sep=2pt},
  bit/.style={fill=white,inner sep=.7pt,text=orange!55!black},
  cost/.style={text=orange!55!black,font=\scriptsize\bfseries},
  cnot/.pic={\draw (0,0)--(0,#1);\fill (0,0) circle (1.3pt);
     \draw[fill=white] (0,#1) circle (.065);
     \draw (-.065,#1)--(.065,#1);\draw (0,#1-.065)--(0,#1+.065);}]
% (a) The four blocks on the five-qubit instance, with one input.
\node[anchor=west,font=\small\bfseries] at (-.3,.8)
  {(a) The four blocks of $\INCt$ for $m=4$};
\foreach \yy/\name in {0/b,-.4/{L_1},-.8/{U_0},-1.2/{L_0},-1.6/{U_1}}{
  \draw (.25,\yy)--(7.1,\yy);\node[left] at (.25,\yy) {$\name$};}
\node[g,minimum width=.95cm,minimum height=1.9cm] at (1.4,-.8) {$\RIPPLE$};
\node[g,minimum width=.95cm,minimum height=1.5cm] at (2.95,-.6) {$\TOGGLE$};
\node[g,minimum width=.95cm,minimum height=1.9cm] at (4.5,-.8) {$\RIPPLE^\dagger$};
\node[g,minimum width=.95cm,minimum height=1.9cm] at (6.05,-.8) {$\LOWINC$};
\foreach \xx/\count in {1.4/17,2.95/7,4.5/17,6.05/25}{
  \node[above,cost] at (\xx,.15) {\count};}
\foreach \xx/\bb/\la/\ua/\lb/\ub/\tup in {
    .55/1/1/1/1/0/{(3,1,1)},2.175/1/1/1/1/1/{(3,3,1)},
    3.725/0/1/1/1/1/{(3,3,0)},5.275/0/1/0/1/1/{(3,2,0)},
    6.85/1/0/0/0/1/{(0,2,1)}}{
  \node[bit] at (\xx,0) {\bb};\node[bit] at (\xx,-.4) {\la};
  \node[bit] at (\xx,-.8) {\ua};\node[bit] at (\xx,-1.2) {\lb};
  \node[bit] at (\xx,-1.6) {\ub};
  \node at (\xx,-2.0) {$\tup$};}
% (b) Inside K: carry cell, copy of the carry, return cell.
\begin{scope}[xshift=-.4cm]
\node[anchor=west,font=\small\bfseries] at (7.9,.8)
  {(b) Inside $\RIPPLE$: the carry reaches $U_1$};
\foreach \yy/\name in {0/b,-.4/{L_1},-.8/{U_0},-1.2/{L_0},-1.6/{U_1}}{
  \draw (8.45,\yy)--(13.85,\yy);\node[left] at (8.45,\yy) {$\name$};}
\node[g,minimum width=.9cm,minimum height=1.1cm] at (9.5,-.4) {$\CARRY$};
\node[above,cost] at (9.5,.15) {6};
\pic at (10.85,-.8) {cnot=-.4};
\pic at (11.2,-1.2) {cnot=-.4};
\pic at (11.55,-.8) {cnot=-.4};
\pic at (11.9,-1.2) {cnot=-.4};
\node[above,cost] at (11.375,.15) {4};
\node[g,minimum width=.9cm,minimum height=1.1cm] at (13.0,-.4) {$\RETURN$};
\node[above,cost] at (13.0,.15) {7};
\foreach \xx/\bb/\la/\ua/\lb/\ub in {
    8.75/1/1/1/1/0,10.3/0/1/1/1/0,12.3/0/1/1/1/1,13.65/1/1/1/1/1}{
  \node[bit] at (\xx,0) {\bb};\node[bit] at (\xx,-.4) {\la};
  \node[bit] at (\xx,-.8) {\ua};\node[bit] at (\xx,-1.2) {\lb};
  \node[bit] at (\xx,-1.6) {\ub};}
\node at (9.5,-2.0) {carry cell};
\node at (11.375,-2.0) {$U_1\mathrel{\oplus}=$ carry};
\node at (13.0,-2.0) {return cell};
\end{scope}
% (c) The interleaved layout for six address qubits.
\node[anchor=west,font=\small\bfseries] at (-.3,-2.75)
  {(c) The line for $m=6$};
\draw (4.6,-2.75)--(12.1,-2.75);
\foreach \xx/\name/\wt/\col in {4.6/b/{}/white,5.85/{L_2}/4/orange!30,
    7.1/{U_0}/8/black!12,8.35/{L_1}/2/orange!30,9.6/{U_1}/16/black!12,
    10.85/{L_0}/1/orange!30,12.1/{U_2}/32/black!12}{
  \node[draw,circle,fill=\col,inner sep=0pt,minimum size=.46cm]
    at (\xx,-2.75) {$\name$};
  \node at (\xx,-3.17) {\wt};}
\node[left] at (4.3,-3.17) {weight in $x$:};
\end{tikzpicture}
\caption{The increment up to phases on four address qubits, in the
order $b,L_1,U_0,L_0,U_1$ of Equation~\eqref{eq:layout}. The
address is $x=L_0+2L_1+4U_0+8U_1$, $h(L)=L_1$, and $f(L)=L_0L_1$.
Orange digits are the bits of one input between the gates, and orange
numbers count adjacent CNOTs.
(a) The input $x=7$, $b=1$ becomes $x=8$. The values of $(L,U,b)$ are
listed below the circuit. (b) The block $\RIPPLE$ on the same input: the
carry of $b+L_1+U_0$ is formed on $U_0$ and added to $U_1$ across
$L_0$. (c) The same order for $m=6$: low qubits (orange) alternate
with high qubits (gray).}
\Description{Two five-wire circuits. In the first, four boxes RIPPLE,
TOGGLE, RIPPLE inverse, and LOWINC act in sequence. The bits of one input are printed
between the boxes and the register values change from three, one, one
to zero, two, one. In the second, the box RIPPLE is expanded into a carry
cell on the top three wires, four adjacent CNOTs on the bottom three
wires, and a return cell on the top three wires, again with the bits
of the same input between them. Below, a row of seven qubits is
labeled b, L2, U0, L1, U1, L0, U2, with the binary weights 4, 8, 2, 16,
1, and 32 under the six address qubits.}
\label{fig:carry-example}
\end{figure}

Appendix~\ref{sec:increment-details} proves this lemma as
Lemma~\ref{lem:generalized:sector-increment}, with the gate sequence
and the CNOT count of every block
(Lemmas~\ref{lem:block-K}--\ref{lem:block-R}). Here we describe the
four blocks. Figure~\ref{fig:carry-example} shows them for $m=4$.

\emph{Two registers on one line.}
We divide the address into a low $a=\lfloor m/2\rfloor$-bit register
$L$ and a high $s=\lceil m/2\rceil$-bit register $U$, so that
$x=L+2^aU$. Here $L$ and $U$ denote both the registers and their
values. Incrementing $x$ increments $L$, and it increases $U$
precisely when all bits of $L$ are one: for $a=2$, the address
$0111$ becomes $1000$, whereas $0110$ becomes $0111$. We write this
carry condition as $f(L)=L_0L_1\cdots L_{a-1}$. The two registers are
interleaved on the line in the order
\begin{equation}\label{eq:layout}
 b,L_{a-1},U_0,L_{a-2},U_1,\ldots,L_0,U_{a-1},[U_a],
\end{equation}
where the final qubit $U_a$ appears only for odd $m$. For $m=6$ the
line reads $b,L_2,U_0,L_1,U_1,L_0,U_2$
(Figure~\ref{fig:carry-example}(c)), and for $m=4$ it is the order of
the qubits in Figure~\ref{fig:carry-example}(a). The order only
assigns bit significances to the qubits. It places every low bit
next to the high bit and the carry with which it interacts, and no
qubit moves.

\emph{Four blocks.}
Without a helper register, the carry must travel through qubits in
arbitrary states. The block $\RIPPLE$ adds $h(L)+b$ to $U$ modulo $2^s$
while preserving $L$ and $b$. The \emph{temporary addend}
$h(L)=\sum_{j=0}^{s-2}2^jL_{a-1-j}$ consists of the low bits that the
ripple meets on its way. It is not stored in another register, and
$h(L)=L_1$ for $a=s=2$. The block $\TOGGLE$ maps $b$ to $b\oplus f(L)$.
The inverse $\RIPPLE^\dagger$ then subtracts $h(L)$ and the new
value of $b$, so that the net change of $U$ is
\begin{equation}\label{eq:carry-difference}
 (h(L)+b)-(h(L)+(b\oplus f(L)))=b-(b\oplus f(L)).
\end{equation}
The temporary addend has canceled. When $b=1$, what remains is
$f(L)$, the carry into the high register. When $b=0$, it is $-f(L)$,
which the inactive branch permits. Finally, $\LOWINC$ increments $L$ and
toggles $b$ by $f(L)$, evaluated on the original low bits, which
restores $b$. These are statements about the permutation of basis
states. Every block may also introduce phases.
In Figure~\ref{fig:carry-example}(a), the address $7$ with $b=1$
becomes $8$: $\RIPPLE$ adds $h(L)+b=2$ to $U$, $\TOGGLE$ clears $b$ because
$L=3$, $\RIPPLE^\dagger$ subtracts $h(L)+b=1$, and $\LOWINC$ increments $L$ and
restores $b$. Had $L$ been $2$, $\TOGGLE$ would have left $b$ unchanged,
and $\RIPPLE^\dagger$ would have canceled $\RIPPLE$.

\emph{Adjacent cells.}
The block $\RIPPLE$ is built from two cells on three consecutive qubits
(Figures~\ref{fig:carry-example}(b) and~\ref{fig:increment-cells}),
with six and seven adjacent CNOTs. The cell $\CARRY$ maps bits
$(c,u,t)$ to $(c\oplus u,u\oplus t\oplus v,v)$, where $v$ is the
carry of $c+u+t$. Once the carry has been added to the next high
bit, the cell $\RETURN$ restores $c$ and $u$ and leaves the
sum bit.

Lemma~\ref{lem:increment} thus provides an increment up to phases
with at most $29m$ adjacent CNOTs.

\subsection{Putting Everything Together}\label{sec:together}

\begin{figure}[t]
\centering
\begin{tikzpicture}[x=.95cm,y=1cm,font=\scriptsize,
  g/.style={draw,fill=white,align=center,inner sep=2pt},
  blk/.style={g,minimum width=1.25cm,minimum height=1.28cm},
  cost/.style={text=orange!55!black,font=\scriptsize\bfseries}]
\foreach \yy/\name in {0/b,-.4/q_1,-1.0/q_m}{
  \draw (0,\yy)--(12.2,\yy);\node[left] at (0,\yy) {$\name$};}
\node at (-.22,-.64) {$\vdots$};
\node[g] at (.55,0) {$H$};
\node[blk] at (2.25,-.5) {$\PHASEUP$};
\node[blk] at (4.65,-.5) {$\INCt$};
\node[blk] at (7.05,-.5) {$\PHASEUP^\dagger$};
\node[blk] at (9.45,-.5) {$\INCt^\dagger$};
\node[g] at (10.95,0) {$P(\theta)$};
\node[g] at (11.85,0) {$H$};
\node[right] at (12.2,-.5) {$=C^{N-1}(X)$};
\foreach \xx/\lem in {2.25/\ref{lem:phase-operation},
    4.65/\ref{lem:increment},7.05/\ref{lem:phase-operation},
    9.45/\ref{lem:increment}}{
  \node[above] at (\xx,.12) {Lemma~\lem};}
\node[left] at (.35,-1.42) {CNOTs:};
\node[left] at (.35,-1.74) {$N=12$:};
\foreach \xx/\gen/\num in {2.25/{4m-2}/42,4.65/{C_{\rm inc}(m)}/260,
    7.05/{4m-2}/42,9.45/{C_{\rm inc}(m)}/260}{
  \node[cost] at (\xx,-1.42) {$\gen$};
  \node[cost] at (\xx,-1.74) {\num};}
\node[cost,right] at (10.5,-1.42) {total $\le66(N-1)$};
\node[cost,right] at (10.5,-1.74) {total $604\le726$};
\draw (1.55,-1.95)--(1.55,-2.03)--(10.15,-2.03)--(10.15,-1.95);
\node[below] at (5.85,-2.03)
  {$=C^{N-1}(Z)\,P_b(-\theta)$ by Lemmas~\ref{lem:wraparound}
   and~\ref{lem:cancellation}};
\end{tikzpicture}
\caption{The linear construction, assembled from the supporting
lemmas. Each block carries the lemma that provides its circuit and
its number of adjacent CNOTs, in general
(Equation~\eqref{eq:general-cost}) and for $N=12$, where $m=11$.
The bracket marks the product that equals the sign change $C^{N-1}(Z)$ up to
a phase on $b$, which $P_b(\theta)$ removes.}
\Description{A circuit on a line of qubits: a Hadamard on the endpoint
b, the phase operation PHASEUP, the increment up to phases, the inverse
phase operation, the inverse increment, a phase gate on b, and a
Hadamard on b. Above each of the four large blocks is the lemma that
provides it. Below are its CNOT cost as a formula and for twelve
qubits, 42, 260, 42, and 260, in total 604, which is at most 726. A
bracket under the four blocks states that their product is the sign
change times a phase on b.}
\label{fig:construction-comparison}
\end{figure}
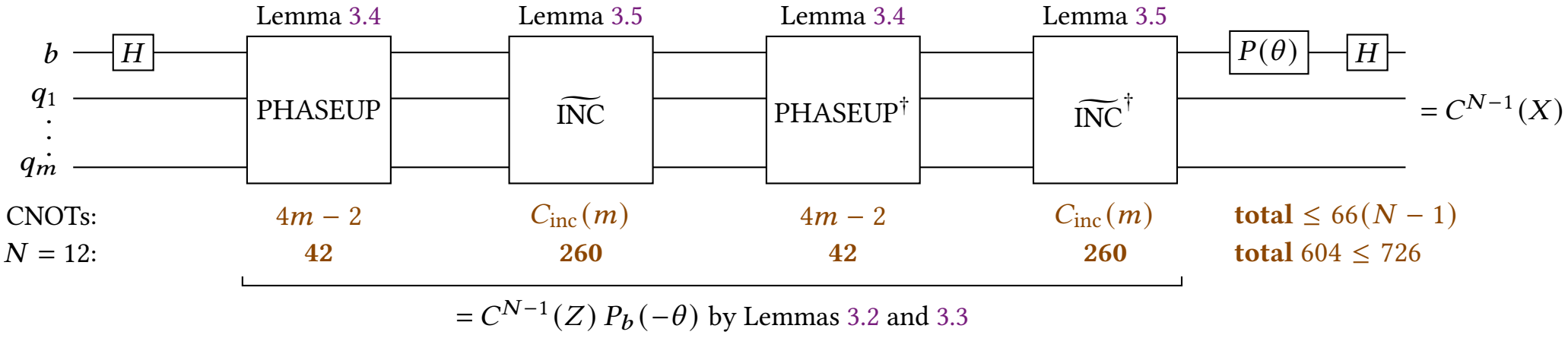

\begin{proof}[Proof of Theorem~\ref{thm:general-construction}]
Figure~\ref{fig:construction-comparison} assembles the circuit from
the four lemmas. Let $\PHASEUP$ be the circuit of
Lemma~\ref{lem:phase-operation} and
$\INCt$ the circuit of Lemma~\ref{lem:increment}.
By Lemma~\ref{lem:increment}, $\INCt$ maps each
basis state to one basis state times a phase, keeps $b$, and adds one
to the address when $b=1$. It is therefore an increment up to phases,
$\INCt=\INC\,E'$. By
Lemma~\ref{lem:cancellation}, the product
$\INCt^\dagger \PHASEUP^\dagger\,\INCt\,\PHASEUP$
equals $\INC^\dagger \PHASEUP^\dagger\,\INC\,\PHASEUP$, and by
Lemma~\ref{lem:wraparound} the latter equals $C^{N-1}(Z)\,P_b(-\theta)$,
which is the identity of the theorem. The correction $P_b(\theta)$
removes the remaining phase, yielding $C^{N-1}(Z)$, and conjugating the
target by $H_b$ gives $C^{N-1}(X)$ (Section~\ref{sec:model}). The circuit
acts on the $N$ qubits of the line only, so it has no helper qubit.
Its CNOTs are those of two phase operations and two increments, all
adjacent. By Lemmas~\ref{lem:phase-operation}
and~\ref{lem:increment}, their number is
\begin{equation}\label{eq:general-cost}
 2(4m-2)+2C_{\rm inc}(m)=
 \begin{cases}66m-104,&m\ge4\text{ even},\\
 66m-122,&m\ge5\text{ odd},\\
 80,&m=3,
 \end{cases}
\end{equation}
which is at most $66m=66(N-1)$ for every $N\ge4$. For $N=12$, where
$m=11$, each phase operation uses $42$ CNOTs and each increment
$29\cdot11-59=260$: in total $604=66\cdot11-122$, below $726$.
\end{proof}

\paragraph{A Consequence: Independence of the Qubit Ordering.}\label{sec:ordering}
Because $C^{N-1}(Z)$ is symmetric in its qubits (Section~\ref{sec:model}),
the assignment of the $N$ qubits to positions on the line is
arbitrary, and moving the two Hadamard gates from $b$ to any qubit
$t$ makes $t$ the target. The construction therefore applies, without
SWAP insertion, to any device whose coupling graph contains a path
through the $N$ qubits, such as the line, square-grid, and heavy-hex
layouts of Section~\ref{sec:evaluation}.

\subsection{Sources of the CNOT Reduction}\label{sec:why-short}
The savings come primarily from the increment rather than
from routing an existing construction more efficiently. In the
even-width case of Huang and Palsberg's scheme, the two increments
account for the leading $120N$ term in its $124N$ CNOT
count~\cite{huang2024conditional}
(Figure~\ref{fig:hp24-structure} in
Appendix~\ref{sec:increment-details}). Our increment uses at most
$29m$ CNOTs on $m$ address bits while respecting line connectivity.
Four design choices of Stage~4 account for this difference.

First, the increment may add input-dependent phases. An exact
increment also fixes the phase of each basis state. By
Lemma~\ref{lem:cancellation}, ours needs only the correct address
permutation, so it can use relative-phase Toffoli gates, which take
three adjacent CNOTs when the target is the middle qubit and five
when it is an endpoint. The block $\TOGGLE$ may likewise introduce phases.
The final circuit must, however, use the adjoint of the \emph{actual}
increment circuit. A different circuit with the same basis-state
permutation would not necessarily cancel these phases.
Second, the inactive branch is unconstrained, so the endpoint bit can
store the carry condition between $\TOGGLE$ and $\LOWINC$, and no additional
qubit initialized to zero is necessary. The price, by
Equation~\eqref{eq:carry-difference}, is a high register that
decreases when $b=0$ and $f(L)=1$, which the inverse increment
undoes.
Third, the temporary addend $h(L)$ is read from the existing bits of
$L$, which need not be initialized to zero, and it cancels exactly
between $\RIPPLE$ and $\RIPPLE^\dagger$. Each ripple uses $13s-9$ CNOTs for even
$m$ or $13s-12$ for odd $m$, a leading cost of $26s$ for the pair.
Fourth, the interleaved order of Equation~\eqref{eq:layout} places
each low bit, high bit, and carry position needed by a cell on three
consecutive qubits, while the low-register ripple in $\LOWINC$ traverses the
same order in reverse. No SWAP network is needed.

Further savings arise by combining consecutive CNOT sweeps.
In block $\LOWINC$, shared sweeps cancel or merge, reducing its count to
$24a-23$ CNOTs rather than the cost of two independent adders
(Lemma~\ref{lem:block-R}). Together, the two ripples, the toggle, and
$\LOWINC$ yield the leading $29m$ count of Lemma~\ref{lem:increment}.
Since $\PHASEUP$ also uses only adjacent CNOTs, the complete construction
requires no separate routing pass. Section~\ref{sec:evaluation}
compares this benefit with the intrinsic savings in CNOT synthesis by
including baselines under unrestricted connectivity.

\subsection{Specialized Constructions for Small Widths}\label{sec:small-widths}
The linear construction does not minimize the CNOT count at every
width: for small $N$, two other exact constructions are more
economical.

\paragraph{Incrementing the Entire Register.}
Instead of reserving an endpoint bit, we may apply the four
operations of the Toffoli example to all $N$ qubits. We call the
result the \emph{whole-register construction}. In this paragraph, let
$D=2^N$, let $\INCt_N$ increment the entire register modulo $D$ up
to phases, and let $\PHASEUP_N\ket{x}=e^{i\pi x/D}\ket{x}$. By
Lemma~\ref{lem:cancellation}, the input-dependent phases of $\INCt_N$
cancel, and the calculation of
Equation~\eqref{eq:worked-phase-trace} gives
$\INCt_N^\dagger\,\PHASEUP_N^\dagger\,\INCt_N\,\PHASEUP_N
=e^{-i\frac{\pi}{D}}\,C^{N-1}(Z)$. The operation $\PHASEUP_N$ is a
product of single-qubit phase gates and requires no CNOTs.

We implement $\INCt_N$ using conditional flips on suffixes of
$N,N-1,\ldots,3$ qubits, each realized up to phases with
$6r-13$ adjacent CNOTs on $r$ qubits~\cite{zindorf2025lnn},
followed by one CNOT (Appendix~\ref{sec:cyclic-variant}). The two
increments therefore use
$6N^2-20N+18$ adjacent CNOTs: $34$ at $N=4$ and $418$ at
$N=10$. Although this cost is quadratic, it is below
Equation~\eqref{eq:general-cost} for $N\le11$.

\paragraph{Circuits Based on Parity Phases.}
For $N\le6$, a direct construction using parities is cheaper
still. Let $\zeta=e^{i\frac{\pi}{4}}$. For bits $a,b,c$,
the identity $x\oplus y=x+y-2xy$ gives
\begin{equation}\label{eq:seven-parities}
 4abc=a+b+c-(a\oplus b)-(b\oplus c)-(a\oplus c)+(a\oplus b\oplus c).
\end{equation}
Because $\zeta^{4abc}=(-1)^{abc}$, this identity expresses $C^2(Z)$
as seven phases, one for each nonzero parity of the three input
bits. Applying $P(\pm\frac{\pi}{4})$ to a qubit holding parity
$x$ contributes $\zeta^{\pm x}$, and CNOTs change which parity each
qubit holds. A circuit that visits all seven parities, applies the
appropriate phase at each, and restores the bits is therefore an
exact $C^2(Z)$. The line
circuit that repeats $\CX(A,B)$, $\CX(B,C)$ four times does so using eight CNOTs
(Figure~\ref{fig:toffoli-motivation}(b) and
Appendix~\ref{sec:exact-parity-toffoli}).

The same approach expresses $C^{N-1}(Z)$ through phases
$\pm\frac{\pi}{2^{N-1}}$ on all $2^N-1$ nonzero parities.
Searching over CNOT orders yields exact circuits, the \emph{parity
circuits}, with $8$, $18$, $41$, and $95$ adjacent CNOTs for
$N=3,4,5,6$, respectively (Appendix~\ref{sec:parity-details}).
Because the number of parities doubles with each additional qubit,
this construction ceases to be competitive at $N=7$.

\paragraph{The Library.}
We call the collection of the three constructions \emph{our
library}. It selects the least expensive construction at each
width, and therefore retains the bound of $66(N-1)$ adjacent
CNOTs for every $N\ge4$. All circuits with $N\le11$ are
independently checked as full matrices
(Section~\ref{sec:verification}).

\subsection{One Clean Helper Qubit}\label{sec:helper}
With one helper qubit prepared in $\ket{0}$, the cost on a line drops
further. For every $n\ge4$ controls, a line of $n+2$ qubits admits an
exact conditional with $10n-12$ adjacent CNOTs that returns the helper
qubit to $\ket{0}$ (Theorem~\ref{thm:helper},
Appendix~\ref{sec:helper-appendix}, formalized in Lean~4). The circuit arranges on a line the ladder of conjunctions
into conditionally clean qubits of Khattar and
Gidney~\cite{khattar2024conditionally}, whose circuit uses $6n-6$ CNOTs
with unrestricted connectivity. Compiled with the protocol of
Section~\ref{sec:setup}, their circuit needs $1.1\times$--$1.5\times$
as many CNOTs as ours on a line for $4\le n\le32$, and up to
$1.4\times$ on the heavy-hex lattice for $n\ge6$. On the $6\times6$
grid it is smaller up to 12 controls and larger from 24. With a
borrowed helper qubit, the best line count we know is
$12n-12$~\cite{zindorf2025lnn}.

\section{T-Gate Complexity under Clifford+T Synthesis}
\label{sec:t-complexity}

Our construction achieves a linear CNOT count by allowing arbitrary
single-qubit gates. In fault-tolerant quantum computing, these gates
must be approximated using Clifford and T gates. We therefore bound
the number of T gates and rotations of our construction, and estimate
its T-gate cost at a prescribed precision.

\subsection{Accounting for Non-Clifford Gates}

Clifford circuits can be generated using $H$, $S=P(\pi/2)$,
and CNOT. The $X$ gate is also Clifford, since $X=HS^2H$.
We write $T=P(\pi/4)$ for the single-qubit T gate. The
\emph{T count} includes both $T$ and
$T^\dagger$, each counted as one gate, since
$T^\dagger=S^\dagger T$.

To account for non-Clifford operations, we first express a
circuit using Clifford gates and phase gates $P(\phi)$.
We distinguish two types of phase gates. Let $T_0$ denote
the number of gates whose angles are odd multiples of $\pi/4$.
Each can be implemented using one T gate and Clifford gates.
Let $R$ denote the number of remaining phase gates whose
angles are not multiples of $\pi/4$. These rotations require
approximation over the Clifford+T basis.

The counts $T_0$ and $R$ depend on how phase gates are combined
before synthesis. For example, two consecutive $P(\pi/8)$
gates on the same qubit combine into a single T gate, giving
$T_0=1$ and $R=0$ rather than $R=2$. Phase gates also commute
with a CNOT when acting on its control qubit, allowing phases
to be combined across such gates. We apply these
phase-combination rules uniformly to all circuits in our
evaluation, retaining every nonzero rotation regardless of
the magnitude of its angle.

\subsection{Non-Clifford Cost of Our Construction}

The increment in our linear construction is built from
relative-phase Toffoli gates, controlled Hadamard gates, and
ripple-carry cells. Each cell can be implemented using
Clifford+T gates with a constant T count. Since the
construction contains linearly many such cells, their
combined contribution satisfies $T_0\le36(N-1)$, without
requiring arbitrary-angle rotations. The rotations that
must be synthesized occur in the phase operations $F$
and $F^\dagger$, together with the final correction
$P_b(\theta)$.

Recall that the address register contains $m=N-1$ qubits.
Each controlled phase in $F$ is decomposed into phases
on $b$, on an address qubit, and on their parity.
The phases acting on $b$ can be combined into a single
gate. Consequently, $\PHASEUP$ contains at most $2m+1$
single-qubit phase gates. Including $\PHASEUP^\dagger$ and
the final correction gives at most $4m+3=4N-1$
candidate rotations requiring synthesis. Some of these
gates are Clifford, while others can be combined, so
the actual rotation count $R$ may be smaller.

For the whole-register construction used at small widths,
the only rotations occur in $\PHASEUP_N$ and $\PHASEUP_N^\dagger$, giving
at most $2N$ rotations. Its fixed T count is not covered by the
bound $T_0\le36(N-1)$, which applies to the linear construction.

\subsection{Precision and T-Gate Cost Model}

The construction of Section~\ref{sec:library} is exact when
arbitrary single-qubit gates are available. Compiling its
rotations into Clifford+T gates introduces approximation
error, which must be bounded for the complete circuit.
We measure this error in operator norm, allowing an
overall phase, and let $\varepsilon$ denote the desired
precision.

If the $j$th rotation is approximated with error at most
$\delta_j$, the total error is bounded by $\sum_j\delta_j$,
because unitary operators have norm one. Thus, for $R>0$,
assigning each rotation the same tolerance
$\delta=\varepsilon/R$ guarantees an overall error
of at most $\varepsilon$.

We use the rotation-synthesis algorithm of Ross and
Selinger~\cite{ross2016optimal}, which typically produces
a circuit with
$3\log_2(1/\delta)+O(\log\log(1/\delta))$
T gates per rotation, without helper qubits.
Retaining the leading term gives the following
estimate for a circuit containing $T_0$ fixed T gates
and $R$ rotations:
\begin{equation}\label{eq:t-model}
 \widehat T(\varepsilon)=
 \begin{cases}
 T_0+3R\log_2(R/\varepsilon),&R>0,\\
 T_0,&R=0.
 \end{cases}
\end{equation}

Since both $T_0$ and $R$ are $O(N)$, the estimated
T-gate complexity of our linear construction is
$O(N\log(N/\varepsilon))$.

Equation~\eqref{eq:t-model} estimates the cost of a
particular synthesis strategy. It is not a lower bound
on the minimum T count. For a consistent comparison,
we retain all nonzero rotations and apply the same
synthesis model to every scheme in the evaluation.

\section{Evaluation}\label{sec:evaluation}
We compare our construction with existing helper-free schemes in
CNOT count, in estimated T count, and on quantum processors, and we
separate the CNOTs of a circuit from those added by routing.

\subsection{Experimental Setup}\label{sec:setup}
\paragraph{Baselines.}
We compare against four existing constructions of the $N$-qubit
conditional that, like ours, use no helper qubits. HP24 denotes the
scheme of Huang and Palsberg~\cite{huang2024conditional}, and Vale
denotes the scheme of Vale et al.~\cite{vale2024decomposition}. We use
their implementations in Qiskit~2.3.1~\cite{javadiabhari2024qiskit}. dSP22 is the linear-depth
construction of da Silva and Park~\cite{dasilva2022linear}, obtained
from qclib~\cite{qclib}. The fourth baseline is the helper-free
decomposition of Cirq~1.7~\cite{cirq}, based on Barenco et al.~\cite{barenco1995elementary}.
From 18 qubits onward, Cirq drops rotations below a numerical
threshold, making its circuit approximate without changing its CNOT
count. The built-in tket decomposition~\cite{sivarajah2021tket} has a
CNOT count within two of dSP22 at every width tested.

HP24 has linear CNOT complexity, whereas the other three baselines
have quadratic CNOT complexity. Table~\ref{tab:summary} reports the
exact counts of the circuits as the libraries emit them. We checked
the formulas through 64 qubits. They apply from 23 qubits for HP24
(below that, Qiskit emits other variants of the scheme), 8 for Vale,
3 for dSP22, 5 for Cirq, and 12 for ours. The counts in the remainder
of this section are taken after compilation, which removes further
CNOTs: for dSP22 with unrestricted connectivity, 2 at $N=8$ and 624
at $N=33$. Unless otherwise specified, \emph{the best baseline} is the
one with the smallest CNOT count among these four for the
configuration under consideration.

\paragraph{Our circuits.}
Our library selects the construction with the fewest CNOTs at each
width: parity-based circuits for up to six qubits, the whole-register
increment for 7--11 qubits, and the linear construction from 12 qubits
onward. The emitted circuits incorporate local cancellations and may
therefore use fewer CNOTs than the bounds derived in
Section~\ref{sec:together}.

\paragraph{Connectivity graphs.}
We consider four layouts. The first allows interactions between any
pair of qubits, as in trapped-ion devices~\cite{pino2021qccd}. The
second is a $6\times6$ square grid, representative of Google's
processors~\cite{arute2019supremacy}. The third is a 57-qubit heavy-hex
lattice with at most three neighbors per qubit, representative of
IBM's processors~\cite{chamberland2020heavyhex}. The fourth is a line
of exactly $N$ qubits. For the square grid and heavy-hex lattice, the compiler may
use otherwise idle qubits for placement and routing.

\paragraph{Compilation and measurement.}
Unless stated otherwise, we compile with Qiskit optimization level~3
and LightSABRE~\cite{li2019sabre,zou2024lightsabre}, using 20 layout
trials and 20 routing trials, to the basis
$\{\mathtt u,\mathtt{cx}\}$. For each configuration, we use seeds
7, 19, and 31 and report the smallest CNOT count. A circuit executed
once may finish with a different physical assignment of qubits.
For a repeated loop body, however, the assignment must be restored
between iterations. We implement and count the necessary permutation
corrections.

\subsection{Effect of Connectivity on CNOT Count}
\label{sec:layout-study}
\begin{figure}[t]
\centering
\includegraphics[width=\linewidth]{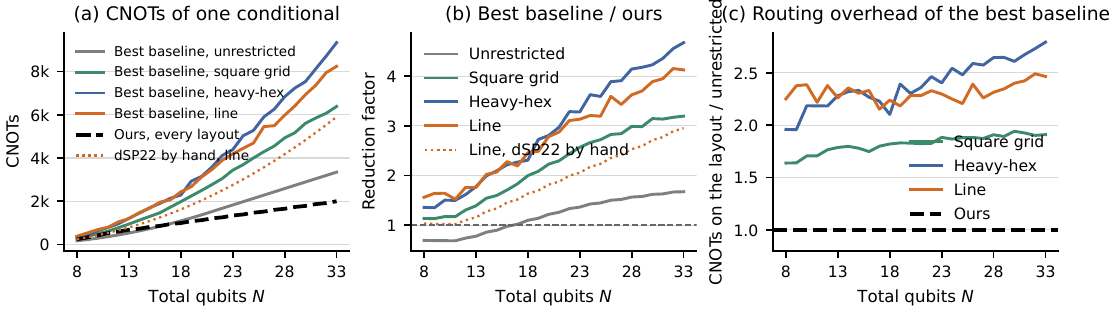}
\caption{CNOT costs of a single conditional across four layouts.
(a) CNOT counts of the best baseline on each layout and of our circuit,
whose count is independent of the layout. (b) Ratio of the best
baseline's CNOT count to ours. Values above the dashed line favor our
construction. (c) Ratio of the best baseline's count on a restricted
layout to its count with unrestricted connectivity, showing the
additional cost associated with the layout. The dotted curves show
dSP22 placed on a line by hand (Section~\ref{sec:compiler-study}).}
\Description{Three line plots over 8 to 33 qubits. Baseline CNOT
counts grow fastest on the heavy-hex lattice and the line. The ratio
to our count rises with width and is largest on the sparsest layouts.
The baselines need about twice as many CNOTs on a restricted layout as
without one.}
\label{fig:layout-study}
\end{figure}

We first measure the effect of the coupling graph on a single
conditional. For each width from 8 to 33 qubits, we compile all four
baselines to each layout. Our circuit requires no such mapping: we
assign its qubits to a path in the coupling graph and execute its
gate list unchanged. Figure~\ref{fig:layout-study} compares the
resulting CNOT counts.

With unrestricted connectivity, the best baseline uses fewer CNOTs
through 16 qubits: at $N=8$, it uses 168 CNOTs compared with our 242.
Our circuit becomes smaller from 17 qubits onward, requiring
$1{,}998$ CNOTs at $N=33$ compared with $3{,}346$ for the best
baseline. On each restricted layout, our circuit uses fewer CNOTs at
every width tested. The reduction ranges from $1.13\times$ to
$3.20\times$ on the grid (geometric mean $2.07\times$), from
$1.35\times$ to $4.68\times$ on heavy-hex ($2.72\times$), and from
$1.52\times$ to $4.15\times$ on the line ($2.64\times$).
Table~\ref{tab:summary} reports the comparison with each baseline
separately: our circuit is smaller than all four at each of the 26
widths on all three restricted layouts.

The difference is largely attributable to nonlocal interactions in
the baseline circuits. Of the 528 possible qubit pairs at $N=33$,
HP24 uses CNOTs on 173, Vale on 209, Cirq on 257, and dSP22 on all
528. In HP24, dSP22, and Cirq, at least one qubit interacts with all
32 others. On sparse coupling graphs, many such interactions require
routing, often through SWAP gates, each of which decomposes into three
CNOTs. Figure~\ref{fig:layout-study}(c) quantifies this overhead:
relative to unrestricted connectivity, the best baseline requires
$1.82\times$ as many CNOTs on the grid, $2.38\times$ on heavy-hex,
and $2.31\times$ on the line, on geometric mean. For HP24 alone the
factor on the line is $3.29\times$.

By contrast, our construction uses CNOTs between only $N-1$ distinct
pairs, which form a path, so its CNOT count is identical on all four
layouts (Section~\ref{sec:together}).

This comparison concerns known constructions, not optimal circuits.
A linear CNOT count is asymptotically optimal: the interaction graph
of an $N$-qubit conditional must connect all $N$ qubits, which takes
at least $N-1$ two-qubit gates.

\subsection{Layout Synthesis and Hand Placement}
\label{sec:compiler-study}
\begin{figure}[t]
\centering
\includegraphics[width=\linewidth]{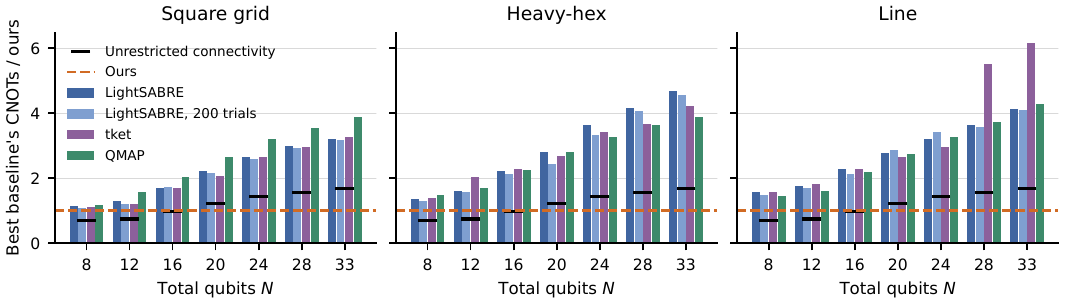}
\caption{Comparison of four layout synthesizers on the baselines.
Each bar shows the smallest CNOT count obtained from HP24, Vale, and
dSP22 with a given synthesizer, divided by the CNOT count of our
circuit placed directly on a path (dashed line). Black marks give the
baseline counts under unrestricted connectivity as a reference for
routing overhead.}
\Description{Three bar charts, for the grid, the heavy-hex lattice,
and the line, at seven widths. All bars are above one and grow with
width. The four synthesizers give similar heights.}
\label{fig:compiler-study}
\end{figure}

We assess sensitivity to layout synthesis using three alternatives
to the default LightSABRE configuration: LightSABRE with 200 layout and 200
routing trials, the placement and routing in
tket~\cite{sivarajah2021tket}, and the heuristic mapper in
MQT~QMAP~\cite{zulehner2019mapping}. Each synthesizer maps HP24,
Vale, and dSP22 at seven widths to the three restricted layouts.
We then apply Qiskit optimization level~3 to the mapped circuits.
Figure~\ref{fig:compiler-study} reports, for each synthesizer, the
smallest CNOT count among these three baselines relative to ours.

Using the best result among the four synthesizers reduces the default
baseline count by at most $7\%$ on the grid, $8\%$ on the line, and
$17\%$ on heavy-hex. Our circuit, which is placed on a path without
layout optimization, nevertheless uses fewer CNOTs in all 21
layout--width combinations. The reduction ranges from $1.10\times$
(grid, $N=8$) to $4.10\times$ (line, $N=33$), with geometric means
of $1.96\times$ on the grid, $2.42\times$ on heavy-hex, and
$2.48\times$ on the line.

The black marks in Figure~\ref{fig:compiler-study} show the baseline
counts with unrestricted connectivity. From 17 qubits onward, even
these reference counts exceed ours: closing the gap at larger widths
would require improvements to the underlying circuit, not merely a
different routing strategy.

\paragraph{Hand placement.}
Circuit-specific placement can outperform general-purpose mapping. dSP22 applies a controlled
rotation between every qubit pair in each of four passes. Saeedi and
Pedram~\cite{saeedi2013linear}, whose construction underlies dSP22,
observed that a pass can be implemented on a line by moving a qubit
through a sequence of SWAPs and interacting with each qubit it passes.
We implemented this placement and verified the resulting circuit as a
matrix. After optimization, its CNOT count is $6N^2-19N+18$ through
22 qubits and slightly smaller at larger widths, improving on the
best automated mapping result by $26\%$--$32\%$. It is the
strongest line baseline in our comparison.

Our circuit nevertheless uses fewer CNOTs at every width from 3 to
33 qubits. The difference is only $2\%$--$3\%$ between 8 and 11
qubits, where our selected constructions are also quadratic, but
grows with width. At 33 qubits the reduction is $2.95\times$. The
geometric mean over 8--33 qubits is $1.76\times$.

\subsection{CNOT Savings in Quantum Programs}
\label{sec:programs}
\paragraph{Reproducing the benchmark suite of Huang and Palsberg.}
We first reconstruct all 42 configurations from their
study~\cite{huang2024conditional}: individual conditionals on
8--33 qubits, Grover's search on 8--15 qubits, and cyclic quantum
walks on 8--15 qubits. Each Grover iteration contains two
conditional phase flips. A quantum-walk step applies a coin operator
and a controlled increment, implemented as a cascade of conditionals
of different widths. Each loop body is compiled once for a fixed
qubit placement, and the total CNOT count includes all repetitions.

Our circuits use fewer CNOTs than the best baseline in all
42 configurations (Figure~\ref{fig:cnot-results} in
Appendix~\ref{sec:appendix-evaluation}). The geometric-mean
reductions are $3.07\times$ for single conditionals, $1.98\times$
for Grover's search, and $1.92\times$ for quantum walks. The smallest
reduction across these configurations is $1.75\times$. The advantage
for single conditionals is larger here than in
Section~\ref{sec:layout-study} because the suite treats every program
as a loop body, including a single conditional, and charges for
restoring the qubit assignment.

\paragraph{Comparison with hand placement.}
We also evaluate all three program families using the hand-placed
circuit from Section~\ref{sec:compiler-study}, allowing
permutations to cancel whenever the program structure permits it. In
Grover's search, the two conditionals in an iteration use a circuit and
its inverse. In a quantum walk, we group two steps, exploiting the
fact that any qubit may be the conditional's target. Neither case
requires additional SWAPs.

Our construction still uses fewer CNOTs in all 42 configurations,
although the margins at these widths are smaller. The reduction
ranges from $1.02\times$ to $1.33\times$ for Grover (geometric
mean $1.11\times$), from $1.07\times$ to $1.17\times$ for quantum
walks ($1.11\times$), and from $1.07\times$ to $3.00\times$ for
single conditionals ($1.81\times$, where Section~\ref{sec:compiler-study}
reports $1.76\times$ without the restoration charge). The Grover and
walk widths are near the crossover between quadratic and linear
constructions. The remaining experiments use the four baselines as compiled.

\paragraph{Additional application benchmarks.}
We include 22 further programs from three sources. The first is one
step of the qubitized walk operator for Hamiltonian
simulation~\cite{low2019qubitization} on transverse-field Ising rings
of 4, 8, and 16 sites, which selects Hamiltonian terms using
conditionals. The second is table lookup, as used in windowed
arithmetic for factoring~\cite{gidney2021factor}, with 3--7 address
qubits and one conditional per address. The third is 14 programs from
QASMBench~\cite{li2023qasmbench}, with 6--28 qubits, at most 50
Toffoli or Fredkin gates, and no reset.
All 22 programs are compiled to a line.

Figure~\ref{fig:program-suite} in
Appendix~\ref{sec:appendix-evaluation} shows that the results depend on
conditional width. Qubitization and table
lookup contain conditionals on 4--8 qubits, for which our library
reduces CNOT counts by $1.50\times$--$1.92\times$ (geometric means
$1.55\times$ for qubitization and $1.76\times$ for table lookup). By
contrast, the
largest conditional in each QASMBench program is a Toffoli gate.
These programs exercise only our eight-CNOT Toffoli, a known circuit,
and need $6\%$ more CNOTs on geometric mean ($0.85\times$ to
$1.01\times$).
Under unrestricted connectivity, the best baselines use fewer CNOTs
in all 22 programs, with ratios from $0.70\times$ to $0.93\times$:
for these small conditionals, the advantage of our library is tied
to the restricted layout.

\subsection{Estimated T-Gate Cost at Fixed Precision}\label{sec:t-evaluation}
We apply a common non-Clifford cost model to all schemes. For widths
from 8 to 33 qubits, we translate our circuit and the four baselines
with Qiskit optimization level zero to the basis
$\{\mathrm{CNOT},H,X,\sqrt X,\sqrt X^\dagger,P(\phi)\}$, in which
every gate except a general $P(\phi)$ is Clifford.
We combine phases on the same qubit and across CNOT controls as
described in Section~\ref{sec:t-complexity}, then count the fixed
T gates $T_0$ and the remaining rotations $R$.

All rotation angles are dyadic multiples of $\pi$. We recover their
fractions from the numerical angles and add them exactly, retaining
small nonzero rotations. At $N=33$, for example, the correction angle
is $\pi/2^{32}$. At larger widths, dSP22 and Cirq emit sums of
angles whose small terms can fall below double-precision resolution.
We round these angles to the nearest multiple of $\pi/2^{46}$,
which can only lower their reported counts. Routing is omitted from
this comparison because SWAP gates are Clifford.

\begin{figure}[t]
\centering
\includegraphics[width=\linewidth]{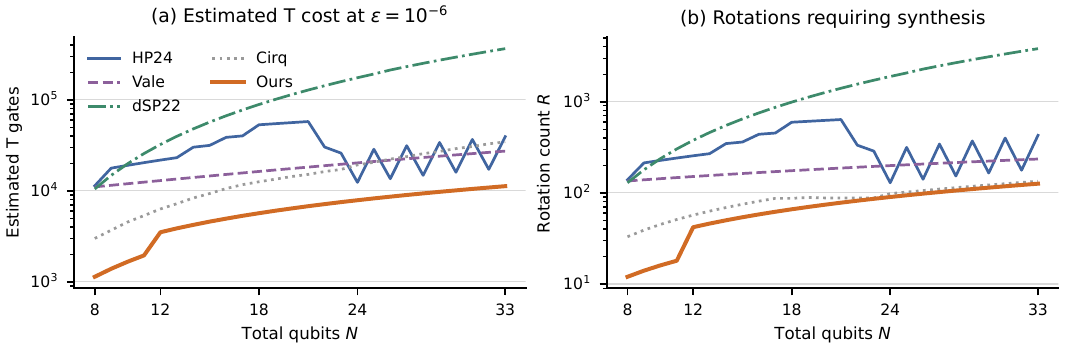}
\caption{Non-Clifford resources of our circuit and the four baselines
on 8 to 33 qubits: (a) estimated T counts from
Equation~\eqref{eq:t-model} at $\varepsilon=10^{-6}$ and (b) numbers
of rotations $R$ that require synthesis.}
\Description{Two line plots show estimated T counts and rotation
counts for the four baselines and ours. Our estimated cost is below
all baselines at all tested widths.}
\label{fig:t-results}
\end{figure}

At $\varepsilon=10^{-6}$, our estimated T count is lower than that
of every baseline at all 26 widths (Figure~\ref{fig:t-results}).
Relative to the best baseline, the reduction ranges from
$1.57\times$ to $2.74\times$, with geometric mean $2.14\times$.
Table~\ref{tab:summary} reports the ratios for the individual schemes.
At $N=33$, the estimates are $11{,}248$ T gates for ours,
$27{,}313$ for Vale, $34{,}541$ for Cirq, $39{,}382$ for HP24,
and $364{,}733$ for dSP22. Cirq is the closest competitor at 17 of
the 26 widths.

Rotation synthesis dominates our estimate: at $N=33$, our circuit
has $T_0=1{,}076$ and $R=126$.

Tightening $\varepsilon$ from $10^{-3}$ to $10^{-10}$ reduces the
geometric-mean ratio from $2.38\times$ to $1.96\times$, but
our estimate remains lower at every tested width
(Figure~\ref{fig:t-precision} in
Appendix~\ref{sec:appendix-evaluation}). These numbers are estimates for individual
conditionals under a common rotation-synthesis model. They do not
account for magic-state factories, T depth, scheduling, or
optimizations across multiple conditionals.

\subsection{Experiments on Quantum Hardware}\label{sec:hardware}
We also executed our circuits and HP24 on four IBM quantum processors,
three with heavy-hex connectivity (ibm\_fez, ibm\_marrakesh,
ibm\_pittsburgh) and one with a square grid (ibm\_chicago), and dSP22
on two of them. All versions of a program are compiled with Qiskit
optimization level~3 and executed in the same job with $2{,}000$
shots. We report the Hellinger fidelity between the measured and ideal
output distributions. For a conditional with all controls set to one,
this equals the probability of the correct outcome.

\begin{figure}[t]
\centering
\includegraphics[width=\linewidth]{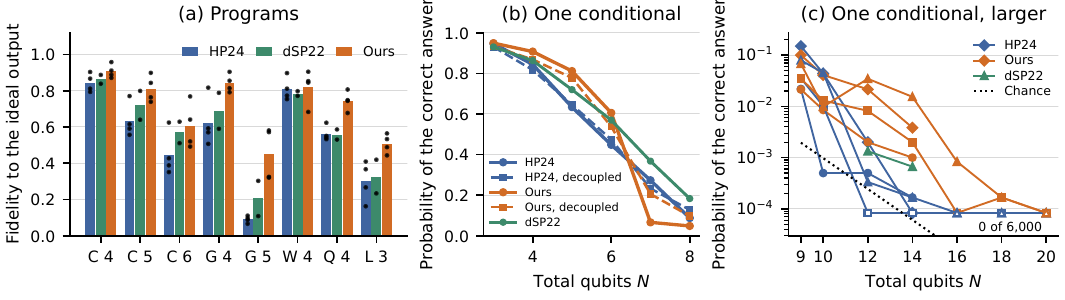}
\caption{Executions on IBM quantum processors. (a) Fidelity with the
ideal output distribution. Bars show means over the devices (four for
HP24 and ours, two for dSP22) and dots the individual devices. C: a
single conditional with all controls set, G: Grover's search, W:
quantum walk, Q: qubitization, L: table lookup. The number gives the
qubit count (for Q the number of sites, for L the number of address
qubits). (b) A single conditional, averaged over the devices, without
and with dynamical decoupling. (c) Larger conditionals with dynamical
decoupling and $6{,}000$ shots on four devices (16 to 20 qubits on
two, dSP22 on one). Open markers indicate that no shot was correct.}
\Description{Three panels. Bars show higher fidelity for our circuits
on conditionals of 4 to 6 qubits, Grover, qubitization and lookup. A
line plot shows the success probability falling with width, with the
baseline ahead at 7 and 8 qubits. A logarithmic plot shows our success
probability above chance up to 14 qubits and the baseline at or near
chance from 12 qubits.}
\label{fig:hardware}
\end{figure}

Figure~\ref{fig:hardware}(a) reports programs built from conditionals
on 4--6 qubits. Our circuits achieve the highest fidelity on every
device for conditionals on 4 and 5 qubits, for Grover's search on 4
and 5 qubits, for table lookup, and for the qubitization step.
Compared with HP24, the average fidelity is $0.45$ against $0.09$ for
Grover's search on 5 qubits, $0.74$ against $0.56$ for qubitization,
and $0.51$ against $0.30$ for table lookup. On the two devices where
dSP22 ran, Grover's search on 5 qubits reaches $0.40$ for ours and
$0.21$ for dSP22. At 6 qubits ours is ahead of HP24 and level
with dSP22, and the 4-qubit quantum walk shows no consistent
difference.

For larger conditionals, where the library uses the linear
construction, all success probabilities are small
(Figure~\ref{fig:hardware}(c)). At 12 qubits, our circuit is above
uniform noise on all four devices (207, 129, 49, and 12 correct
outcomes in $6{,}000$ shots, against an expected $1.5$) and HP24 on
one (2, 12, 0, and 3). At 14 qubits ours is on all four (92, 23, 12,
and 6) and HP24 on none. In a separate run that includes dSP22, the
counts at 12 and 14 qubits are 78 and 24 for ours, 8 and 4 for dSP22,
and 2 and 2 for HP24. At 16 qubits ours is above noise on one device,
and at 18 and 20 qubits no circuit is.

From 7 to 9 qubits, where our library selects the whole-register
circuit, the baselines have the higher success probability, although
our circuit has the fewest two-qubit gates: at 7 qubits, $0.07$ for
ours compared with $0.27$ for HP24 on four devices, and $0.10$
compared with $0.37$ for dSP22 on two. Dynamical decoupling narrows
the gap to HP24 but does not close it
(Figure~\ref{fig:hardware}(b) and
Appendix~\ref{sec:appendix-evaluation}), which points to the
dephasing of idle qubits.

\subsection{Formal and Numerical Validation}\label{sec:verification}
We formalized Theorem~\ref{thm:general-construction}, the CNOT bound
of Equation~\eqref{eq:general-cost}, and the bounds
$T_0\le36(N-1)$ and $R\le4N-1$ of Section~\ref{sec:t-complexity}
in Lean~4 with Mathlib, using the gate lists of
Appendix~\ref{sec:increment-details}. The formalization also covers
Theorem~\ref{thm:helper} and all four baselines. For Huang and Palsberg's
circuit~\cite{huang2024conditional}, it establishes correctness for
$N\ge6$, the CNOT counts of Table~\ref{tab:summary}, and its T-gate
and rotation counts ($100N-170$ and $6N-15$ for even $N$, and
$100N-276$ and $14N-35$ for odd $N$). The formalized dSP22, Vale as emitted by
Qiskit, and Cirq with exact gates implement the conditional for
$N\ge3$, $N\ge2$, and $N\ge4$, respectively. Their CNOT counts
agree with Table~\ref{tab:summary}, with Vale's formula applying
for $N\ge8$ and Cirq's for $N\ge5$.

We independently check the generated gate lists with a separate
simulator: every local increment cell on all basis states, the
increment of Lemma~\ref{lem:increment} as a full matrix for
$4\le m\le10$, the complete circuits from all three constructions as
full matrices for $N\le11$, and on a random state vector for
$12\le N\le22$. For every $4\le N\le64$, each emitted CNOT acts on
adjacent qubits and the total count is at most $66(N-1)$.

\subsection{Limitations}\label{sec:limitations}
Our main construction addresses the setting without helper qubits.
With a borrowed adjacent qubit, the line construction of Zindorf and
Bose~\cite{zindorf2025lnn} is smaller. In a quantum walk, where every
conditional except the widest has an idle adjacent qubit, it would
save $1.36\times$--$2.62\times$ per step.
With unrestricted connectivity, the best baseline uses fewer CNOTs up
to 16 qubits, and on a line the hand-placed dSP22 is within $4\%$ of
ours from 7 to 11 qubits. Programs whose largest conditional is a
Toffoli gate do not benefit. The T counts are estimates under one
synthesis model. On devices, our circuits lose to both baselines at 7
to 9 qubits, and each configuration was run once per device.

\section{Related Work}

\paragraph{Quantum conditional synthesis.}
Barenco et al.\ established exact quadratic-size constructions
without helper qubits~\cite{barenco1995elementary}.
Gidney subsequently showed how to obtain a linear-size
construction by combining phase operations with an increment
and its inverse~\cite{gidney2015quantum}. Building on this idea,
Huang and Palsberg developed a linear-size circuit requiring
$124N-214$ or $132N-358$
CNOTs~\cite{huang2024conditional}. Other constructions without
helper qubits include the linear-depth, quadratic-size circuit
of da Silva and Park~\cite{dasilva2022linear} and the
decomposition based on the multi-controlled gates of Vale
et al.~\cite{vale2024decomposition}, as implemented in Qiskit.
With Cirq's decomposition, these are our four baselines. All
assume unrestricted connectivity.

Existing constructions designed for line connectivity without
helper qubits have quadratic CNOT complexity. Saeedi and
Pedram~\cite{saeedi2013linear} use chains of SWAP gates to
realize interactions along a line. Their construction also
underlies the circuit of da Silva and Park. Arsoski proposes
an alternative based on the quantum Fourier
transform~\cite{arsoski2024qft}. Our construction retains
the phase--increment structure of Huang and Palsberg's
approach, but allows the increment to introduce
input-dependent phases that subsequently cancel. This
relaxation enables a linear-size implementation using only
adjacent CNOTs. Zindorf and Bose~\cite{zindorf2025lnn}
give a line construction for a conditional with $n$ control
qubits among $k$ qubits, using at most $4k+8n-16$ CNOTs
when a borrowed qubit is available. We use their
relative-phase gates in our increment, but require no
borrowed qubit.

\paragraph{Layout synthesis and circuit optimization.}
Layout synthesizers, including
SABRE~\cite{li2019sabre,zou2024lightsabre},
tket~\cite{sivarajah2021tket}, and
QMAP~\cite{zulehner2019mapping}, map circuits to hardware
connectivity graphs by inserting SWAP gates. Our construction
needs no routing on any path of $N$ qubits, and can serve as a
library implementation of conditionals in compilers, including
verified optimizers such as VOQC~\cite{hietala2021voqc} and
equivalence-based optimizers such as Quartz~\cite{xu2022quartz}.

\section{Conclusion}

We have shown that line connectivity suffices to implement
an exact $N$-qubit conditional using at most $66(N-1)$
CNOTs and no helper qubits. All CNOTs act on adjacent
qubits, and the leading coefficient of the CNOT count is
approximately half that of Huang and Palsberg's linear-size
construction, which assumes unrestricted connectivity.
Compared with the best of four existing schemes after
compilation, our circuit reduces the CNOT count by factors of
$2.6$, $2.7$, and $2.1$ on a line, a heavy-hex lattice, and a
square grid, on geometric mean. Against the strongest quadratic
construction placed on a line by hand, the reduction is
$1.8\times$ on geometric mean and $3.0\times$ at 33 qubits.
Linear CNOT complexity thus does not require unrestricted
connectivity, without a helper qubit or with one. Lowering the
coefficient of $66$ remains an open problem.

\paragraph{AI Use.}
Claude and ChatGPT assisted with proofs and formalization. Codex
assisted with implementation, tests, plots, and writing.
\section*{Data-Availability Statement}
The artifact is at
\url{https://anonymous.4open.science/r/PLDI2027LNNCond-EEB7/}.
It contains the circuit generators, the Lean~4 proofs, the baselines,
the benchmark programs with all compiler and device records, and
scripts that regenerate every figure and number in this paper. We
will submit it for Artifact Evaluation.
\label{maintextend}
\bibliographystyle{ACM-Reference-Format}
\bibliography{references}
\clearpage
\appendix

% Gadget names that occur only in this appendix.
\newcommand{\OPEN}{\mathrm{OPEN}}
\newcommand{\FORWARD}{\mathrm{FORWARD}}
\newcommand{\SUFFIX}{\mathrm{SUFFIX}}
\newcommand{\CENTER}{\mathrm{CENTER}}
\newcommand{\CORE}{\mathrm{CORE}}
\newcommand{\SHELL}{\mathrm{SHELL}}
\newcommand{\HEAD}{\mathrm{HEAD}}
\newcommand{\TAIL}{\mathrm{TAIL}}
\section{Details of the Increment and of the Small-Width Circuits}\label{sec:increment-details}
This appendix proves Lemma~\ref{lem:increment}, the increment up to
phases of Section~\ref{sec:counting}, which we restate first. It then
records the structure of Huang and Palsberg's circuit and the details
of the two small-width constructions of
Section~\ref{sec:small-widths}.

\begin{lemma}[Increment up to phases]
\label{lem:generalized:sector-increment}
Let $m\ge3$, $a=\lfloor m/2\rfloor$, and
$s=\lceil m/2\rceil$.  On a line containing $m$ address qubits and one
endpoint qubit $b$ in an arbitrary state, there is a circuit which maps each basis state to one basis state times a
phase, preserves
the computational-basis value of $b$ and increments the address modulo
$2^m$ when $b=1$. Its adjacent
CNOT count is
\begin{equation}\label{eq:generalized:sector-count}
 C_{\rm inc}(m)=\begin{cases}
 29m-50,&m\ge4\text{ even},\\
 29m-59,&m\ge5\text{ odd},\\
 30,&m=3.
 \end{cases}
\end{equation}
\end{lemma}

\paragraph{What the Proof Needs.}
The address is split into a low register $L$ and a high register $U$.
Incrementing the address increments $L$, and it increments $U$ exactly
when all bits of $L$ are one, that is, when the carry condition $f(L)$
holds. The circuit is the sequence $\RIPPLE$, $\TOGGLE$,
$\RIPPLE^\dagger$, $\LOWINC$
(Figure~\ref{fig:carry-example}(a)), and the lemma needs one statement
about each block:
\begin{itemize}
\item The block $\RIPPLE$ adds $h(L)+b$ to $U$
  (Lemma~\ref{lem:block-K}). It is needed twice, because the carry
  into $U$ is the difference between what $\RIPPLE$ adds and what
  $\RIPPLE^\dagger$ subtracts.
\item The block $\TOGGLE$ replaces $b$ by $b\oplus f(L)$
  (Lemma~\ref{lem:block-M}). It is what makes this difference equal
  to the carry.
\item The low-register increment $\LOWINC$ adds one to $L$ and toggles $b$
  by $f(L)$ once more (Lemma~\ref{lem:block-R}), which completes the
  increment and restores $b$.
\end{itemize}
Each lemma also gives the CNOT count of its block. We fix the
conventions, prove the three lemmas, and then put everything together.
The phases that the blocks add cancel in the complete circuit by
Lemma~\ref{lem:cancellation}.

\paragraph{Layout and Conventions.}
Here $b$ is the endpoint controlling the phase operation. The construction uses
no initialized helper qubit.
A relative-phase gate has the stated permutation of basis states but may
multiply them by different phases.
All gate sequences in this appendix are written in execution order, from left to
right, as in the figures. Statements about basis permutations allow an arbitrary diagonal
phase unless explicitly stated otherwise.
The address consists of the low $a$-bit register $L$ and the high $s$-bit
register $U$.  Their logical significance order is $L_0,\ldots,L_{a-1}$ and
$U_0,\ldots,U_{s-1}$, while their physical order is that of
Equation~\eqref{eq:layout}:
the final qubit $U_a$ occurs only when $m$ is odd, and the reversed
placement of $L$ lets the two arithmetic ripples use the same layout in
opposite directions. For $m=4$ the line is $b,L_1,U_0,L_0,U_1$, and for
$m=6$ it is $b,L_2,U_0,L_1,U_1,L_0,U_2$. We write a basis state as
$(L,U,b)$.

\subsection{Updating the High Register}
The first block adds to $U$ a value that depends on $L$ and $b$,
while preserving both. It is a ripple-carry addition in which the
low bits serve as the second summand and the endpoint as the incoming
carry.

\begin{lemma}[Block $\RIPPLE$]\label{lem:block-K}
Let $m\ge3$ and $h(L)=\sum_{j=0}^{s-2}2^jL_{a-1-j}$. There is a
circuit $\RIPPLE$ with the basis action
\[
 \RIPPLE:(L,U,b)\longmapsto(L,U+h(L)+b,b)\pmod {2^s}
\]
whose adjacent CNOT count is
\begin{equation}\label{eq:generalized:moving-high-count}
 C_{\RIPPLE}(m)=\begin{cases}
 13s-9,&m\text{ even},\\
 13s-12,&m\text{ odd}.
 \end{cases}
\end{equation}
\end{lemma}

\begin{figure}[htb]
\centering
\begin{tikzpicture}[x=1cm,y=1cm,font=\scriptsize,
  g/.style={draw,fill=white,inner sep=1.5pt,minimum height=.3cm},
  val/.style={fill=white,inner sep=.6pt,text=orange!55!black},
  cost/.style={text=orange!55!black,font=\scriptsize\bfseries},
  cnot/.pic={\draw (0,0)--(0,#1);\fill (0,0) circle (1.3pt);
     \draw[fill=white] (0,#1) circle (.065);
     \draw (-.065,#1)--(.065,#1);\draw (0,#1-.065)--(0,#1+.065);}]
\foreach \yy in {0,-.42,-.84}{\draw (-.25,\yy)--(.85,\yy);}
\node[g,minimum width=.8cm,minimum height=1.14cm] at (.3,-.42) {$\RTOF$};
\node at (1.02,-.42) {$=$};
\node[anchor=west,font=\small\bfseries] at (-.45,.62) {(a) Relative-phase Toffoli $\RTOF$: 3 CNOTs};
\draw (1.250,0.000)--(6.180,0.000);
\draw (1.250,-0.420)--(6.180,-0.420);
\draw (1.250,-0.840)--(6.180,-0.840);
\node[g] at (1.640,-0.420) {$H$};
\node[g] at (2.100,-0.420) {$P^\dagger$};
\pic at (2.490,0.000) {cnot=-0.420};
\node[g] at (2.850,-0.420) {$P$};
\pic at (3.210,-0.840) {cnot=0.420};
\node[g] at (3.600,-0.420) {$P^\dagger$};
\pic at (3.990,0.000) {cnot=-0.420};
\node[g] at (4.350,-0.420) {$P$};
\node[g] at (4.780,-0.420) {$H$};
\node[val] at (5.565,-0.420) {$q_1{\oplus}q_0q_2$};
\node[left] at (-.25,-0.00) {$q_0$};
\node[left] at (-.25,-0.42) {$q_1$};
\node[left] at (-.25,-0.84) {$q_2$};
\end{tikzpicture}
\par\medskip
\begin{tikzpicture}[x=1cm,y=1cm,font=\scriptsize,
  g/.style={draw,fill=white,inner sep=1.5pt,minimum height=.3cm},
  val/.style={fill=white,inner sep=.6pt,text=orange!55!black},
  cost/.style={text=orange!55!black,font=\scriptsize\bfseries},
  cnot/.pic={\draw (0,0)--(0,#1);\fill (0,0) circle (1.3pt);
     \draw[fill=white] (0,#1) circle (.065);
     \draw (-.065,#1)--(.065,#1);\draw (0,#1-.065)--(0,#1+.065);}]
\draw (0.200,0.000)--(4.150,0.000);
\draw (0.200,-0.420)--(4.150,-0.420);
\draw (0.200,-0.840)--(4.150,-0.840);
\node[anchor=west,font=\small\bfseries] at (0.100,.62) {(b) Cell $\CARRY$: 6 CNOTs};
\node[val] at (0.530,0.000) {$c$};
\node[val] at (0.530,-0.420) {$u$};
\node[val] at (0.530,-0.840) {$t$};
\pic at (0.830,-0.420) {cnot=-0.420};
\pic at (1.120,-0.420) {cnot=0.420};
\node[g] at (1.480,0.000) {$X$};
\node[g,minimum width=0.80cm,minimum height=1.14cm] (B6) at (2.140,-0.420) {$\RTOF$};
\pic at (2.730,-0.420) {cnot=-0.420};
\node[g] at (2.800,0.000) {$X$};
\node[val] at (3.560,0.000) {$c{\oplus}u$};
\node[val] at (3.560,-0.420) {$u{\oplus}t{\oplus}v$};
\node[val] at (3.560,-0.840) {$v$};
\draw (5.450,0.000)--(10.710,0.000);
\draw (5.450,-0.420)--(10.710,-0.420);
\draw (5.450,-0.840)--(10.710,-0.840);
\node[anchor=west,font=\small\bfseries] at (5.350,.62) {(c) Cell $\RETURN$: 7 CNOTs};
\node[val] at (6.170,0.000) {$c{\oplus}u$};
\node[val] at (6.170,-0.420) {$u{\oplus}t{\oplus}v$};
\node[val] at (6.170,-0.840) {$v$};
\pic at (6.860,-0.420) {cnot=-0.420};
\node[g] at (6.930,0.000) {$X$};
\node[g] at (7.220,-0.840) {$X$};
\node[g,minimum width=0.80cm,minimum height=1.14cm] (B6) at (7.880,-0.420) {$\RTOF$};
\pic at (8.470,-0.420) {cnot=-0.420};
\pic at (8.760,0.000) {cnot=-0.420};
\pic at (9.050,-0.420) {cnot=0.420};
\node[g] at (9.410,0.000) {$X$};
\node[val] at (10.145,0.000) {$c$};
\node[val] at (10.145,-0.420) {$u$};
\node[val] at (10.145,-0.840) {$c{\oplus}u{\oplus}t$};
\end{tikzpicture}
\caption{The cells of the block $\RIPPLE$ (Lemma~\ref{lem:block-K}), with gates in
execution order. Here $P=P(\frac{\pi}{4})$ and $P^\dagger=P(-\frac{\pi}{4})$.
(a)~The relative-phase Toffoli $\RTOF$ flips its middle qubit when both
adjacent qubits are one, up to phases. (b)~The cell
$\CARRY=\CX_{12}\CX_{10}X_0\,\RTOF\CX_{12}X_0$ on the bits $(c,u,t)$,
where $\CX_{ij}=\CX(q_i,q_j)$: the last qubit
receives their carry $v=\operatorname{maj}(c,u,t)$. For example,
$(1,1,0)$ becomes $(0,0,1)$. (c)~The cell
$\RETURN=\CX_{12}X_0X_2\,\RTOF\CX_{12}\CX_{01}\CX_{10}X_0$ restores $c$ and $u$
and leaves the sum bit. Orange labels give the values on the qubits,
which hold up to phases.}
\Description{Three circuits on three wires. The first is the relative-phase Toffoli
written as Hadamard and phase gates on the middle wire interleaved
with three CNOTs onto the middle wire. The second is the carry cell:
two CNOTs, an X, the relative-phase Toffoli, a CNOT, and an X, with the
input bits c, u, t and the output values written on the wires. The
third is the return cell with eight gates, mapping those output values
back to c, u, and the sum bit.}
\label{fig:increment-cells}
\end{figure}
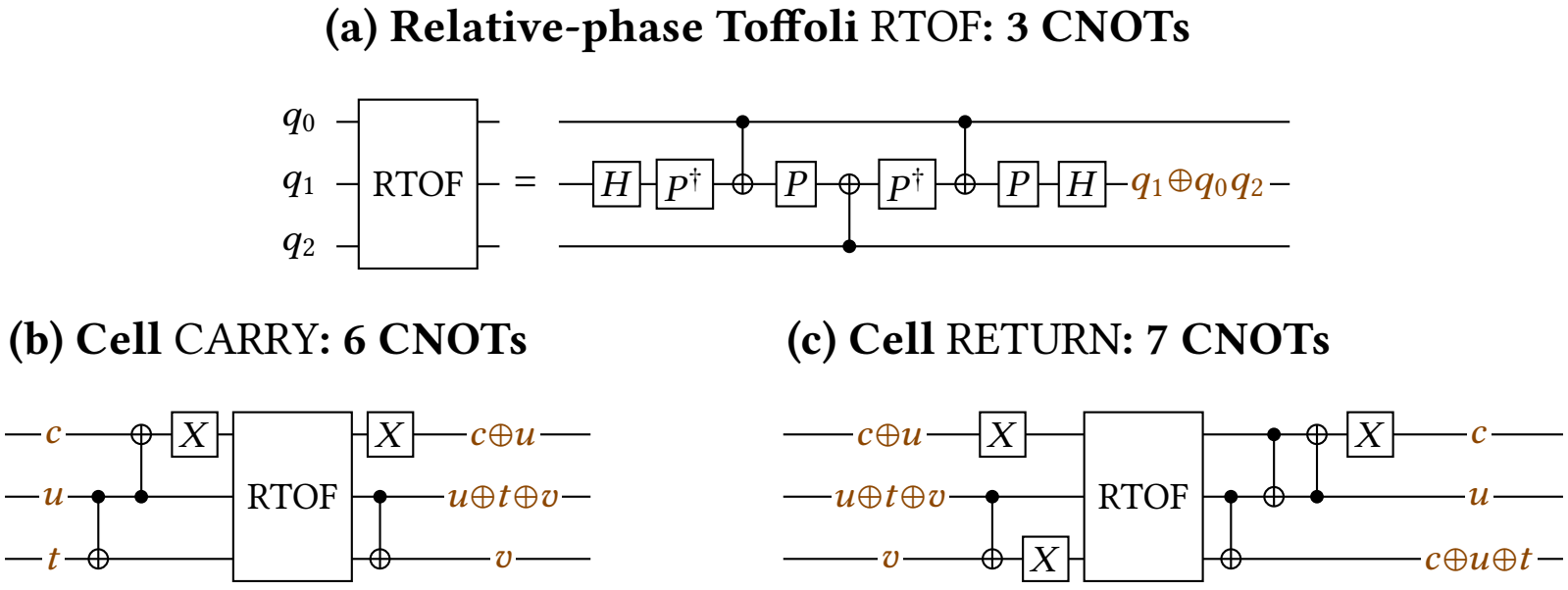

\begin{figure}[htb]
\centering
\begin{tikzpicture}[x=1cm,y=1cm,font=\scriptsize,
  g/.style={draw,fill=white,inner sep=1.5pt,minimum height=.3cm},
  val/.style={fill=white,inner sep=.6pt,text=orange!55!black},
  cost/.style={text=orange!55!black,font=\scriptsize\bfseries},
  cnot/.pic={\draw (0,0)--(0,#1);\fill (0,0) circle (1.3pt);
     \draw[fill=white] (0,#1) circle (.065);
     \draw (-.065,#1)--(.065,#1);\draw (0,#1-.065)--(0,#1+.065);}]
\draw (0.000,0.000)--(8.530,0.000);
\node[left] at (0.000,0.000) {$b$};
\draw (0.000,-0.400)--(8.530,-0.400);
\node[left] at (0.000,-0.400) {$L_2$};
\draw (0.000,-0.800)--(8.530,-0.800);
\node[left] at (0.000,-0.800) {$U_0$};
\draw (0.000,-1.200)--(8.530,-1.200);
\node[left] at (0.000,-1.200) {$L_1$};
\draw (0.000,-1.600)--(8.530,-1.600);
\node[left] at (0.000,-1.600) {$U_1$};
\draw (0.000,-2.000)--(8.530,-2.000);
\node[left] at (0.000,-2.000) {$L_0$};
\draw (0.000,-2.400)--(8.530,-2.400);
\node[left] at (0.000,-2.400) {$U_2$};
\node[val] at (0.260,0.000) {1};
\node[val] at (0.260,-0.400) {0};
\node[val] at (0.260,-0.800) {1};
\node[val] at (0.260,-1.200) {0};
\node[val] at (0.260,-1.600) {1};
\node[val] at (0.260,-2.000) {1};
\node[val] at (0.260,-2.400) {0};
\node[g,minimum width=1.25cm,minimum height=1.10cm] (B7) at (1.085,-0.400) {$\CARRY$};
\node[val] at (1.910,0.000) {1};
\node[val] at (1.910,-0.400) {0};
\node[val] at (1.910,-0.800) {1};
\node[val] at (1.910,-1.200) {0};
\node[val] at (1.910,-1.600) {1};
\node[val] at (1.910,-2.000) {1};
\node[val] at (1.910,-2.400) {0};
\node[g,minimum width=1.25cm,minimum height=1.10cm] (B15) at (2.735,-1.200) {$\CARRY$};
\node[val] at (3.560,0.000) {1};
\node[val] at (3.560,-0.400) {0};
\node[val] at (3.560,-0.800) {1};
\node[val] at (3.560,-1.200) {0};
\node[val] at (3.560,-1.600) {1};
\node[val] at (3.560,-2.000) {1};
\node[val] at (3.560,-2.400) {0};
\pic at (3.860,-1.600) {cnot=-0.400};
\pic at (4.150,-2.000) {cnot=-0.400};
\pic at (4.440,-1.600) {cnot=-0.400};
\pic at (4.730,-2.000) {cnot=-0.400};
\node[val] at (5.030,0.000) {1};
\node[val] at (5.030,-0.400) {0};
\node[val] at (5.030,-0.800) {1};
\node[val] at (5.030,-1.200) {0};
\node[val] at (5.030,-1.600) {1};
\node[val] at (5.030,-2.000) {1};
\node[val] at (5.030,-2.400) {1};
\node[g,minimum width=1.25cm,minimum height=1.10cm] (B34) at (5.855,-1.200) {$\RETURN$};
\node[val] at (6.680,0.000) {1};
\node[val] at (6.680,-0.400) {0};
\node[val] at (6.680,-0.800) {1};
\node[val] at (6.680,-1.200) {0};
\node[val] at (6.680,-1.600) {0};
\node[val] at (6.680,-2.000) {1};
\node[val] at (6.680,-2.400) {1};
\node[g,minimum width=1.25cm,minimum height=1.10cm] (B42) at (7.505,-0.400) {$\RETURN$};
\node[val] at (8.330,0.000) {1};
\node[val] at (8.330,-0.400) {0};
\node[val] at (8.330,-0.800) {0};
\node[val] at (8.330,-1.200) {0};
\node[val] at (8.330,-1.600) {0};
\node[val] at (8.330,-2.000) {1};
\node[val] at (8.330,-2.400) {1};
\node[above,cost] at (1.085,0.120) {6};
\node[above,cost] at (2.735,0.120) {6};
\node[above,cost] at (4.295,0.120) {4};
\node[above,cost] at (5.855,0.120) {7};
\node[above,cost] at (7.505,0.120) {7};
\end{tikzpicture}
\caption{The block $\RIPPLE$ for $m=6$ (Lemma~\ref{lem:block-K}), on the line
$b,L_2,U_0,L_1,U_1,L_0,U_2$. Orange digits are the bits of one input
between the cells, and orange numbers count adjacent CNOTs:
$6+6+4+7+7=30=13s-9$ with $s=3$. The input has $b=1$, $L=1$, and
$U=3$, so that $h(L)=L_2+2L_1=0$ and $\RIPPLE$ computes $011+1=100$ in the
high register. The first carry cell leaves a carry on $U_0$, the
second passes it on to $U_1$, four CNOTs copy it into $U_2$ across
$L_0$, and the two return cells restore $b$, $L_2$, and $L_1$ and
leave the sum bits $0,0$ on $U_0,U_1$.}
\Description{A circuit on seven wires. Two carry cells act on the first three and
the middle three wires, four adjacent CNOTs act on the last three
wires, and two return cells act on the middle three and the first
three wires. The bits of one input are printed between the cells. The
high register changes from binary 011 to 100 while the other bits end
as they started.}
\label{fig:increment-ripple}
\end{figure}
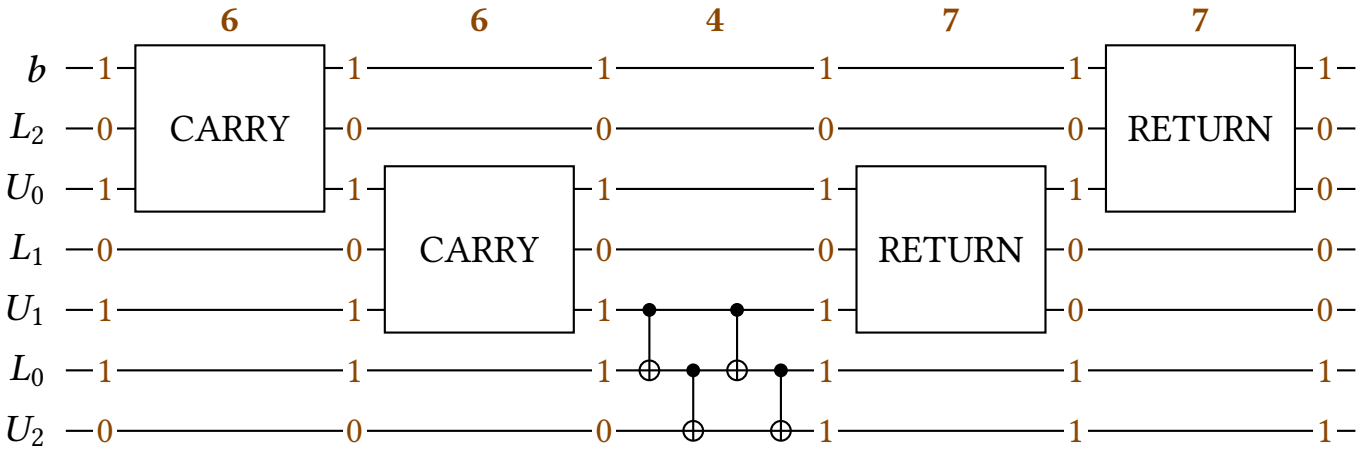

\begin{proof}
Figure~\ref{fig:increment-cells} shows the cells of $\RIPPLE$, and
Figure~\ref{fig:increment-ripple} shows $\RIPPLE$ for $m=6$. On
consecutive qubits $(q_0,q_1,q_2)$, let $\RTOF$ denote the
middle-target relative-phase Toffoli, which costs three adjacent
CNOTs, and abbreviate $\CX_{ij}=\CX(q_i,q_j)$ and $X_i=X(q_i)$. One
implementation is
\[
 \RTOF=H_1P_1(-\tfrac\pi4)\CX_{01}P_1(\tfrac\pi4)
 \CX_{21}P_1(-\tfrac\pi4)\CX_{01}P_1(\tfrac\pi4)H_1,
\]
where $H_i$ and $P_i$ act on $q_i$
(Figure~\ref{fig:increment-cells}(a)). The cell $\CARRY$ and
the cell $\RETURN$ are
\begin{align*}
 \CARRY={}&\CX_{12}\CX_{10}X_0\,\RTOF\CX_{12}X_0,\\
 \RETURN={}&\CX_{12}X_0X_2\,\RTOF\CX_{12}\CX_{01}\CX_{10}X_0.
\end{align*}
They cost six and seven CNOTs. With
$v=\operatorname{maj}(c,u,t)$, the bit that is one when at least two
of $c,u,t$ are one, the carry cell sends $(c,u,t)$ to
$(c\oplus u,u\oplus t\oplus v,v)$, and the return cell sends this
triple to $(c,u,c\oplus u\oplus t)$
(Figure~\ref{fig:increment-cells}(b,c)). Both identities follow by
substitution on three bits.

We now read Figure~\ref{fig:increment-ripple} from left to right. The
first carry cell acts on $(b,L_{a-1},U_0)$ and leaves the carry of
$b+L_{a-1}+U_0$ on the qubit $U_0$. The next cell uses that qubit as
its incoming carry, together with $L_{a-2}$ and $U_1$, and so on:
the cell at position $j$ adds the low bit $L_{a-1-j}$ to the high bit
$U_j$, for $j=0,\ldots,s-2$. The last carry is then copied into
$U_{s-1}$, and the return cells, applied in the opposite order,
restore the incoming carries and the low bits and leave the sum bits
on $U_0,\ldots,U_{s-2}$. The high register has therefore received
$b$ and the number whose bit $j$ is $L_{a-1-j}$, which is $h(L)$, and
$h(L)$ does not depend on $b$.
When $m$ is even the last carry copy crosses the final $L$ qubit and costs four
CNOTs. When $m$ is odd it enters the adjacent extra qubit $U_a$ and costs one.
Hence $C_{\RIPPLE}(m)=6(s-1)+4+7(s-1)=13s-9$ for even $m$ and
$C_{\RIPPLE}(m)=6(s-1)+1+7(s-1)=13s-12$ for odd $m$.
\end{proof}

In Figure~\ref{fig:increment-ripple}, for example, $(L,U,b)=(1,3,1)$
becomes $(1,4,1)$: here $h(L)=0$, and the carry of $011+1$ passes
through two positions. On the same line, $(5,3,1)$ becomes $(5,5,1)$,
because $h(5)=L_2+2L_1=1$. After $\RIPPLE$, the register holds
$(L,\,U+h(L)+b,\,b)$. The addend $h(L)$ is the temporary addend of
Section~\ref{sec:counting}. It will cancel between $\RIPPLE$ and
$\RIPPLE^\dagger$.

\subsection{Recording the Carry Condition}
So far $U$ has received an addend that the inverse ripple would
remove again. The second block changes the value of $b$ that
$\RIPPLE^\dagger$ will subtract. Let $f(L)=L_0\cdots L_{a-1}$.

\begin{lemma}[Block $\TOGGLE$]\label{lem:block-M}
There is a circuit $\TOGGLE$ with the basis action
$(L,U,b)\mapsto(L,U,b\oplus f(L))$ whose adjacent CNOT count is one
for $a=1$ and
\begin{equation}\label{eq:generalized:mark-count}
 C_{\TOGGLE}(a)=8a-9\qquad(a\ge2).
\end{equation}
\end{lemma}

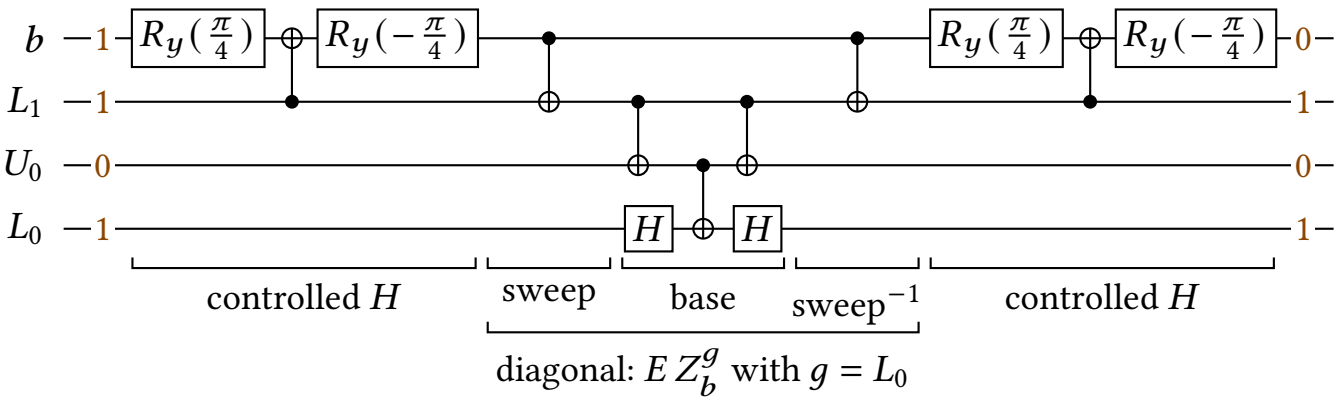
\begin{figure}[htb]
\centering
\begin{tikzpicture}[x=1cm,y=1cm,font=\scriptsize,
  g/.style={draw,fill=white,inner sep=1.5pt,minimum height=.3cm},
  val/.style={fill=white,inner sep=.6pt,text=orange!55!black},
  cost/.style={text=orange!55!black,font=\scriptsize\bfseries},
  cnot/.pic={\draw (0,0)--(0,#1);\fill (0,0) circle (1.3pt);
     \draw[fill=white] (0,#1) circle (.065);
     \draw (-.065,#1)--(.065,#1);\draw (0,#1-.065)--(0,#1+.065);}]
\draw (0.000,0.000)--(8.400,0.000);
\node[left] at (0.000,0.000) {$b$};
\draw (0.000,-0.420)--(8.400,-0.420);
\node[left] at (0.000,-0.420) {$L_1$};
\draw (0.000,-0.840)--(8.400,-0.840);
\node[left] at (0.000,-0.840) {$U_0$};
\draw (0.000,-1.260)--(8.400,-1.260);
\node[left] at (0.000,-1.260) {$L_0$};
\node[val] at (0.260,0.000) {1};
\node[val] at (0.260,-0.420) {1};
\node[val] at (0.260,-0.840) {0};
\node[val] at (0.260,-1.260) {1};
\node[g] at (0.890,0.000) {$R_y(\frac{\pi}{4})$};
\pic at (1.510,-0.420) {cnot=0.420};
\node[g] at (2.210,0.000) {$R_y(-\frac{\pi}{4})$};
\pic at (3.210,0.000) {cnot=-0.420};
\node[g] at (3.870,-1.260) {$H$};
\pic at (3.800,-0.420) {cnot=-0.420};
\pic at (4.230,-0.840) {cnot=-0.420};
\pic at (4.520,-0.420) {cnot=-0.420};
\node[g] at (4.590,-1.260) {$H$};
\pic at (5.250,0.000) {cnot=-0.420};
\node[g] at (6.170,0.000) {$R_y(\frac{\pi}{4})$};
\pic at (6.790,-0.420) {cnot=0.420};
\node[g] at (7.490,0.000) {$R_y(-\frac{\pi}{4})$};
\node[val] at (8.200,0.000) {0};
\node[val] at (8.200,-0.420) {1};
\node[val] at (8.200,-0.840) {0};
\node[val] at (8.200,-1.260) {1};
\draw (0.455,-1.450)--(0.455,-1.520)--(2.725,-1.520)--(2.725,-1.450);
\node[below] at (1.590,-1.500) {controlled $H$};
\draw (2.805,-1.450)--(2.805,-1.520)--(3.615,-1.520)--(3.615,-1.450);
\node[below] at (3.210,-1.500) {sweep};
\draw (3.695,-1.450)--(3.695,-1.520)--(4.765,-1.520)--(4.765,-1.450);
\node[below] at (4.230,-1.500) {base};
\draw (2.805,-1.875)--(2.805,-1.945)--(5.655,-1.945)--(5.655,-1.875);
\node[below] at (4.230,-1.925) {diagonal: $E\,Z_b^{g}$ with $g=L_0$};
\draw (4.845,-1.450)--(4.845,-1.520)--(5.655,-1.520)--(5.655,-1.450);
\node[below] at (5.250,-1.500) {sweep$^{-1}$};
\draw (5.735,-1.450)--(5.735,-1.520)--(8.005,-1.520)--(8.005,-1.450);
\node[below] at (6.870,-1.500) {controlled $H$};
\end{tikzpicture}
\caption{The block $\TOGGLE$ for $a=2$ (Lemma~\ref{lem:block-M}), on the first four
qubits of the line, with $C_{\TOGGLE}(2)=7$ adjacent CNOTs. The middle three
parts form the diagonal operator $E\,Z_b^{g}$ with $g=L_0$: the sweep
adds $b$ to $L_1$, the base applies the sign
$(-1)^{L_0(L_1\oplus U_0)}$ to the values then on its qubits, and the
inverse sweep restores $L_1$. Between the two controlled Hadamards,
with control $c=L_1$, the factor $Z_b^{L_0}$ becomes a flip of $b$ when
$L_1=1$. Orange digits follow the input $b=1$, $L=3$: the output has
$b=0$ and the other bits unchanged.}
\Description{A circuit on four wires in five parts: a controlled Hadamard from the
second wire to the first, written as a rotation, a CNOT, and the
inverse rotation. A CNOT from the first to the second wire. A
Hadamard on the fourth wire, three CNOTs on the last three wires, and
a Hadamard. The CNOT again, and the controlled Hadamard again. The
input bits 1, 1, 0, 1 become 0, 1, 0, 1.}
\label{fig:increment-toggle}
\end{figure}

\begin{proof}
For $a=1$, the adjacent CNOT
$\CX(L_0,b)$ suffices, so we suppose $a\ge2$ and put $c=L_{a-1}$, the
control adjacent to $b$. Figure~\ref{fig:increment-toggle} shows the
circuit for $a=2$. It has five parts, which we describe from the
middle outward.

The middle three parts are the one-sided MCZ-$\Delta$ construction
of Zindorf and Bose \cite{zindorf2025lnn}, applied to target $b$, using $c$ as a
temporary qubit in an arbitrary state and the remaining $a-1$ bits of $L$ as
controls.  Its parameters are $k_2=2a-2$ and $n_2=a-1$, so its count is
\[
 2k_2+4n_2-3=8a-11.
\]
It has the form $E Z_b^{g}$, where
$g=L_0\cdots L_{a-2}$ and the diagonal residual $E$ is independent of $b$.
To check this property directly, we number the physical sites from zero
at $b$. The outward sweep alternates $\CX(2j,2j+1)$ for
$j=0,\ldots,a-2$ with the middle-target relative-phase Toffoli
$\RTOF$ on
$(q_0,q_1,q_2)=(2j+3,2j+2,2j+1)$ for $j=0,\ldots,a-3$.
Its far-end diagonal base is
$H_{2a-1}\CX(2a-3,2a-2)\CX(2a-2,2a-1)
\CX(2a-3,2a-2)H_{2a-1}$.
Changing the input $b$ propagates through the sweep multiplied by each
successive odd-site control. The base phase therefore changes by
$(-1)^g$. Conjugation by the inverse sweep cancels its relative phases,
proving the stated form. The sweep costs
$(a-1)+3(a-2)=4a-7$ CNOTs, and the base costs three, giving $8a-11$
in total. For $a=2$ the sweep is the single gate $\CX(b,L_1)$, and
the three parts multiply a basis state by
$(-1)^{L_0(b\oplus L_1\oplus U_0)}$, which is $Z_b^{L_0}$ times a sign
that does not depend on $b$.

The outer two parts are controlled Hadamards from $c$ to $b$, each of which
costs one CNOT because a single-qubit change of basis, not charged by the CNOT count, conjugates $X$ to
$H$: the gate is $R_y(\tfrac\pi4)$ on $b$, then $\CX(c,b)$, then
$R_y(-\tfrac\pi4)$ on $b$, with $R_y$ as defined in the proof of
Lemma~\ref{lem:block-R}.  The residual $E$ commutes through both gates. If $g=0$ the
controlled Hadamards cancel, while if $g=1$ then for $c=1$ the identity
$HZH=X$ toggles $b$ and for $c=0$ the remaining $Z_b$ is diagonal.
The resulting circuit therefore has precisely the stated basis
permutation, and its count is $8a-11+2=8a-9$.
\end{proof}

In Figure~\ref{fig:increment-toggle}, the input with $b=1$ and $L=3$
leaves with $b=0$. After $\RIPPLE$ and $\TOGGLE$, the register holds
$(L,\,U+h(L)+b,\,b\oplus f(L))$. Applying $\RIPPLE^\dagger$ to this
state
subtracts $h(L)+(b\oplus f(L))$ from the high register.

\subsection{Incrementing the Low Register}
The high register is now complete, and the third block increments
$L$ and returns the endpoint to its input value. Since its toggle is
again $f(L)$, evaluated before $L$ changes, it undoes that of
$\TOGGLE$.

\begin{lemma}[Block $\LOWINC$]\label{lem:block-R}
There is a circuit $\LOWINC$ with the basis action
$(L,U,b)\mapsto(L+1\bmod 2^a,\,U,\,b\oplus f(L))$ whose adjacent CNOT
count is one for $a=1$ and
\begin{equation}\label{eq:generalized:fused-low-count}
 C_{\LOWINC}(a)=24a-23\qquad(a\ge2).
\end{equation}
\end{lemma}

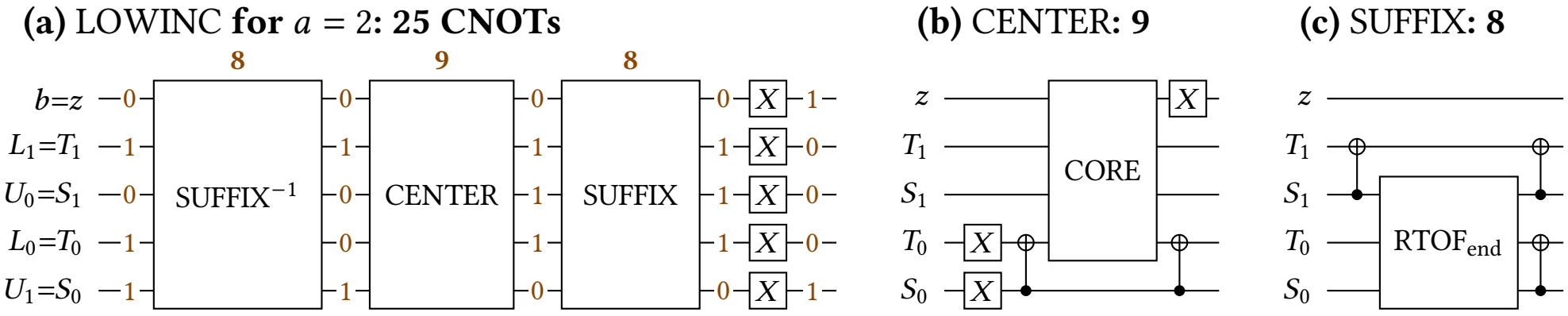
\begin{figure}[htb]
\centering
\begin{tikzpicture}[x=1cm,y=1cm,font=\scriptsize,
  g/.style={draw,fill=white,inner sep=1.5pt,minimum height=.3cm},
  val/.style={fill=white,inner sep=.6pt,text=orange!55!black},
  cost/.style={text=orange!55!black,font=\scriptsize\bfseries},
  cnot/.pic={\draw (0,0)--(0,#1);\fill (0,0) circle (1.3pt);
     \draw[fill=white] (0,#1) circle (.065);
     \draw (-.065,#1)--(.065,#1);\draw (0,#1-.065)--(0,#1+.065);}]
\draw (0.000,0.000)--(6.150,0.000);
\node[left] at (0.000,0.000) {$b{=}z$};
\draw (0.000,-0.400)--(6.150,-0.400);
\node[left] at (0.000,-0.400) {$L_1{=}T_1$};
\draw (0.000,-0.800)--(6.150,-0.800);
\node[left] at (0.000,-0.800) {$U_0{=}S_1$};
\draw (0.000,-1.200)--(6.150,-1.200);
\node[left] at (0.000,-1.200) {$L_0{=}T_0$};
\draw (0.000,-1.600)--(6.150,-1.600);
\node[left] at (0.000,-1.600) {$U_1{=}S_0$};
\node[anchor=west,font=\small\bfseries] at (-0.750,.62) {(a) $\LOWINC$ for $a=2$: 25 CNOTs};
\node[val] at (0.260,0.000) {0};
\node[val] at (0.260,-0.400) {1};
\node[val] at (0.260,-0.800) {0};
\node[val] at (0.260,-1.200) {1};
\node[val] at (0.260,-1.600) {1};
\node[g,minimum width=1.40cm,minimum height=1.90cm] (B5) at (1.160,-0.800) {$\SUFFIX^{-1}$};
\node[val] at (2.060,0.000) {0};
\node[val] at (2.060,-0.400) {1};
\node[val] at (2.060,-0.800) {0};
\node[val] at (2.060,-1.200) {0};
\node[val] at (2.060,-1.600) {1};
\node[g,minimum width=1.20cm,minimum height=1.90cm] (B11) at (2.860,-0.800) {$\CENTER$};
\node[val] at (3.660,0.000) {0};
\node[val] at (3.660,-0.400) {1};
\node[val] at (3.660,-0.800) {1};
\node[val] at (3.660,-1.200) {1};
\node[val] at (3.660,-1.600) {0};
\node[g,minimum width=1.15cm,minimum height=1.90cm] (B17) at (4.435,-0.800) {$\SUFFIX$};
\node[val] at (5.210,0.000) {0};
\node[val] at (5.210,-0.400) {1};
\node[val] at (5.210,-0.800) {1};
\node[val] at (5.210,-1.200) {1};
\node[val] at (5.210,-1.600) {0};
\node[g] at (5.580,0.000) {$X$};
\node[g] at (5.580,-0.400) {$X$};
\node[g] at (5.580,-0.800) {$X$};
\node[g] at (5.580,-1.200) {$X$};
\node[g] at (5.580,-1.600) {$X$};
\node[val] at (5.950,0.000) {1};
\node[val] at (5.950,-0.400) {0};
\node[val] at (5.950,-0.800) {0};
\node[val] at (5.950,-1.200) {0};
\node[val] at (5.950,-1.600) {1};
\node[above,cost] at (1.160,0.120) {8};
\node[above,cost] at (2.860,0.120) {9};
\node[above,cost] at (4.435,0.120) {8};
\draw (7.050,0.000)--(9.340,0.000);
\node[left] at (7.050,0.000) {$z$};
\draw (7.050,-0.400)--(9.340,-0.400);
\node[left] at (7.050,-0.400) {$T_1$};
\draw (7.050,-0.800)--(9.340,-0.800);
\node[left] at (7.050,-0.800) {$S_1$};
\draw (7.050,-1.200)--(9.340,-1.200);
\node[left] at (7.050,-1.200) {$T_0$};
\draw (7.050,-1.600)--(9.340,-1.600);
\node[left] at (7.050,-1.600) {$S_0$};
\node[anchor=west,font=\small\bfseries] at (6.700,.62) {(b) $\CENTER$: 9};
\node[g] at (7.370,-1.600) {$X$};
\node[g] at (7.370,-1.200) {$X$};
\pic at (7.730,-1.600) {cnot=0.400};
\node[g,minimum width=0.90cm,minimum height=1.50cm] (B3) at (8.370,-0.600) {$\CORE$};
\pic at (9.010,-1.600) {cnot=0.400};
\node[g] at (9.080,0.000) {$X$};
\draw (10.240,0.000)--(12.210,0.000);
\node[left] at (10.240,0.000) {$z$};
\draw (10.240,-0.400)--(12.210,-0.400);
\node[left] at (10.240,-0.400) {$T_1$};
\draw (10.240,-0.800)--(12.210,-0.800);
\node[left] at (10.240,-0.800) {$S_1$};
\draw (10.240,-1.200)--(12.210,-1.200);
\node[left] at (10.240,-1.200) {$T_0$};
\draw (10.240,-1.600)--(12.210,-1.600);
\node[left] at (10.240,-1.600) {$S_0$};
\node[anchor=west,font=\small\bfseries] at (9.890,.62) {(c) $\SUFFIX$: 8};
\pic at (10.490,-0.800) {cnot=0.400};
\node[g,minimum width=1.15cm,minimum height=1.10cm] (B1) at (11.255,-1.200) {$\RTOFE$};
\pic at (12.020,-1.600) {cnot=0.400};
\pic at (12.020,-0.800) {cnot=0.400};
\end{tikzpicture}
\caption{The low-register increment $\LOWINC$ for $a=2$ (Lemma~\ref{lem:block-R}) on
the line $b,L_1,U_0,L_0,U_1$, with the names $z$, $T_i$, $S_i$ used in
the proof. Orange numbers count adjacent CNOTs.
(a)~$\LOWINC$ is the block $\SUFFIX$ of the adder, inverted, the
block $\CENTER$, $\SUFFIX$, and an $X$ on every qubit. Orange digits follow the input
$(L,U,b)=(3,2,0)$, which becomes $(0,2,1)$: $L$ is incremented, $b$
is toggled because $L$ was all ones, and $U$ is restored.
(b)~The block $\CENTER$: two CNOTs compute and erase
$p=S_0\oplus T_0$ around the cell $\CORE$ on $(T_0,S_1,T_1,z)$.
(c)~The block $\SUFFIX$: the relative-phase Toffoli $\RTOFE$ on
$(S_0,T_0,S_1)$ between CNOTs. Figure~\ref{fig:increment-low-cells}
expands $\CORE$ and $\RTOFE$.}
\Description{Three circuits on five wires. The first applies the inverse of a box
SUFFIX, a box CENTER, the box SUFFIX, and an X gate on every wire, with the bits
of one input printed between them: 0,1,0,1,1 becomes 1,0,0,0,1. The
second expands CENTER into two X gates, a CNOT, a four-qubit cell
CORE, a CNOT, and an X. The third expands SUFFIX into a CNOT, a three-qubit
relative-phase Toffoli RTOF end, and two CNOTs.}
\label{fig:increment-low}
\end{figure}

\begin{figure}[htb]
\centering
\begin{tikzpicture}[x=1cm,y=1cm,font=\scriptsize,
  blk/.style={draw,fill=white,inner sep=1.5pt,minimum width=.8cm,
              minimum height=.62cm},
  cost/.style={text=orange!55!black,font=\scriptsize\bfseries}]
% (a) Two adders around bitwise complements, and what remains of them.
\node[anchor=west,font=\small\bfseries] at (0,1.3)
  {(a) Two adders, and the two cancellations between them};
\draw (0,0)--(11.45,0);
\foreach \xx/\ww/\lab/\cc in {.95/1.4/{\SUFFIX^{-1}}/{9a-10},
    2.675/1.65/{\FORWARD^{-1}}/{5a},4.275/1.15/{\OPEN^{-1}}/{3(a-1)},
    5.7/1.3/{X(S)X(T)}/{0},7.0/.9/{\OPEN}/{3(a-1)},
    8.35/1.4/{\FORWARD}/{5a},9.825/1.15/{\SUFFIX}/{9a-10}}{
  \node[blk,minimum width=\ww cm] at (\xx,0) {$\lab$};
  \node[above,cost] at (\xx,.3) {$\cc$};}
\node[blk,minimum width=.6cm] at (10.9,0) {$X$};
\draw (3.7,-.42)--(3.7,-.5)--(7.45,-.5)--(7.45,-.42);
\node[below] at (5.575,-.5) {$X$ gates only: 0 CNOTs};
\draw (1.85,-.98)--(1.85,-1.06)--(9.05,-1.06)--(9.05,-.98);
\node[below] at (5.45,-1.06) {the block $\CENTER$: $6a-3$ CNOTs in place of $2\cdot5a$};
\draw (.25,.68)--(.25,.76)--(4.85,.76)--(4.85,.68);
\draw (6.55,.68)--(6.55,.76)--(10.4,.76)--(10.4,.68);
\node at (2.55,.93) {$\ADD^{-1}$};\node at (8.475,.93) {$\ADD$};
% (b) A nested pair of SHELL cells.
\begin{scope}[yshift=-2.75cm]
\node[anchor=west,font=\small\bfseries] at (0,.75)
  {(b) A nested pair of $\SHELL$ cells};
\draw (0,0)--(7.5,0);
\foreach \xx/\ww/\lab in {.8/1.1/{\HEAD_i},1.77/.6/{\CX},2.69/1.0/{\TAIL_i},
    4.53/1.2/{\TAIL_i^{-1}},5.55/.6/{\CX},6.62/1.3/{\HEAD_i^{-1}}}{
  \node[blk,minimum width=\ww cm] at (\xx,0) {$\lab$};}
\node[blk,minimum width=.5cm,dashed] at (3.56,0) {$\cdot$};
\draw[->] (2.69,-.4) to[out=-60,in=180] (3.1,-.62)--(4.1,-.62)
   to[out=0,in=-120] (4.53,-.4);
\node[below] at (3.61,-.62) {$\TAIL_i$ commutes with the enclosed circuit};
\node[below] at (3.61,-1.0) {and cancels: $6$ CNOTs remain of $8$};
\end{scope}
\end{tikzpicture}
\caption{The two cancellations behind the count of $\LOWINC$
(Lemma~\ref{lem:block-R}), as block diagrams in execution order with
CNOT counts in color. (a) The increment
$\ADD^{-1},\,X(S)X(T),\,\ADD,\,X(S)X(T)X(z)$ with the adder factored as
$\ADD=\OPEN\cdot\FORWARD\cdot\SUFFIX$. The CNOT network $\OPEN$ turns
the $X$ gates into other $X$ gates, so both copies of $\OPEN$
disappear, and the sweeps $\FORWARD^{-1}$ and $\FORWARD$ with the $X$
gates between them are replaced by the block $\CENTER$.
(b) Inside the center, the part $\TAIL_i$ of a cell $\SHELL$ acts on
two qubits that the enclosed circuit does not touch, so it meets its
inverse.}
\Description{Two block diagrams, one below the other. The first is a
row of blocks: SUFFIX inverse, FORWARD inverse, OPEN inverse, X gates,
OPEN, FORWARD, SUFFIX, and X gates. A bracket under OPEN inverse, the
X gates, and OPEN says that only X gates remain. A wider bracket from
FORWARD inverse to FORWARD says that the block CENTER replaces them.
The second is a row HEAD i, CNOT, TAIL i, an enclosed circuit, TAIL i
inverse, CNOT, HEAD i inverse, with an arrow moving TAIL i through the
enclosed circuit to its inverse.}
\label{fig:increment-low-cancel}
\end{figure}
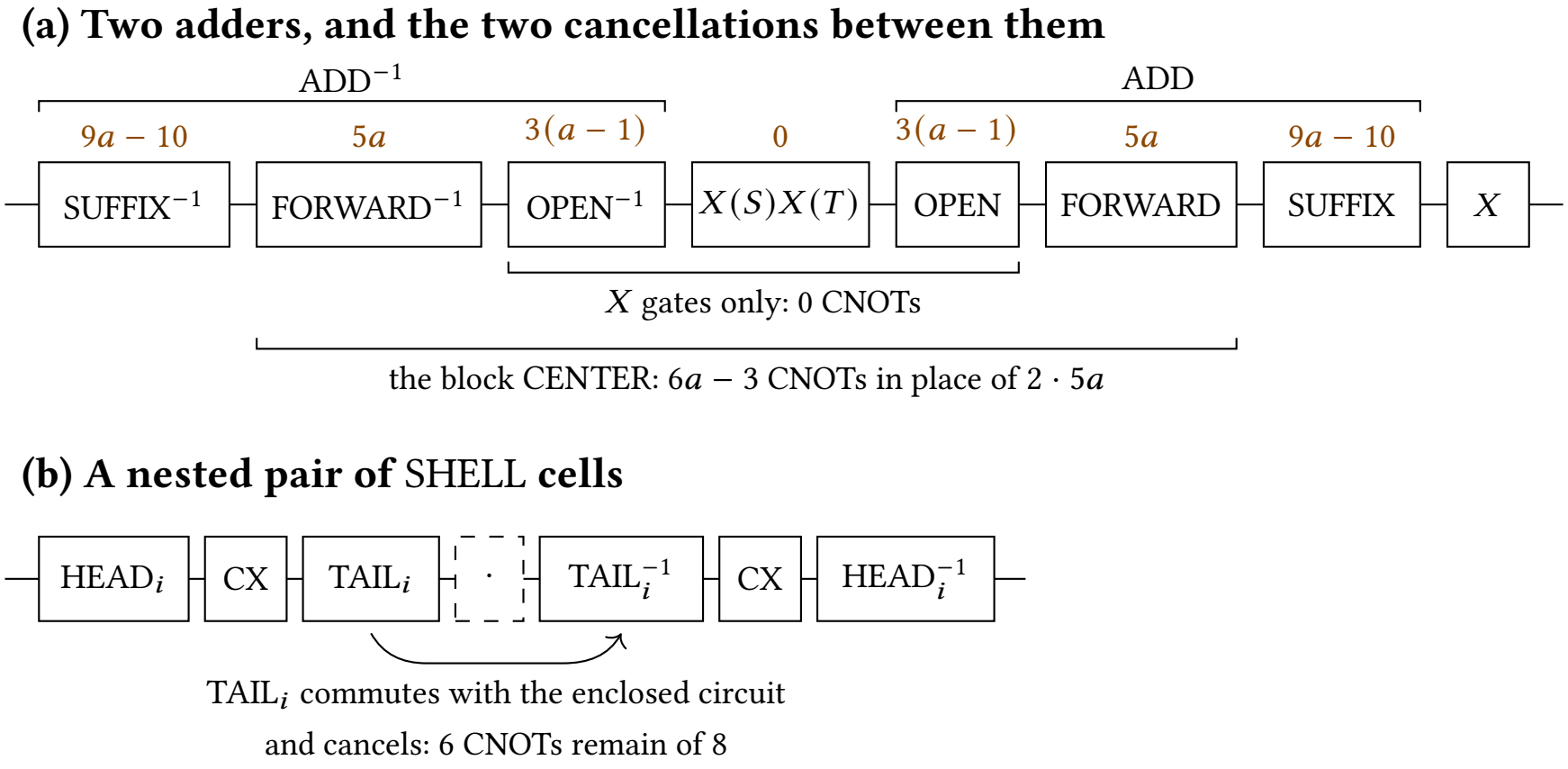

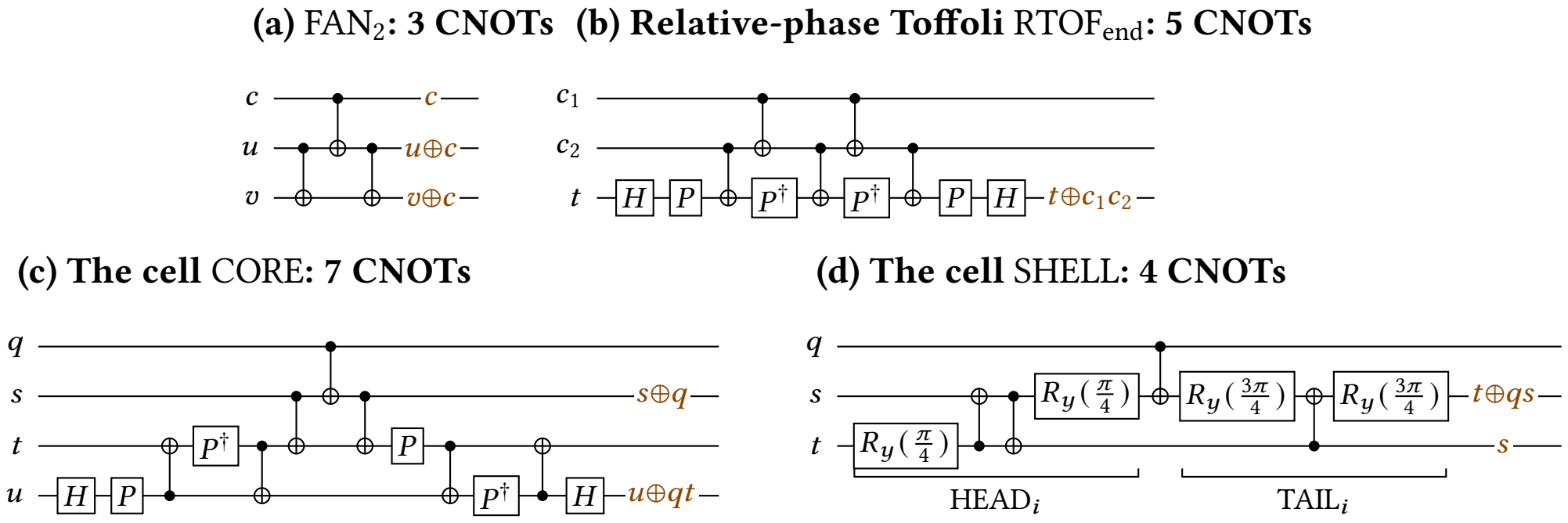
\begin{figure}[htb]
\centering
\begin{tikzpicture}[x=1cm,y=1cm,font=\scriptsize,
  g/.style={draw,fill=white,inner sep=1.5pt,minimum height=.3cm},
  val/.style={fill=white,inner sep=.6pt,text=orange!55!black},
  cost/.style={text=orange!55!black,font=\scriptsize\bfseries},
  cnot/.pic={\draw (0,0)--(0,#1);\fill (0,0) circle (1.3pt);
     \draw[fill=white] (0,#1) circle (.065);
     \draw (-.065,#1)--(.065,#1);\draw (0,#1-.065)--(0,#1+.065);}]
\draw (0.000,0.000)--(1.730,0.000);
\node[left] at (0.000,0.000) {$c$};
\draw (0.000,-0.420)--(1.730,-0.420);
\node[left] at (0.000,-0.420) {$u$};
\draw (0.000,-0.840)--(1.730,-0.840);
\node[left] at (0.000,-0.840) {$v$};
\node[anchor=west,font=\small\bfseries] at (-0.300,.62) {(a) $\operatorname{FAN}_2$: 3 CNOTs};
\pic at (0.250,-0.420) {cnot=-0.420};
\pic at (0.540,0.000) {cnot=-0.420};
\pic at (0.830,-0.420) {cnot=-0.420};
\node[val] at (1.330,0.000) {$c$};
\node[val] at (1.330,-0.420) {$u{\oplus}c$};
\node[val] at (1.330,-0.840) {$v{\oplus}c$};
\draw (2.730,0.000)--(7.440,0.000);
\node[left] at (2.730,0.000) {$c_1$};
\draw (2.730,-0.420)--(7.440,-0.420);
\node[left] at (2.730,-0.420) {$c_2$};
\draw (2.730,-0.840)--(7.440,-0.840);
\node[left] at (2.730,-0.840) {$t$};
\node[anchor=west,font=\small\bfseries] at (2.430,.62) {(b) Relative-phase Toffoli $\RTOFE$: 5 CNOTs};
\node[g] at (3.050,-0.840) {$H$};
\node[g] at (3.480,-0.840) {$P$};
\pic at (3.840,-0.420) {cnot=-0.420};
\node[g] at (4.230,-0.840) {$P^\dagger$};
\pic at (4.130,0.000) {cnot=-0.420};
\pic at (4.620,-0.420) {cnot=-0.420};
\node[g] at (5.010,-0.840) {$P^\dagger$};
\pic at (4.910,0.000) {cnot=-0.420};
\pic at (5.400,-0.420) {cnot=-0.420};
\node[g] at (5.760,-0.840) {$P$};
\node[g] at (6.190,-0.840) {$H$};
\node[val] at (6.900,-0.840) {$t{\oplus}c_1c_2$};
\end{tikzpicture}
\par\medskip
\begin{tikzpicture}[x=1cm,y=1cm,font=\scriptsize,
  g/.style={draw,fill=white,inner sep=1.5pt,minimum height=.3cm},
  val/.style={fill=white,inner sep=.6pt,text=orange!55!black},
  cost/.style={text=orange!55!black,font=\scriptsize\bfseries},
  cnot/.pic={\draw (0,0)--(0,#1);\fill (0,0) circle (1.3pt);
     \draw[fill=white] (0,#1) circle (.065);
     \draw (-.065,#1)--(.065,#1);\draw (0,#1-.065)--(0,#1+.065);}]
\draw (0.000,0.000)--(5.750,0.000);
\node[left] at (0.000,0.000) {$q$};
\draw (0.000,-0.420)--(5.750,-0.420);
\node[left] at (0.000,-0.420) {$s$};
\draw (0.000,-0.840)--(5.750,-0.840);
\node[left] at (0.000,-0.840) {$t$};
\draw (0.000,-1.260)--(5.750,-1.260);
\node[left] at (0.000,-1.260) {$u$};
\node[anchor=west,font=\small\bfseries] at (-0.300,.62) {(c) The cell $\CORE$: 7 CNOTs};
\node[g] at (0.320,-1.260) {$H$};
\node[g] at (0.750,-1.260) {$P$};
\pic at (1.110,-1.260) {cnot=0.420};
\node[g] at (1.500,-0.840) {$P^\dagger$};
\pic at (1.890,-0.840) {cnot=-0.420};
\pic at (2.180,-0.420) {cnot=-0.420};
\pic at (2.470,0.000) {cnot=-0.420};
\pic at (2.760,-0.420) {cnot=-0.420};
\node[g] at (3.120,-0.840) {$P$};
\pic at (3.480,-0.840) {cnot=-0.420};
\node[g] at (3.870,-1.260) {$P^\dagger$};
\pic at (4.260,-1.260) {cnot=0.420};
\node[g] at (4.620,-1.260) {$H$};
\node[val] at (5.270,-0.420) {$s{\oplus}q$};
\node[val] at (5.270,-1.260) {$u{\oplus}qt$};
\draw (6.750,0.000)--(12.870,0.000);
\node[left] at (6.750,0.000) {$q$};
\draw (6.750,-0.420)--(12.870,-0.420);
\node[left] at (6.750,-0.420) {$s$};
\draw (6.750,-0.840)--(12.870,-0.840);
\node[left] at (6.750,-0.840) {$t$};
\node[anchor=west,font=\small\bfseries] at (6.450,.62) {(d) The cell $\SHELL$: 4 CNOTs};
\node[g] at (7.330,-0.840) {$R_y(\frac{\pi}{4})$};
\pic at (7.950,-0.840) {cnot=0.420};
\pic at (8.240,-0.420) {cnot=-0.420};
\node[g] at (8.860,-0.420) {$R_y(\frac{\pi}{4})$};
\pic at (9.480,0.000) {cnot=-0.420};
\node[g] at (10.130,-0.420) {$R_y(\frac{3\pi}{4})$};
\pic at (10.780,-0.840) {cnot=0.420};
\node[g] at (11.430,-0.420) {$R_y(\frac{3\pi}{4})$};
\node[val] at (12.380,-0.420) {$t{\oplus}qs$};
\node[val] at (12.380,-0.840) {$s$};
\draw (6.895,-1.030)--(6.895,-1.100)--(9.295,-1.100)--(9.295,-1.030);
\node[below] at (8.095,-1.080) {$\HEAD_i$};
\draw (9.665,-1.030)--(9.665,-1.100)--(11.895,-1.100)--(11.895,-1.030);
\node[below] at (10.780,-1.080) {$\TAIL_i$};
\end{tikzpicture}
\caption{The cells used by $\LOWINC$ (Lemma~\ref{lem:block-R}), with gates in
execution order. Here $P=P(\frac{\pi}{4})$ and $P^\dagger=P(-\frac{\pi}{4})$.
Orange labels give the values on the qubits after each cell, which
hold up to phases except in (a). (a)~Three adjacent CNOTs copy $c$
onto both other qubits. (b)~The relative-phase Toffoli $\RTOFE$ with its
target at one end. (c)~The cell $\CORE$ flips $s$ by $q$ and $u$ by $qt$.
(d)~The cell $\SHELL$ flips $t$ by $qs$ and exchanges the last two bits.
Its first part is $\HEAD_i$, and its last part $\TAIL_i$ acts on the
qubits $s$ and $t$ only, which is what
lets it cancel in a nested pair.}
\Description{Four small circuits. The first has three adjacent CNOTs on three
wires. The second is a relative-phase Toffoli with five CNOTs between
Hadamard and phase gates on its target wire. The third has seven CNOTs
on four wires between Hadamard and phase gates. The fourth has
rotations and four CNOTs on three wires, bracketed into a first part,
a single CNOT, and a last part on the lower two wires.}
\label{fig:increment-low-cells}
\end{figure}

\begin{proof}
Figure~\ref{fig:increment-low}(a) shows the circuit for $a=2$: an
inverted block $\SUFFIX^{-1}$, a block $\CENTER$, the block
$\SUFFIX$, and an $X$ on every qubit. We derive it on registers named
$S$, $T$, and $z$, which are
identified with $U$, $L$, and $b$ at the end, in four steps: a full
adder that allows additional phases, an increment obtained from two
such adders, a cancellation between the two adders, and a further
cancellation inside the center.
Figure~\ref{fig:increment-low-cancel} shows the two cancellations, and
Figure~\ref{fig:increment-low-cells} the cells.

\emph{A full adder.} On the line
\[
 S_0,T_0,S_1,T_1,\ldots,S_{a-1},T_{a-1},z,
\]
the helper-free ripple adder of Takahashi, Tani, and Kunihiro
\cite{takahashi2010addition} maps
\[
 (S,T,z)\longmapsto
 (S,(T+S)\bmod 2^a,z\mathbin\oplus[\,T+S\ge2^a\,])
\]
up to a diagonal phase.  We fuse two pairs of its CNOT sweeps using the
exact three-CNOT identity of
Figure~\ref{fig:increment-low-cells}(a),
\[
 \begin{aligned}
 \operatorname{FAN}_2(c,u,v)
   &:=\CX(u,v)\CX(c,u)\CX(u,v),\\
 (c,u,v)&\longmapsto
   (c,u\mathbin\oplus c,v\mathbin\oplus c).
 \end{aligned}
\]
The opening fused sweep costs $3(a-1)$, the forward carry sweep $5a$, the
reverse carry sweep $6(a-1)$, the returning fused sweep $3(a-2)$, and the
two endpoint CNOTs cost two.  The full adder therefore costs
\begin{equation}\label{eq:generalized:fused-adder-count}
 C_{\ADD}(a)=17a-13\qquad(a\ge2).
\end{equation}

\emph{An increment from two adders.}
Write $X(S)$ for an $X$ on every bit of register $S$, and similarly
for $X(T)$. This bitwise complement changes an $a$-bit integer $z$ to
$2^a-1-z$. Let $\ADD$ denote the adder. The gate sequence
\[
 \ADD^{-1},\quad X(S)X(T),\quad \ADD,\quad X(S)X(T)X(z)
\]
has the basis action
\begin{equation}\label{eq:generalized:fused-low-action}
 (S,T,z)\longmapsto
 (S,T+1,z\mathbin\oplus[T=2^a-1]).
\end{equation}
To see this, put $B=2^a$, $d=[T<S]$, and $T'=T-S+Bd$. The first adder
produces $T'$ and toggles $z$ by $d$. After complementing both inputs,
the addition has sum $2B-2-S-T'$ and carry
$c=[S+T'\le B-2]$, and the final complement gives $T+1\bmod B$.
If $d=0$ then $c=1-[T=B-1]$, while if $d=1$ then $c=0$ and $T<B-1$, so
the total toggle $d\oplus c\oplus1$ is exactly $[T=B-1]$.
For example, with $a=2$, $S=2$, $T=3$, and $z=0$, the first adder
produces $T'=1$ and leaves $z$. The complements are $1$ and $2$,
whose sum $3$ has no carry, and the final complement gives $T=0$ and
$z=1$.

\emph{Cancellation between the adders.}
This scheme admits a larger cancellation
(Figure~\ref{fig:increment-low-cancel}(a)).  We factor the adder as
$\ADD=\OPEN\cdot\FORWARD\cdot\SUFFIX$,
where $\OPEN$ is its opening $3(a-1)$-CNOT FAN$_2$ sweep, $\FORWARD$
is the complete $5a$-CNOT forward relative-phase Toffoli sweep, and
$\SUFFIX$ is the remaining suffix. Since conjugating a
product of $X$ gates by the CNOT network $\OPEN$ gives another product of
$X$ gates, which add no CNOT cost, both copies of $\OPEN$ disappear. Putting $S_a=z$ and
$p=S_0\mathbin\oplus T_0$, conjugation through $\OPEN$ leaves the flips
$X(S_0)X(T_0)X(S_1)X(z)$, and direct Boolean substitution through
$\FORWARD$ shows that, at the level of basis permutations, its conjugated middle
layer flips $S_0,T_0,z$ and flips successive qubits using ANDs of increasing prefixes
\begin{equation}\label{eq:generalized:prefix-and-fanout}
 S_1\mathrel{\oplus}=p,
 \qquad
 S_{j+1}\mathrel{\oplus}=pT_1\cdots T_j
 \quad(1\le j<a).
\end{equation}

We implement these flips using two basis permutations with additional phases.  On four consecutive
qubits we define a four-qubit map
\[
 \CORE(q,s,t,u):(q,s,t,u)\longmapsto
 (q,s\mathbin\oplus q,t,u\mathbin\oplus qt).
\]
Up to diagonal phase, seven CNOTs implement this map
(Figure~\ref{fig:increment-low-cells}(c)). Here
$P_q(\phi)=\operatorname{diag}(1,e^{i\phi})$ acts on qubit $q$:
\[
 \begin{aligned}
  &H_uP_u(\tfrac\pi4)\CX(u,t)P_t(-\tfrac\pi4)
    \CX(t,u)\CX(s,t)\CX(q,s)\\[-2pt]
  &\qquad\CX(s,t)P_t(\tfrac\pi4)\CX(t,u)
    P_u(-\tfrac\pi4)\CX(u,t)H_u.
 \end{aligned}
\]
On three consecutive qubits we define
\[
 \SHELL(q,s,t):(q,s,t)\longmapsto(q,t\mathbin\oplus qs,s).
\]
Writing $Y=\bigl(\begin{smallmatrix}0&-i\\i&0\end{smallmatrix}\bigr)$
and $R_y(\phi)=e^{-i\phi Y/2}$, the map $\SHELL$ costs four CNOTs,
up to a diagonal phase
(Figure~\ref{fig:increment-low-cells}(d)), via
\[
 \begin{aligned}
  &R_y^{(t)}(\tfrac\pi4)\,
   \CX(t,s)\CX(s,t)\,
   R_y^{(s)}(\tfrac\pi4)\,\CX(q,s)\\[-2pt]
  &\qquad R_y^{(s)}(\tfrac{3\pi}4)\,
   \CX(t,s)\,R_y^{(s)}(\tfrac{3\pi}4).
 \end{aligned}
\]
We apply $\SHELL(S_i,T_i,S_{i+1})$ for $i=a-1,\ldots,2$, then
$\CORE(T_0,S_1,T_1,S_2)$, and then the inverse $\SHELL$ cells in the
opposite order.
Surrounding this by the two CNOTs which compute and erase $p$ realizes
Equation~\eqref{eq:generalized:prefix-and-fanout}, as induction from the
central $\CORE$ shows. Including the single-qubit flips $X(S_0)X(T_0)$ before this
network and $X(z)$ after it gives the full conjugated middle layer,
the block $\CENTER$. Figure~\ref{fig:increment-low}(b) shows it for
$a=2$, where no $\SHELL$ cell occurs.
This replacement preserves its basis permutation, and its diagonal phase
is free to differ from that of the original adder scheme, because
Lemma~\ref{lem:cancellation} cancels either choice.

\emph{Cancellation inside the center.}
Each nested $\SHELL$ pair admits one further exact cancellation
(Figure~\ref{fig:increment-low-cancel}(b)).  For
$(q,s,t)=(S_i,T_i,S_{i+1})$, we factor the displayed four-CNOT circuit in
execution order as
\[
 \SHELL=\HEAD_i\,\CX(q,s)\,\TAIL_i,
\]
where
\begin{align*}
 \HEAD_i={}&R_y^{(t)}(\tfrac\pi4)\CX(t,s)\CX(s,t)
          R_y^{(s)}(\tfrac\pi4),\\
 \TAIL_i={}&R_y^{(s)}(\tfrac{3\pi}4)\CX(t,s)
          R_y^{(s)}(\tfrac{3\pi}4).
\end{align*}
The circuit enclosed by this $\SHELL$ and $\SHELL^{-1}$ is supported
only on qubits through $q$, whereas $\TAIL_i$ acts only on the two new
qubits $s,t$, so $\TAIL_i$ commutes through the enclosed circuit and
cancels with $\TAIL_i^{-1}$ exactly.  Each surviving shell is
$\HEAD_i\CX(q,s)(\cdot)\CX(q,s)\HEAD_i^{-1}$ and costs six CNOTs
rather than eight, so the center costs $6(a-2)+7+2=6a-3$ CNOTs, and
after removing $\OPEN$ and all of $\FORWARD$, each remaining adder
suffix costs
$17a-13-3(a-1)-5a=9a-10$.  The circuit implementing
Equation~\eqref{eq:generalized:fused-low-action} therefore costs
$2(9a-10)+(6a-3)=24a-23$ CNOTs for $a\ge2$.

\emph{The resulting circuit.}
Explicitly, the circuit is the sequence $\SUFFIX^{-1}$, $\CENTER$,
$\SUFFIX$, and an $X$
on every qubit $S_i$, $T_i$, and $z$. The block $\SUFFIX$ uses the
relative-phase Toffoli with its target at one end of three adjacent
qubits $(c_1,c_2,t)$
(Figure~\ref{fig:increment-low-cells}(b)),
\[
 \begin{aligned}
 \RTOFE={}&H_tP_t(\tfrac\pi4)\CX(c_2,t)P_t(-\tfrac\pi4)\CX(c_1,c_2)\CX(c_2,t)\\[-2pt]
   &\qquad P_t(-\tfrac\pi4)\CX(c_1,c_2)\CX(c_2,t)P_t(\tfrac\pi4)H_t,
 \end{aligned}
\]
which costs five CNOTs. $\SUFFIX$ consists of $\CX(S_i,T_i)$ followed
by $\RTOFE$ on $(S_{i-1},T_{i-1},S_i)$ for $i=a-1,\ldots,1$, then
$\operatorname{FAN}_2(S_i,T_i,S_{i+1})$ for $i=1,\ldots,a-2$, then
$\CX(S_0,T_0)$ and $\CX(S_{a-1},T_{a-1})$.
Figure~\ref{fig:increment-low}(c) shows it for $a=2$.
We reverse the order of qubits in this circuit to obtain the layout of
Equation~\eqref{eq:layout}, taking $T=L$, the first $a$
qubits of $U$ as the arbitrary $S$, and $z=b$. This is $\LOWINC$. For $a=1$, the scheme
$\CX(L_0,b)X(L_0)$ has the same action and costs one CNOT.
\end{proof}

In Figure~\ref{fig:increment-low}(a), the state $(L,U,b)=(3,2,0)$,
which is the state before $\LOWINC$ in
Figure~\ref{fig:carry-example}(a), becomes $(0,2,1)$. All three
blocks are now available.

\subsection{Putting Everything Together}
The three block lemmas give the pieces. It remains to compose them in
the order $\RIPPLE$, $\TOGGLE$, $\RIPPLE^\dagger$, $\LOWINC$, as in
Figure~\ref{fig:carry-example}(a), and to add their counts.

\begin{proof}[Proof of Lemma~\ref{lem:generalized:sector-increment}]
We execute
\begin{equation}\label{eq:generalized:sector-increment}
 \INCt=\RIPPLE,\ \TOGGLE,\ \RIPPLE^\dagger,\ \LOWINC.
\end{equation}
Each block maps every basis state to one basis state times a phase
(Lemmas~\ref{lem:block-K}--\ref{lem:block-R}), and so does their
composition. By Lemma~\ref{lem:block-K}, the ripple adds $h(L)+b$ to
$U$. By Lemma~\ref{lem:block-M}, the toggle then replaces $b$ by
$b\oplus f(L)$, so that the inverse ripple subtracts
$h(L)+(b\oplus f(L))$. The net change of $U$ before $\LOWINC$ is
therefore
$b-(b\oplus f(L))$, as in Equation~\eqref{eq:carry-difference}.
By Lemma~\ref{lem:block-R}, the last block increments $L$ and toggles
$b$ by the same $f(L)$ as $\TOGGLE$, because $L$ has not changed in between,
so $b$ is restored.
When $b=1$ the net change of $U$ equals $f(L)$, precisely the carry from
incrementing $L$, so this circuit increments the complete address in that case.
In Figure~\ref{fig:carry-example}(a), the address $7$ with $b=1$ thus
becomes $8$. On the inactive branch the same four blocks send
$(L,U,b)=(3,1,0)$ through $(3,2,0)$, $(3,2,1)$, and $(3,0,1)$ to
$(0,0,0)$: the high register decreases, which the lemma permits.

For $a\ge2$, summing Equations~\eqref{eq:generalized:moving-high-count},
\eqref{eq:generalized:mark-count}, and
\eqref{eq:generalized:fused-low-count} gives
\[
 2C_{\RIPPLE}+C_{\TOGGLE}+C_{\LOWINC}
 =\begin{cases}
 58a-50=29m-50,&m\text{ even},\\
 58a-30=29m-59,&m\text{ odd}.
 \end{cases}
\]
For $m=4$, for example, this is $2\cdot17+7+25=66$, and for $m=5$ it
is $2\cdot27+7+25=86$.
For $m=3$ we have $a=1$ and $s=2$: the block $\RIPPLE$ costs
$13s-12=14$ CNOTs, and $\TOGGLE$ and $\LOWINC$ cost one CNOT each, so
the increment costs
$2\cdot14+1+1=30$.
This proves Equation~\eqref{eq:generalized:sector-count}.
\end{proof}

\subsection{The Circuit of Huang and Palsberg}\label{sec:hp24-structure}
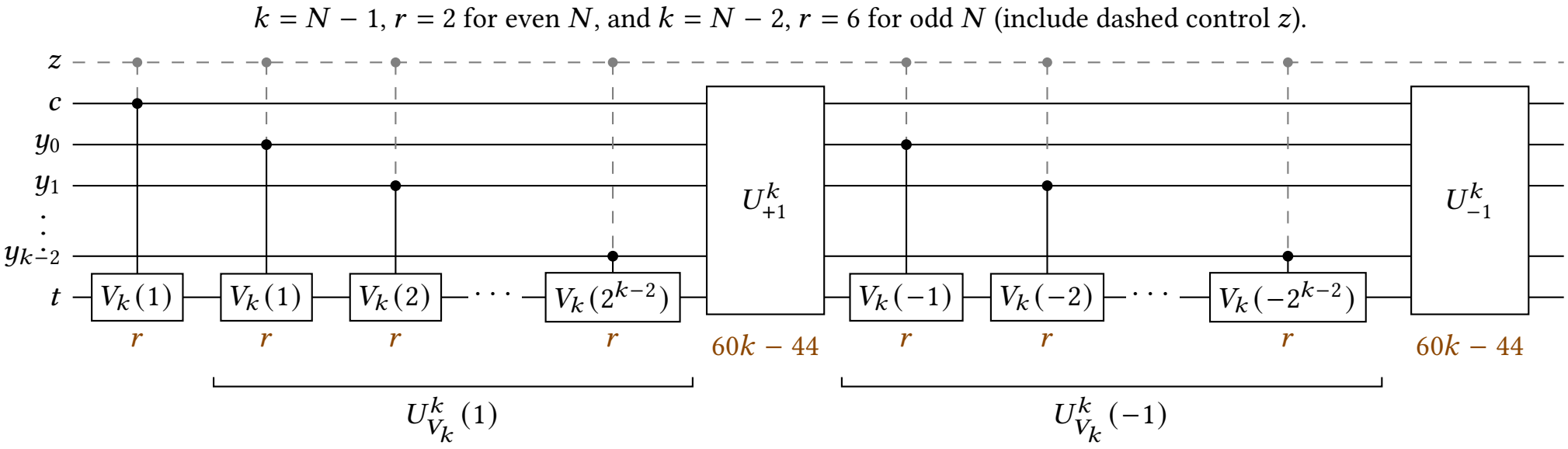
\begin{figure}[htb]
\centering
\scriptsize $k=N-1$, $r=2$ for even $N$, and $k=N-2$, $r=6$ for odd $N$ (include dashed control $z$).
\par\smallskip
\begin{tikzpicture}[x=1cm,y=1cm,
  gatebox/.style={draw,fill=white,align=center,inner sep=2pt,font=\scriptsize},
  cost/.style={font=\scriptsize\bfseries,text=orange!55!black},
  every node/.style={font=\scriptsize}]
\draw[dashed,gray] (0,0)--(12.7,0);
\node[left] at (0,0) {$z$};
\foreach \y/\lab in {-0.35/c,-0.7/y_0,-1.05/y_1,-1.65/y_{k-2},-2/t}{
  \draw (0,\y)--(12.7,\y);
  \node[left] at (0,\y) {$\lab$};
}
\node at (-0.25,-1.35) {$\vdots$};
\foreach \xx/\yy/\lab in {0.55/-0.35/V_k(1),1.65/-0.7/V_k(1),2.75/-1.05/V_k(2),4.6/-1.65/V_k(2^{k-2}),7.1/-0.7/V_k(-1),8.3/-1.05/V_k(-2),10.35/-1.65/V_k(-2^{k-2})}{
  \draw[dashed,gray] (\xx,0)--(\xx,\yy);
  \fill[gray] (\xx,0) circle (1.2pt);
  \draw (\xx,\yy)--(\xx,-2);
  \fill (\xx,\yy) circle (1.3pt);
  \node[gatebox,minimum height=0.4cm] at (\xx,-2) {$\lab$};
  \node[below,cost] at (\xx,-2.22) {$r$};
}
\node[fill=white,inner sep=1pt] at (3.6,-2) {$\cdots$};
\node[fill=white,inner sep=1pt] at (9.2,-2) {$\cdots$};
\node[gatebox,minimum width=1.0cm,minimum height=1.94cm] at (5.9,-1.175) {$U^{k}_{+1}$};
\node[below,cost] at (5.9,-2.22) {$60k-44$};
\node[gatebox,minimum width=1.0cm,minimum height=1.94cm] at (11.9,-1.175) {$U^{k}_{-1}$};
\node[below,cost] at (11.9,-2.22) {$60k-44$};
\draw (1.2,-2.68)--(1.2,-2.76)--(5.28,-2.76)--(5.28,-2.68);
\node[below] at (3.24,-2.76) {$U^{k}_{V_k}(1)$};
\draw (6.55,-2.68)--(6.55,-2.76)--(11.15,-2.76)--(11.15,-2.68);
\node[below] at (8.85,-2.76) {$U^{k}_{V_k}(-1)$};
\end{tikzpicture}
\caption{The circuit of Huang and Palsberg
(HP24)~\cite{huang2024conditional} for the conditional $C^{N-1}(X)$,
in their notation: the controlled root $C(V_k(1))$, the controlled
roots $U^{k}_{V_k}(1)$, the increment $U^{k}_{+1}$, the inverse
controlled roots $U^{k}_{V_k}(-1)$, and the decrement $U^{k}_{-1}$.
CNOT costs are written in color below the gates. Here
$y=\sum_j2^jy_j$, $V=X$, and $V_k(a)=V^{a/2^{k-1}}$, so that
$V_k(2^j)=HP(\frac{\pi}{2^{k-1-j}})H$. The increment $U^{k}_{+1}$
increments $2y+c$ exactly and restores $t$. It consists of three
half-width increments $U_{+1}$ and two half-width conditionals. The
displayed costs apply for $N\ge6$.}
\Description{A circuit with indexed qubits and ellipses. Controlled
roots of X with successively doubling exponents, with an optional outer
control for odd widths, are followed by a large increment box, the
inverse roots, and the decrement box. Each root and each box has a
symbolic CNOT cost.}
\label{fig:hp24-structure}
\end{figure}

Figure~\ref{fig:hp24-structure} shows the structure and the CNOT
costs of the circuit to which Section~\ref{sec:why-short} compares
ours.

\subsection{The Whole-Register Construction}\label{sec:cyclic-variant}
The whole-register construction of Section~\ref{sec:small-widths}
increments the full $N$-qubit register and uses the identity
$\INCt_N^\dagger\,\PHASEUP_N^\dagger\,\INCt_N\,\PHASEUP_N
=e^{-i\frac{\pi}{D}}\,C^{N-1}(Z)$ with $D=2^N$,
where the right-hand side is the target up to an overall phase. The
outer Hadamards give the conditional.
Figure~\ref{fig:toffoli-increment} shows the case $N=3$. It remains to
describe $\INCt_N$ and to count its CNOTs. The increment changes
higher bits before lower bits, using conditional flips on suffixes of
widths $N,N-1,\ldots,3$, then a CNOT, then an $X$ on the last bit.
Known line circuits implement the flip on $r$ qubits, up to phases that
cancel by Lemma~\ref{lem:cancellation}, with $6r-13$ adjacent
CNOTs~\cite{zindorf2025lnn}. Two increments therefore cost
\[
 2\Bigl[1+\sum_{r=3}^N(6r-13)\Bigr]
 =2(3N^2-10N+9)=6N^2-20N+18
\]
CNOTs. For $N=3$ this is $2(5+1)=12$, as in
Figure~\ref{fig:toffoli-increment}, and for $N=4$ it is
$2(11+5+1)=34$. The count is smaller than that of
Equation~\eqref{eq:general-cost} for $4\le N\le11$.

\subsection{Parity Circuits}\label{sec:parity-details}
For $N\le6$, the parity circuits of Section~\ref{sec:small-widths} are
smaller. A search over CNOT orders found circuits that visit every
parity of $C^{N-1}(Z)$ with $8,18,41,95$ CNOTs for $N=3,4,5,6$. For $N=4$ the
search is exhaustive over parity visits: no shorter CNOT order visits
every parity. We do not claim that these counts are the smallest
possible. All reported circuits are checked as full
matrices in the artifact.

\subsection{Exact Toffoli with Eight Adjacent CNOTs}\label{sec:exact-parity-toffoli}
We apply $P(\frac{\pi}{4})$ to all three qubits and then execute
the pair $\CX(A,B)$, $\CX(B,C)$ four times, as in
Figure~\ref{fig:toffoli-motivation}(b). We insert $P(-\frac{\pi}{4})$ on $B$ after the first
CNOT, where $B$ holds $a\oplus b$, then $P(\frac{\pi}{4})$ on $C$ after the
second, where $C$ holds $a\oplus b\oplus c$, and $P(-\frac{\pi}{4})$
on $C$ after the fourth and the sixth, where $C$ holds $a\oplus c$ and
$b\oplus c$. All seven terms of Equation~\eqref{eq:seven-parities}
then appear, and the eighth CNOT restores $C$. With the
outer $H_C$ gates this is exact Toffoli with eight adjacent CNOTs.

\section{Additional Evaluation Data}\label{sec:appendix-evaluation}
\begin{figure}[h]
\centering
\includegraphics[width=\linewidth]{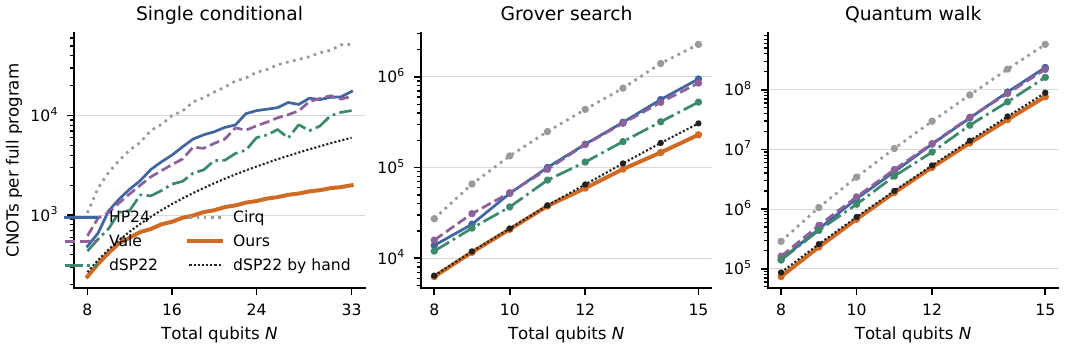}
\caption{Total CNOT counts on a line for the 42 configurations in the
benchmark suite of Huang and Palsberg, comparing four library
baselines, the hand-placed dSP22 circuit, and ours. Counts include
all iterations. Vertical axes use logarithmic scales.}
\Description{Three panels of line plots. Our CNOT counts are below
all four baselines at every width in all three program families.}
\label{fig:cnot-results}
\end{figure}

\begin{figure}[h]
\centering
\includegraphics[width=\linewidth]{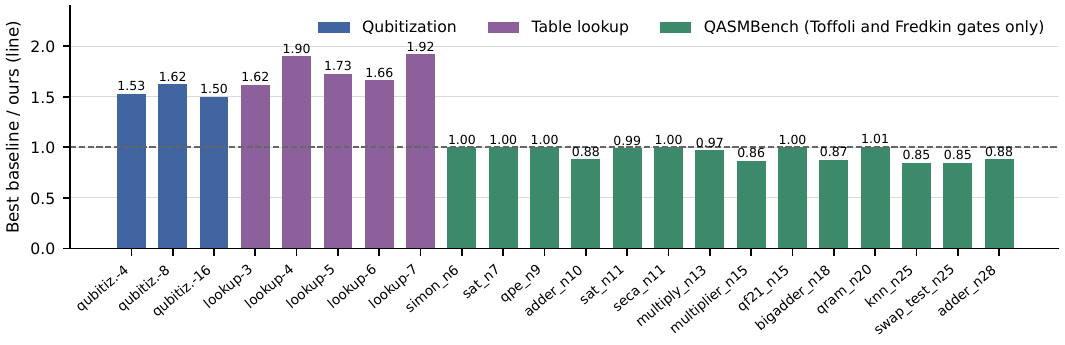}
\caption{CNOT-count ratios for additional programs compiled to a
line: the best baseline divided by ours. The qubitization
and table-lookup programs use conditionals on 4--8 qubits. The
QASMBench programs use only three-qubit conditionals.}
\Description{A bar chart with 22 bars. The three qubitization and five
lookup programs have ratios between 1.5 and 1.92. The fourteen
QASMBench programs have ratios between 0.85 and 1.01.}
\label{fig:program-suite}
\end{figure}

\begin{figure}[h]
\centering
\includegraphics[width=\linewidth]{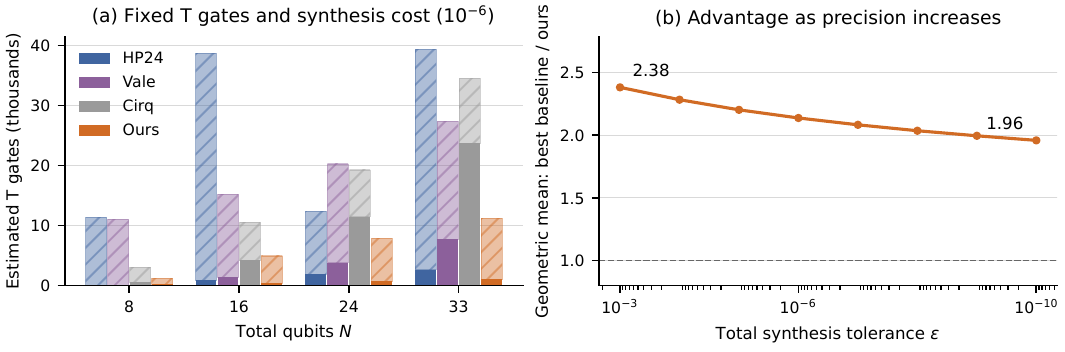}
\caption{Contributions to the estimated T-gate cost. (a) At four
representative widths and $\varepsilon=10^{-6}$, solid segments show
fixed T gates and hatched segments show estimated rotation-synthesis
cost. (b) Geometric mean of the best baseline's estimated T count
divided by ours over all 26 widths, as the total tolerance decreases
from $10^{-3}$ to $10^{-10}$. The dashed line indicates equal cost.}
\Description{Stacked bars separate fixed T gates from the estimated
rotation cost. A precision sweep shows the geometric-mean advantage
decreasing from 2.38 to 1.96 as the requested tolerance tightens.}
\label{fig:t-precision}
\end{figure}

\paragraph{Device Runs at 7--11 Qubits.}
For 7--11 qubits our library selects the whole-register construction,
which has the fewest CNOTs. On the devices of
Section~\ref{sec:hardware}, these circuits do not outperform HP24 up
to 9 qubits. Without dynamical decoupling, the 7-qubit conditional
succeeds with probability $0.07$ for ours and $0.27$ for HP24,
averaged over four devices, and the 8-qubit conditional with $0.05$
and $0.09$. On the two devices where dSP22 ran, it succeeds with
$0.37$ and $0.18$. A noise model of the device with gate errors and
relaxation predicts the opposite order. With dynamical decoupling
(XY4), our success probability at 7 qubits rises from $0.07$ to $0.17$
on one device while HP24's stays at $0.18$--$0.19$, which is
consistent with the dephasing of idle qubits being the cause. With decoupling on the best
device and $6{,}000$ shots, the numbers of correct outcomes for HP24,
for our whole-register circuit, and for our linear construction used
at the same width are $(823, 702, 411)$ at 8 qubits, $(454, 418, 218)$
at 9, $(329, 59, 626)$ at 10, and $(40, 124, 116)$ at 11. A test with
all controls in superposition gives the same picture. The six
QASMBench programs that we ran, which contain only Toffoli gates, show
no consistent difference. The artifact contains the raw counts of
every run.

\clearpage

% Gadget names used only in this appendix.
\newcommand{\LADDER}{\mathrm{LADDER}}
\newcommand{\DOWN}{\mathrm{DOWN}}
\newcommand{\UP}{\mathrm{UP}}
\newcommand{\FLIP}{\mathrm{FLIP}}
\section{A Line Circuit with One Clean Helper Qubit}\label{sec:helper-appendix}
This appendix shows that a single helper qubit prepared in $\ket{0}$
reduces the CNOT count of the conditional on a line to $10n-12$, where
$n$ is the number of controls. Throughout, a \emph{clean} helper qubit
is one that starts in $\ket{0}$ and is returned to $\ket{0}$. Gate
sequences are written in execution order, from left to right, and
$P(\theta)=\operatorname{diag}(1,e^{i\theta})$.

\begin{theorem}[A conditional on a line with one clean helper qubit]
\label{thm:helper}
Let $n\ge4$. Consider a line of $n+2$ qubits $q_0,\ldots,q_{n+1}$ in
which $q_0$ is the target, $q_2$ is a helper qubit, and the other $n$
qubits $q_1,q_3,q_4,\ldots,q_{n+1}$ are the controls. There is a
circuit of single-qubit gates and exactly $10n-12$ CNOTs, each between
adjacent qubits, with the following property. For every basis state of
the target and the controls, with the helper qubit in $\ket{0}$, the
circuit flips the target if and only if all $n$ controls are one,
leaves the controls unchanged, returns the helper qubit to $\ket{0}$,
and introduces no phase. Reflecting the line gives the same result with
the target at the other end.
\end{theorem}

The circuit is exact only on inputs in which the helper qubit is
$\ket{0}$: when the helper qubit starts in $\ket{1}$ the same gates
flip the target on a different set of inputs.

\paragraph{The Circuit and the Lemmas It Needs.}
The circuit has the form
\begin{equation}\label{eq:helper-form}
 \LADDER,\;C^2(X)(q_1,q_2\to q_0),\;\LADDER^{-1},
\end{equation}
where the circuit $\LADDER$ acts on $q_1,\ldots,q_{n+1}$ only and the
middle gate $C^2(X)$ is an exact Toffoli gate with target $q_0$. The proof has three parts, one
lemma each.
\begin{itemize}
\item $\LADDER$ is a sequence of three kinds of three-qubit cells on adjacent
qubits. Lemma~\ref{lem:helper-cells} states what each cell does to a
basis state and how many CNOTs it uses. Each cell maps a basis state to
one basis state times a phase, so the rest of the proof only follows
bit values.
\item Lemma~\ref{lem:helper-flags} is the core of the argument. It
states that after $\LADDER$ the bits on $q_1$ and $q_2$ are two \emph{flags}:
their conjunction is the conjunction of all $n$ controls. Its proof is
an induction along the line.
\item Lemma~\ref{lem:helper-conjugation} shows that a circuit of the
form~\eqref{eq:helper-form} flips the target exactly when both flags
are one, restores every other qubit, and cancels every phase of $\LADDER$.
\end{itemize}
The count $10n-12$ then follows by adding the counts of the cells.

\paragraph{The Idea: Qubits That Are Clean When It Matters.}
The ladder of conjunctions that we use is the technique of Khattar and
Gidney~\cite{khattar2024conditionally}, who call the qubits it reuses
\emph{conditionally clean}. The three-CNOT relative-phase Toffoli gate
is due to Maslov~\cite{maslov2016relative}. Our contribution is the
arrangement on a line: the order of the qubits, cells whose CNOTs are
all adjacent, and the resulting count.

The first cell replaces the control bit $c_1$ on $q_1$ by
$z_0=c_1c_3$, using the helper qubit. If $z_0=1$, then $c_1=c_3=1$,
and at that moment $q_2$ holds $0$ and $q_3$ holds $1$: both are in a
known state, and can serve as workspace for the next conjunctions. If
$z_0=0$, these two qubits hold unknown values and everything computed
with them may be wrong. This does no harm, because the final
Toffoli gate requires $z_0=1$. The same reasoning repeats one level
down. A cell $\DOWN_1$ writes $c_4c_5$ onto $q_3$. Whenever the result is
one, $q_4$ and $q_5$ are known to hold $1$, and the next cell reuses
them. A \emph{down sweep} of such cells moves away from the target, two
controls at a time. An \emph{up sweep} then returns: each cell $\UP_k$
combines the result of level $k$ with everything computed further
down, and writes it onto the second known qubit of the level above.
At the end, $q_2$ holds the conjunction of $c_4,\ldots,c_{n+1}$
whenever $z_0=1$.

\begin{figure}[t]
\centering
\small\textbf{(a) Six controls}\par\smallskip
\begin{tikzpicture}[x=1cm,y=1cm,font=\scriptsize,g1/.style={draw,fill=white,inner sep=1.2pt,minimum size=.3cm},act/.style={draw,fill=white,align=center,inner sep=3pt},cost/.style={text=orange!55!black,font=\scriptsize\bfseries}]
\draw(0.00,-0.00)--(10.39,-0.00);\node[left] at (0.00,-0.00) {$q_{0}{:}\;t$};
\draw(0.00,-0.38)--(10.39,-0.38);\node[left] at (0.00,-0.38) {$q_{1}{:}\;c_{1}$};
\draw(0.00,-0.76)--(10.39,-0.76);\node[left] at (0.00,-0.76) {$q_{2}{:}\;\ket{0}$};
\draw(0.00,-1.14)--(10.39,-1.14);\node[left] at (0.00,-1.14) {$q_{3}{:}\;c_{3}$};
\draw(0.00,-1.52)--(10.39,-1.52);\node[left] at (0.00,-1.52) {$q_{4}{:}\;c_{4}$};
\draw(0.00,-1.90)--(10.39,-1.90);\node[left] at (0.00,-1.90) {$q_{5}{:}\;c_{5}$};
\draw(0.00,-2.28)--(10.39,-2.28);\node[left] at (0.00,-2.28) {$q_{6}{:}\;c_{6}$};
\draw(0.00,-2.66)--(10.39,-2.66);\node[left] at (0.00,-2.66) {$q_{7}{:}\;c_{7}$};
\node[act,minimum height=1.04cm,minimum width=.55cm] at (0.69,-0.76) {$\AND$};
\node[g1] at (1.75,-1.14) {$X$};
\draw[blue!60!black,thick](2.25,-1.14)--(2.25,-1.90);
\fill[blue!60!black](2.25,-1.52) circle(1.5pt);\fill[blue!60!black](2.25,-1.90) circle(1.5pt);
\draw[blue!60!black,thick,fill=white](2.25,-1.14) circle(.085);
\draw[blue!60!black,thick](2.17,-1.14)--(2.33,-1.14);\draw[blue!60!black,thick](2.25,-1.23)--(2.25,-1.06);
\node[blue!60!black,right,inner sep=1.5pt] at (2.25,-0.98) {$\RTOFE$};
\node[g1] at (3.03,-1.90) {$X$};
\draw[blue!60!black,thick](3.53,-1.90)--(3.53,-2.66);
\fill[blue!60!black](3.53,-2.28) circle(1.5pt);\fill[blue!60!black](3.53,-2.66) circle(1.5pt);
\draw[blue!60!black,thick,fill=white](3.53,-1.90) circle(.085);
\draw[blue!60!black,thick](3.45,-1.90)--(3.62,-1.90);\draw[blue!60!black,thick](3.53,-1.98)--(3.53,-1.81);
\node[blue!60!black,right,inner sep=1.5pt] at (3.53,-1.74) {$\RTOFE$};
\node[g1] at (4.91,-1.52) {$X$};
\draw(5.41,-1.90)--(5.41,-1.52);\fill(5.41,-1.90) circle(1.5pt);
\draw[fill=white](5.41,-1.52) circle(.075);\draw(5.34,-1.52)--(5.49,-1.52);\draw(5.41,-1.59)--(5.41,-1.45);
\draw[blue!60!black,thick](6.36,-0.76)--(6.36,-1.52);
\fill[blue!60!black](6.36,-1.14) circle(1.5pt);\fill[blue!60!black](6.36,-1.52) circle(1.5pt);
\draw[blue!60!black,thick,fill=white](6.36,-0.76) circle(.085);
\draw[blue!60!black,thick](6.28,-0.76)--(6.45,-0.76);\draw[blue!60!black,thick](6.36,-0.84)--(6.36,-0.68);
\node[blue!60!black,right,inner sep=1.5pt] at (6.36,-0.60) {$\RTOFE$};
\draw(7.79,-0.00)--(7.79,-0.76);\fill(7.79,-0.38) circle(1.5pt);\fill(7.79,-0.76) circle(1.5pt);
\draw[fill=white](7.79,-0.00) circle(.085);\draw(7.71,-0.00)--(7.88,-0.00);\draw(7.79,-0.09)--(7.79,0.09);
\node[act,anchor=west,minimum height=2.56cm,minimum width=1.5cm] at (8.54,-1.52) {$\LADDER^{-1}$};
\draw[orange!55!black](0.35,0.22)--(0.35,0.30)--(1.03,0.30)--(1.03,0.22);
\node[cost,above,align=center,inner sep=1pt] at (0.69,0.30) {top\\4};
\draw[orange!55!black](1.55,0.22)--(1.55,0.30)--(3.99,0.30)--(3.99,0.22);
\node[cost,above,align=center,inner sep=1pt] at (2.77,0.30) {down sweep\\10};
\draw[orange!55!black](4.71,0.22)--(4.71,0.30)--(5.64,0.30)--(5.64,0.22);
\node[cost,above,align=center,inner sep=1pt] at (5.18,0.30) {bottom\\1};
\draw[orange!55!black](6.16,0.22)--(6.16,0.30)--(6.82,0.30)--(6.82,0.22);
\node[cost,above,align=center,inner sep=1pt] at (6.49,0.30) {up sweep\\5};
\draw[orange!55!black](7.49,0.22)--(7.49,0.30)--(8.09,0.30)--(8.09,0.22);
\node[cost,above,align=center,inner sep=1pt] at (7.79,0.30) {Toffoli\\8};
\node[cost,above,inner sep=1pt] at (9.29,0.30) {20};
\end{tikzpicture}
\par\medskip
\small\textbf{(b) Seven controls}\par\smallskip
\begin{tikzpicture}[x=1cm,y=1cm,font=\scriptsize,g1/.style={draw,fill=white,inner sep=1.2pt,minimum size=.3cm},act/.style={draw,fill=white,align=center,inner sep=3pt},cost/.style={text=orange!55!black,font=\scriptsize\bfseries}]
\draw(0.00,-0.00)--(11.47,-0.00);\node[left] at (0.00,-0.00) {$q_{0}{:}\;t$};
\draw(0.00,-0.38)--(11.47,-0.38);\node[left] at (0.00,-0.38) {$q_{1}{:}\;c_{1}$};
\draw(0.00,-0.76)--(11.47,-0.76);\node[left] at (0.00,-0.76) {$q_{2}{:}\;\ket{0}$};
\draw(0.00,-1.14)--(11.47,-1.14);\node[left] at (0.00,-1.14) {$q_{3}{:}\;c_{3}$};
\draw(0.00,-1.52)--(11.47,-1.52);\node[left] at (0.00,-1.52) {$q_{4}{:}\;c_{4}$};
\draw(0.00,-1.90)--(11.47,-1.90);\node[left] at (0.00,-1.90) {$q_{5}{:}\;c_{5}$};
\draw(0.00,-2.28)--(11.47,-2.28);\node[left] at (0.00,-2.28) {$q_{6}{:}\;c_{6}$};
\draw(0.00,-2.66)--(11.47,-2.66);\node[left] at (0.00,-2.66) {$q_{7}{:}\;c_{7}$};
\draw(0.00,-3.04)--(11.47,-3.04);\node[left] at (0.00,-3.04) {$q_{8}{:}\;c_{8}$};
\node[act,minimum height=1.04cm,minimum width=.55cm] at (0.69,-0.76) {$\AND$};
\node[g1] at (1.75,-1.14) {$X$};
\draw[blue!60!black,thick](2.25,-1.14)--(2.25,-1.90);
\fill[blue!60!black](2.25,-1.52) circle(1.5pt);\fill[blue!60!black](2.25,-1.90) circle(1.5pt);
\draw[blue!60!black,thick,fill=white](2.25,-1.14) circle(.085);
\draw[blue!60!black,thick](2.17,-1.14)--(2.33,-1.14);\draw[blue!60!black,thick](2.25,-1.23)--(2.25,-1.06);
\node[blue!60!black,right,inner sep=1.5pt] at (2.25,-0.98) {$\RTOFE$};
\node[g1] at (3.43,-1.90) {$X$};
\draw(3.93,-2.28)--(3.93,-1.90);\fill(3.93,-2.28) circle(1.5pt);
\draw[fill=white](3.93,-1.90) circle(.075);\draw(3.85,-1.90)--(4.00,-1.90);\draw(3.93,-1.97)--(3.93,-1.82);
\node[g1] at (4.48,-2.28) {$X$};
\draw[blue!60!black,thick](4.98,-2.28)--(4.98,-3.04);
\fill[blue!60!black](4.98,-2.66) circle(1.5pt);\fill[blue!60!black](4.98,-3.04) circle(1.5pt);
\draw[blue!60!black,thick,fill=white](4.98,-2.28) circle(.085);
\draw[blue!60!black,thick](4.90,-2.28)--(5.07,-2.28);\draw[blue!60!black,thick](4.98,-2.37)--(4.98,-2.20);
\node[blue!60!black,right,inner sep=1.5pt] at (4.98,-2.12) {$\RTOFE$};
\node[g1] at (5.76,-1.52) {$X$};
\draw[blue!60!black,thick](6.26,-1.52)--(6.26,-2.28);
\fill[blue!60!black](6.26,-1.90) circle(1.5pt);\fill[blue!60!black](6.26,-2.28) circle(1.5pt);
\draw[blue!60!black,thick,fill=white](6.26,-1.52) circle(.085);
\draw[blue!60!black,thick](6.18,-1.52)--(6.35,-1.52);\draw[blue!60!black,thick](6.26,-1.60)--(6.26,-1.44);
\node[blue!60!black,right,inner sep=1.5pt] at (6.26,-1.36) {$\RTOFE$};
\draw[blue!60!black,thick](7.44,-0.76)--(7.44,-1.52);
\fill[blue!60!black](7.44,-1.14) circle(1.5pt);\fill[blue!60!black](7.44,-1.52) circle(1.5pt);
\draw[blue!60!black,thick,fill=white](7.44,-0.76) circle(.085);
\draw[blue!60!black,thick](7.36,-0.76)--(7.53,-0.76);\draw[blue!60!black,thick](7.44,-0.84)--(7.44,-0.68);
\node[blue!60!black,right,inner sep=1.5pt] at (7.44,-0.60) {$\RTOFE$};
\draw(8.87,-0.00)--(8.87,-0.76);\fill(8.87,-0.38) circle(1.5pt);\fill(8.87,-0.76) circle(1.5pt);
\draw[fill=white](8.87,-0.00) circle(.085);\draw(8.79,-0.00)--(8.96,-0.00);\draw(8.87,-0.09)--(8.87,0.09);
\node[act,anchor=west,minimum height=2.94cm,minimum width=1.5cm] at (9.62,-1.71) {$\LADDER^{-1}$};
\draw[orange!55!black](0.35,0.22)--(0.35,0.30)--(1.03,0.30)--(1.03,0.22);
\node[cost,above,align=center,inner sep=1pt] at (0.69,0.30) {top\\4};
\draw[orange!55!black](1.55,0.22)--(1.55,0.30)--(2.71,0.30)--(2.71,0.22);
\node[cost,above,align=center,inner sep=1pt] at (2.13,0.30) {down sweep\\5};
\draw[orange!55!black](3.23,0.22)--(3.23,0.30)--(6.72,0.30)--(6.72,0.22);
\node[cost,above,align=center,inner sep=1pt] at (4.98,0.30) {bottom\\11};
\draw[orange!55!black](7.24,0.22)--(7.24,0.30)--(7.90,0.30)--(7.90,0.22);
\node[cost,above,align=center,inner sep=1pt] at (7.57,0.30) {up sweep\\5};
\draw[orange!55!black](8.57,0.22)--(8.57,0.30)--(9.17,0.30)--(9.17,0.22);
\node[cost,above,align=center,inner sep=1pt] at (8.87,0.30) {Toffoli\\8};
\node[cost,above,inner sep=1pt] at (10.37,0.30) {25};
\end{tikzpicture}
\caption{The circuit of Theorem~\ref{thm:helper} for $n=6$ and $n=7$.
The cell $\AND$ is the in-place conjunction of
Figure~\ref{fig:helper-cells}. Each blue gate is the relative-phase
Toffoli gate $\RTOFE$ whose target is at one end of three adjacent qubits.
The numbers are CNOT counts: $\LADDER$ has $5n-10$ of them, and the whole
circuit $2(5n-10)+8=10n-12$, which is $48$ and $58$ here. An $X$ gate
before a cell turns a qubit known to hold $1$ into one that holds
$0$. For odd $n$, the bottom copies the last unpaired control one
position toward the target before the deepest conjunction.}
\Description{Two circuit diagrams on eight and nine wires. Each starts
with a box AND on wires one to three, continues with relative-phase
Toffoli gates that move away from the target and then back toward it,
followed by a Toffoli gate onto the target wire and a box for the
inverse of LADDER. Brackets above the gates give the CNOT counts of the
top, the down sweep, the bottom, the up sweep, and the exact Toffoli
gate.}
\label{fig:helper-sweeps}
\end{figure}
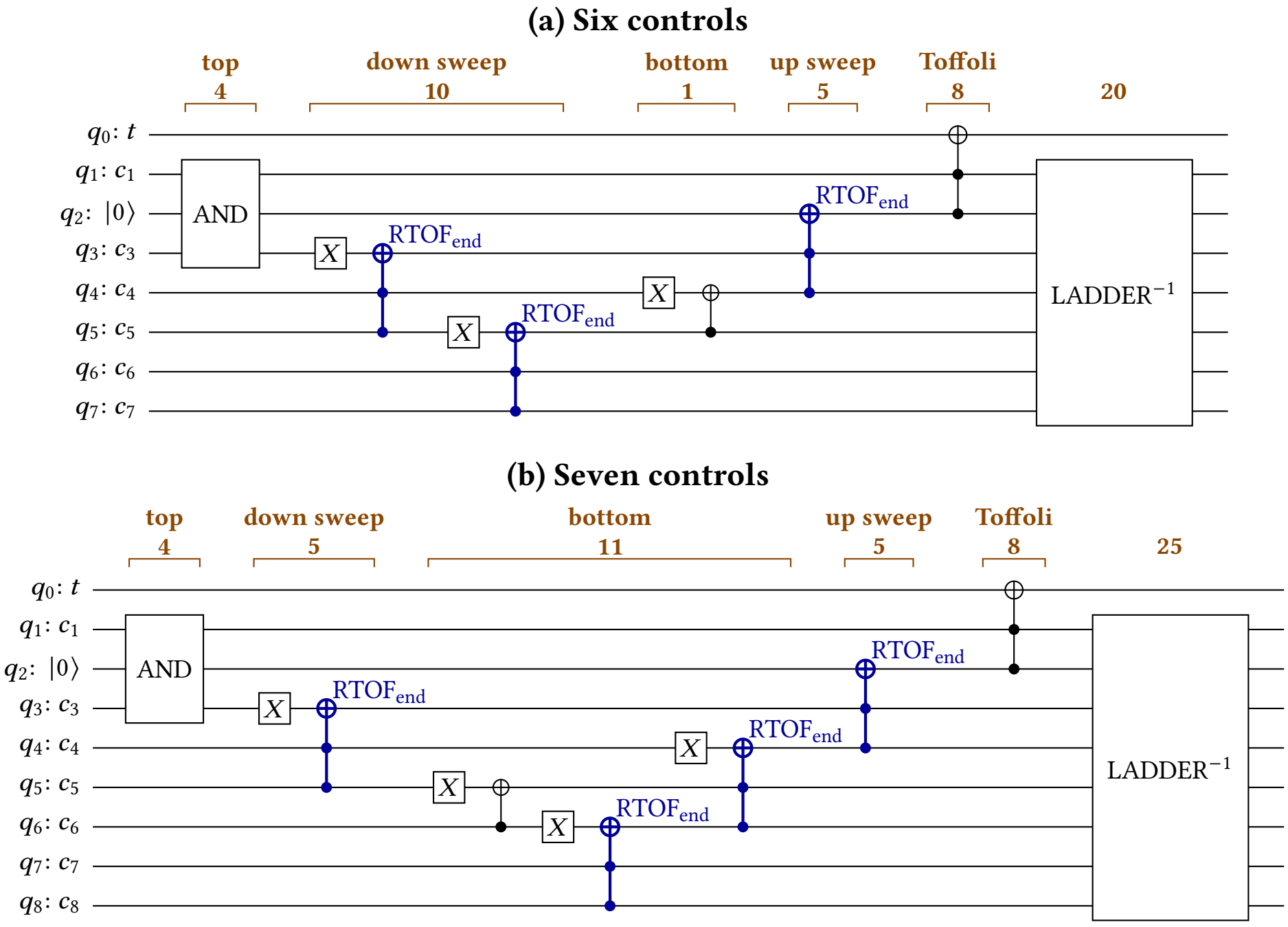

Figure~\ref{fig:helper-sweeps} shows the cells of $\LADDER$ for $n=6$ and
$n=7$, and Table~\ref{tab:helper-trace} follows two inputs for $n=6$.
In the second input $c_3=0$, hence $z_0=0$. The value left on
$q_2$ is then meaningless (it is $1$), and the flag on $q_1$ prevents
the Toffoli gate from acting.

\begin{table}[t]
\caption{Bit values on $q_1,\ldots,q_7$ during $\LADDER$ for $n=6$
(Figure~\ref{fig:helper-sweeps}a). The helper qubit $q_2$ starts at
$0$. After $\LADDER$, the conjunction of the bits on $q_1$ and $q_2$ equals
the conjunction of the six controls: $1$ for the first input and $0$
for the second.}
\label{tab:helper-trace}
\small
\begin{tabular}{@{}lccccccc@{\qquad}ccccccc@{}}
\toprule
 & \multicolumn{7}{c}{all controls 1} & \multicolumn{7}{c}{$c_3=0$, the others 1}\\
after & $q_{1}$ & $q_{2}$ & $q_{3}$ & $q_{4}$ & $q_{5}$ & $q_{6}$ & $q_{7}$ & $q_{1}$ & $q_{2}$ & $q_{3}$ & $q_{4}$ & $q_{5}$ & $q_{6}$ & $q_{7}$\\ \midrule
input & 1 & 0 & 1 & 1 & 1 & 1 & 1 & 1 & 0 & 0 & 1 & 1 & 1 & 1\\
top $\AND$ & 1 & 0 & 1 & 1 & 1 & 1 & 1 & 0 & 1 & 0 & 1 & 1 & 1 & 1\\
$\DOWN_1$ & 1 & 0 & 1 & 1 & 1 & 1 & 1 & 0 & 1 & 0 & 1 & 1 & 1 & 1\\
$\DOWN_2$ & 1 & 0 & 1 & 1 & 1 & 1 & 1 & 0 & 1 & 0 & 1 & 1 & 1 & 1\\
bottom & 1 & 0 & 1 & 1 & 1 & 1 & 1 & 0 & 1 & 0 & 1 & 1 & 1 & 1\\
$\UP_1$ & 1 & 1 & 1 & 1 & 1 & 1 & 1 & 0 & 1 & 0 & 1 & 1 & 1 & 1\\
\bottomrule
\end{tabular}
\end{table}

\begin{figure}[t]
\centering
\begin{tikzpicture}[x=1cm,y=1cm,font=\scriptsize,g1/.style={draw,fill=white,inner sep=1.2pt,minimum size=.3cm},act/.style={draw,fill=white,align=center,inner sep=3pt},cost/.style={text=orange!55!black,font=\scriptsize\bfseries}]
\draw(0.00,-0.00)--(4.39,-0.00);\node[left] at (0.00,-0.00) {$q_0$};
\draw(0.00,-0.38)--(4.39,-0.38);\node[left] at (0.00,-0.38) {$q_1$};
\draw(0.00,-0.76)--(4.39,-0.76);\node[left] at (0.00,-0.76) {$q_2$};
\node[g1] at (0.35,-0.38) {$H$};
\node[g1] at (0.81,-0.38) {$T^\dagger$};
\draw(1.27,-0.00)--(1.27,-0.38);\fill(1.27,-0.00) circle(1.5pt);
\draw[fill=white](1.27,-0.38) circle(.075);\draw(1.20,-0.38)--(1.34,-0.38);\draw(1.27,-0.46)--(1.27,-0.30);
\node[g1] at (1.73,-0.38) {$T$};
\draw(2.19,-0.76)--(2.19,-0.38);\fill(2.19,-0.76) circle(1.5pt);
\draw[fill=white](2.19,-0.38) circle(.075);\draw(2.11,-0.38)--(2.27,-0.38);\draw(2.19,-0.46)--(2.19,-0.30);
\node[g1] at (2.65,-0.38) {$T^\dagger$};
\draw(3.11,-0.00)--(3.11,-0.38);\fill(3.11,-0.00) circle(1.5pt);
\draw[fill=white](3.11,-0.38) circle(.075);\draw(3.03,-0.38)--(3.19,-0.38);\draw(3.11,-0.46)--(3.11,-0.30);
\node[g1] at (3.57,-0.38) {$T$};
\node[g1] at (4.03,-0.38) {$H$};
\node at (4.69,-0.38) {$=$};
\node[act,anchor=west,minimum height=1.06cm] at (4.99,-0.38) {$x_1\mathrel{\oplus}=x_0x_2$\\phase $(-1)^{x_1x_2}(-i)^{x_0x_2}$};
\node[cost,anchor=west] at (0,0.38) {$\RTOF$: 3 CNOTs};
\end{tikzpicture}
\par\medskip
\begin{tikzpicture}[x=1cm,y=1cm,font=\scriptsize,g1/.style={draw,fill=white,inner sep=1.2pt,minimum size=.3cm},act/.style={draw,fill=white,align=center,inner sep=3pt},cost/.style={text=orange!55!black,font=\scriptsize\bfseries}]
\draw(0.00,-0.00)--(5.31,-0.00);\node[left] at (0.00,-0.00) {$q_0$};
\draw(0.00,-0.38)--(5.31,-0.38);\node[left] at (0.00,-0.38) {$q_1$};
\draw(0.00,-0.76)--(5.31,-0.76);\node[left] at (0.00,-0.76) {$q_2$};
\node[g1] at (0.35,-0.00) {$H$};
\node[g1] at (0.81,-0.00) {$T$};
\draw(1.27,-0.38)--(1.27,-0.00);\fill(1.27,-0.38) circle(1.5pt);
\draw[fill=white](1.27,-0.00) circle(.075);\draw(1.20,-0.00)--(1.34,-0.00);\draw(1.27,-0.07)--(1.27,0.07);
\node[g1] at (1.73,-0.00) {$T^\dagger$};
\draw(2.19,-0.76)--(2.19,-0.38);\fill(2.19,-0.76) circle(1.5pt);
\draw[fill=white](2.19,-0.38) circle(.075);\draw(2.11,-0.38)--(2.27,-0.38);\draw(2.19,-0.46)--(2.19,-0.30);
\draw(2.65,-0.38)--(2.65,-0.00);\fill(2.65,-0.38) circle(1.5pt);
\draw[fill=white](2.65,-0.00) circle(.075);\draw(2.57,-0.00)--(2.73,-0.00);\draw(2.65,-0.07)--(2.65,0.07);
\node[g1] at (3.11,-0.00) {$T^\dagger$};
\draw(3.57,-0.76)--(3.57,-0.38);\fill(3.57,-0.76) circle(1.5pt);
\draw[fill=white](3.57,-0.38) circle(.075);\draw(3.49,-0.38)--(3.65,-0.38);\draw(3.57,-0.46)--(3.57,-0.30);
\draw(4.03,-0.38)--(4.03,-0.00);\fill(4.03,-0.38) circle(1.5pt);
\draw[fill=white](4.03,-0.00) circle(.075);\draw(3.96,-0.00)--(4.11,-0.00);\draw(4.03,-0.07)--(4.03,0.07);
\node[g1] at (4.49,-0.00) {$T$};
\node[g1] at (4.95,-0.00) {$H$};
\node at (5.61,-0.38) {$=$};
\node[act,anchor=west,minimum height=1.06cm] at (5.91,-0.38) {$x_0\mathrel{\oplus}=x_1x_2$\\phase $(-1)^{x_0(x_1\oplus x_2)}(-i)^{x_1x_2}$};
\node[cost,anchor=west] at (0,0.38) {$\RTOFE$: 5 CNOTs};
\end{tikzpicture}
\par\medskip
\begin{tikzpicture}[x=1cm,y=1cm,font=\scriptsize,g1/.style={draw,fill=white,inner sep=1.2pt,minimum size=.3cm},act/.style={draw,fill=white,align=center,inner sep=3pt},cost/.style={text=orange!55!black,font=\scriptsize\bfseries}]
\draw(0.00,-0.00)--(3.20,-0.00);\node[left] at (0.00,-0.00) {$q_0$};
\draw(0.00,-0.38)--(3.20,-0.38);\node[left] at (0.00,-0.38) {$q_1$};
\draw(0.00,-0.76)--(3.20,-0.76);\node[left] at (0.00,-0.76) {$q_2$};
\node[g1] at (0.50,-0.76) {$X$};
\node[act,minimum height=1.06cm,minimum width=.7cm] at (1.3,-0.38) {$\RTOF$};
\node[g1] at (2.10,-0.76) {$X$};
\draw(2.75,-0.38)--(2.75,-0.00);\fill(2.75,-0.38) circle(1.5pt);
\draw[fill=white](2.75,-0.00) circle(.075);\draw(2.67,-0.00)--(2.83,-0.00);\draw(2.75,-0.07)--(2.75,0.07);
\node at (3.5,-0.38) {$=$};
\node[act,anchor=west,minimum height=1.06cm] at (3.8,-0.38) {$x_1\mathrel{\oplus}=x_0(1-x_2)$,\\ then $x_0\mathrel{\oplus}=x_1$\\[2pt]$(x_0,0,x_2)\mapsto(x_0x_2,\;x_0(1-x_2),\;x_2)$};
\node[cost,anchor=west] at (0,0.38) {$\AND$: 4 CNOTs};
\end{tikzpicture}
\caption{The cells as circuits and as actions on a basis state
$\ket{x_0,x_1,x_2}$. The boxes $T$ and $T^\dagger$ are $P(\tfrac\pi4)$
and $P(-\tfrac\pi4)$. In the phases, $x_0,x_1,x_2$ are the bit values
before the cell.}
\Description{Three rows. Each row shows a circuit on three wires, an
equals sign, and a box that states which bit the circuit changes and
the phase it introduces. The first circuit has three CNOTs into the
middle wire, the second five CNOTs, and the third consists of an X
gate, the first circuit, another X gate, and one CNOT.}
\label{fig:helper-cells}
\end{figure}
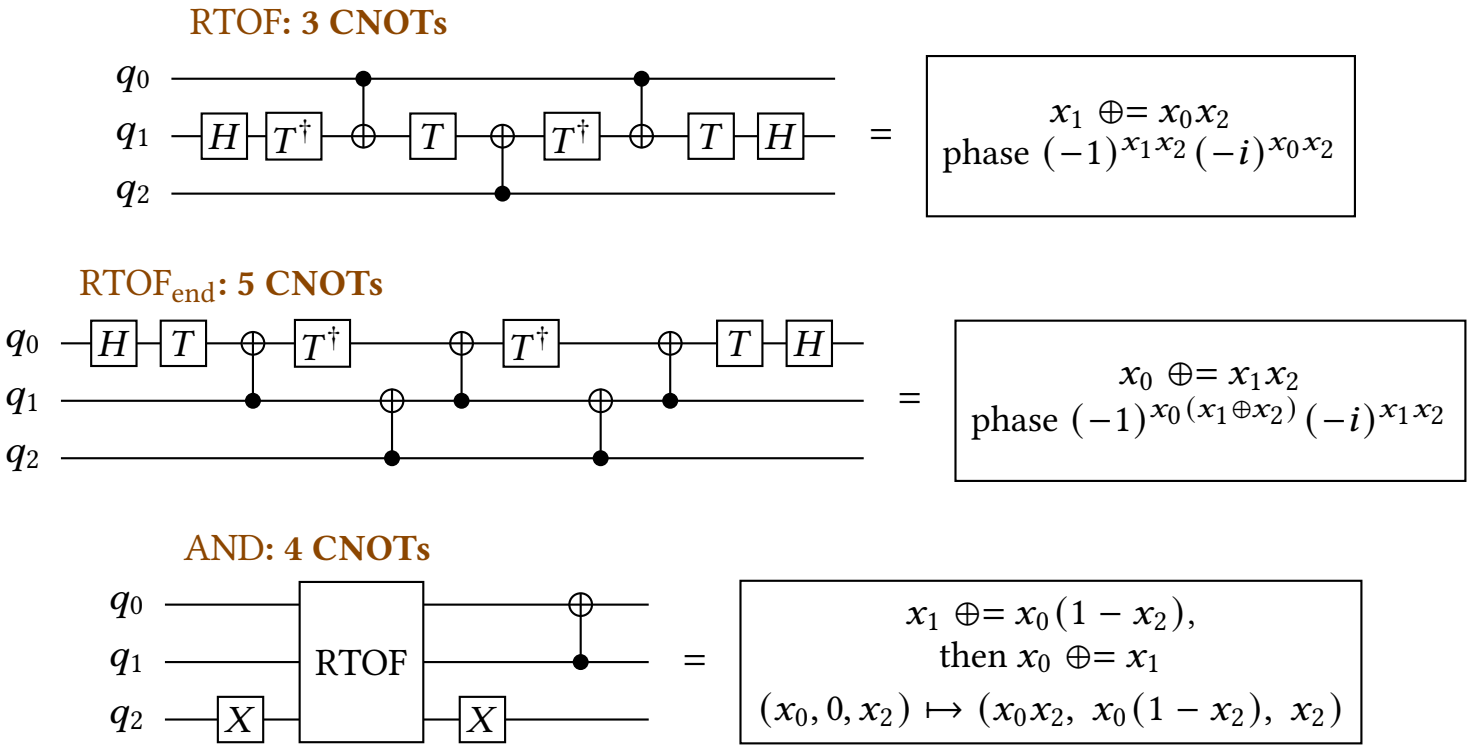

\paragraph{The Cells.}
All cells act on three adjacent qubits, which we call $q_0,q_1,q_2$ in
this paragraph only. We abbreviate $\CX_{ij}=\CX(q_i,q_j)$, and
write $H_i$, $X_i$, and $P_i(\theta)$ for single-qubit gates on $q_i$.
The cells are
\begingroup\allowdisplaybreaks
\begin{align*}
 \RTOF={}&H_1P_1(-\tfrac\pi4)\,\CX_{01}\,P_1(\tfrac\pi4)\,\CX_{21}\,
      P_1(-\tfrac\pi4)\,\CX_{01}\,P_1(\tfrac\pi4)H_1,\\
 \RTOFE={}&H_0P_0(\tfrac\pi4)\,\CX_{10}\,P_0(-\tfrac\pi4)\,\CX_{21}\CX_{10}\,
      P_0(-\tfrac\pi4)\,\CX_{21}\CX_{10}\,P_0(\tfrac\pi4)H_0,\\
 \AND={}&X_2\,\RTOF\,X_2\,\CX_{10},\\
 C^2(X)={}&H_0\,P_0(\tfrac\pi4)P_1(\tfrac\pi4)P_2(\tfrac\pi4)\,
      \CX_{01}P_1(-\tfrac\pi4)\,\CX_{12}P_2(\tfrac\pi4)\\
     &\CX_{01}\CX_{12}P_2(-\tfrac\pi4)\,\CX_{01}\CX_{12}P_2(-\tfrac\pi4)\,
      \CX_{01}\CX_{12}\,H_0 .
\end{align*}
\endgroup
Here $\RTOF$ is the relative-phase Toffoli gate with its target between
its controls, which Appendix~\ref{sec:increment-details} also uses,
$\RTOFE$ is a relative-phase Toffoli gate with its target at one end,
$\AND$ is an in-place conjunction, and $C^2(X)$ is the exact Toffoli gate.
Figure~\ref{fig:helper-cells} draws the first three.

\begin{lemma}[Cells]\label{lem:helper-cells}
For all bits $x_0,x_1,x_2$,
\begin{align*}
 \RTOF\ket{x_0,x_1,x_2}&=(-1)^{x_1x_2}(-i)^{x_0x_2}\,
   \ket{x_0,\;x_1\oplus x_0x_2,\;x_2},\\
 \RTOFE\ket{x_0,x_1,x_2}&=(-1)^{x_0(x_1\oplus x_2)}(-i)^{x_1x_2}\,
   \ket{x_0\oplus x_1x_2,\;x_1,\;x_2},\\
 \AND\ket{x_0,x_1,x_2}&=\phi\,\ket{x_0\oplus x_1',\;x_1',\;x_2},
   \qquad x_1'=x_1\oplus x_0(1-x_2),\\
 C^2(X)\ket{x_0,x_1,x_2}&=\ket{x_0\oplus x_1x_2,\;x_1,\;x_2},
\end{align*}
where $\phi=(-1)^{x_1(1-x_2)}(-i)^{x_0(1-x_2)}$. In particular,
$\AND\ket{x_0,0,x_2}=\phi\,\ket{x_0x_2,\;x_0(1-x_2),\;x_2}$. The cells
$\RTOF$, $\RTOFE$, $\AND$, and $C^2(X)$ use $3$, $5$, $4$, and $8$ CNOTs, all between
adjacent qubits.
\end{lemma}

\begin{proof}
The CNOT counts are read from the gate sequences. Write
$T=P(\tfrac\pi4)$, and recall $XP(\theta)X=e^{i\theta}P(-\theta)$.

\emph{The cell $\RTOFE$.} The gate $\CX_{10}$ between two gates $\CX_{21}$ adds
$x_1\oplus x_2$ to $q_0$, and $q_1$ is restored afterwards. For fixed
$x_1,x_2$, the cell therefore applies to $q_0$ the gates
$H,T,X^{a},T^\dagger,X^{b},T^\dagger,X^{a},T,H$ in this order, with
$a=x_1$ and $b=x_1\oplus x_2$, that is, the matrix
$H\,(T\,X^{a}T^\dagger X^{b}T^\dagger X^{a}T)\,H$. The inner product is
$I$ for $(a,b)=(0,0)$ and $X$ for $(0,1)$. For $(1,1)$ it is
$TX\,T^\dagger(XT^\dagger X)T=e^{-i\pi/4}TXT=X$. For $(1,0)$ it is
$TXP(-\tfrac\pi2)XT=-iP(\pi)=-iZ$. Conjugation by $H$ exchanges $X$
and $Z$. Hence $\RTOFE$ multiplies the state by $(-1)^{x_0}$ when
$x_1\oplus x_2=1$, does nothing when $x_1=x_2=0$, and applies $-iX$ to
$q_0$ when $x_1=x_2=1$, as claimed.

\emph{The cell $\RTOF$.} For fixed $x_0,x_2$ the cell applies to $q_1$ the
matrix $H\,(T\,X^{a}T^\dagger X^{b}T\,X^{a}T^\dagger)\,H$ with $a=x_0$
and $b=x_2$. The inner product is $I$ for $b=0$, and $X$ for
$(a,b)=(0,1)$. For $(1,1)$ it is
$TXT^\dagger(XTX)T^\dagger=e^{i\pi/4}TXP(-\tfrac{3\pi}4)=-iZX$.
After conjugation by $H$ these are $I$, $Z$, and $-iXZ$, which is the
stated action.

\emph{The cell $\AND$.} Conjugating $\RTOF$ by $X_2$ replaces $x_2$ by
$1-x_2$ in its action, so the first three factors add $x_0(1-x_2)$ to
$q_1$ with the phase $\phi$. The gate $\CX_{10}$ then adds the new value
of $q_1$ to $q_0$. When $x_1=0$, the new values are
$x_1'=x_0(1-x_2)$ and $x_0\oplus x_0(1-x_2)=x_0x_2$.

\emph{The cell $C^2(X)$.} Between its two Hadamard gates, the sequence
first applies $P(\tfrac\pi4)$ to each qubit. Its CNOTs then make $q_1$
hold $x_0\oplus x_1$, and make $q_2$ hold, in turn,
$x_0\oplus x_1\oplus x_2$, $x_0\oplus x_2$, and $x_1\oplus x_2$. A
gate $P(\pm\tfrac\pi4)$ is applied to each of these four parities, and
the last CNOTs restore both qubits. The
total phase is $e^{i\pi\Sigma/4}$ with
$\Sigma=x_0+x_1+x_2-(x_0\oplus x_1)-(x_0\oplus x_2)-(x_1\oplus x_2)
+(x_0\oplus x_1\oplus x_2)=4x_0x_1x_2$, that is, $(-1)^{x_0x_1x_2}$.
Conjugating this sign by $H_0$ gives the Toffoli gate with target
$q_0$.
\end{proof}

\paragraph{The Circuit $\LADDER$.}
We return to the line $q_0,\ldots,q_{n+1}$ of
Theorem~\ref{thm:helper}. Write $c_p$ for the control bit on $q_p$,
for $p=1$ and $3\le p\le n+1$, and let $K=\lfloor(n-2)/2\rfloor\ge1$,
so that $n=2K+2$ or $n=2K+3$. We write $\RTOFE(q_a\leftarrow q_b,q_c)$ for the cell
$\RTOFE$ with target $q_a$ and controls $q_b,q_c$, where $q_a,q_b,q_c$ are
consecutive, and $\AND(q_1,q_2,q_3)$ for the cell $\AND$ on these qubits in
this order. The circuit $\LADDER$ consists of four stages, executed in the
order listed.
\begin{description}
\item[Top.] $\AND(q_1,q_2,q_3)$.
\item[Down sweep.] For $k=1,\ldots,K$ when $n$ is even, and for
$k=1,\ldots,K-1$ when $n$ is odd, in increasing order of $k$:
\[
 \DOWN_k=X(q_{2k+1}),\;\RTOFE(q_{2k+1}\leftarrow q_{2k+2},q_{2k+3}).
\]
\item[Bottom.] Let $\FLIP$ denote $X(q_{2K})$ if $K\ge2$, and the empty
sequence if $K=1$. For even $n$ the bottom is
$\FLIP,\;\CX(q_{2K+1},q_{2K})$. For odd $n$ it is
\begin{gather*}
 X(q_{2K+1}),\;\CX(q_{2K+2},q_{2K+1}),\;
 X(q_{2K+2}),\;\RTOFE(q_{2K+2}\leftarrow q_{2K+3},q_{2K+4}),\\
 \FLIP,\;\RTOFE(q_{2K}\leftarrow q_{2K+1},q_{2K+2}).
\end{gather*}
\item[Up sweep.] For $k=K-1,\ldots,1$, in decreasing order of $k$:
$\UP_k=\RTOFE(q_{2k}\leftarrow q_{2k+1},q_{2k+2})$, preceded by $X(q_{2k})$ if
$k\ge2$.
\end{description}
The distinction between $k=1$ and $k\ge2$ arises because the cell
that writes onto $q_2$ meets the helper qubit, which holds $0$ when it
matters, whereas the cells that write onto $q_4,q_6,\ldots$ meet
controls, which hold $1$ when it matters.

\begin{lemma}[Flags]\label{lem:helper-flags}
Let $n\ge4$, and apply $\LADDER$ to a basis state in which $q_2$ holds $0$
and $q_p$ holds $c_p$ for $p=1$ and $3\le p\le n+1$. The result is a
basis state, up to a phase, in which $q_1$ holds $c_1c_3$ and, if
$c_3=1$, the qubit $q_2$ holds $\prod_{p=4}^{n+1}c_p$. Consequently
the conjunction of the bits on $q_1$ and $q_2$ equals
$c_1c_3c_4\cdots c_{n+1}$ for every input.
\end{lemma}

\begin{proof}
By Lemma~\ref{lem:helper-cells}, every gate of $\LADDER$ maps a basis state to
a basis state times a phase, so it suffices to follow the bits. We use
two facts: $\RTOFE$ changes only its target, and $\AND$ leaves its third
qubit unchanged.

\emph{Bits after the top and the down sweep.} The top writes
$c_1c_3$ onto $q_1$ and $e_1=c_1(1-c_3)$ onto $q_2$, and it leaves
$c_3$ on $q_3$. No later gate of $\LADDER$ acts on $q_1$. When $\DOWN_k$ is
executed, $q_{2k+1}$ still holds $c_{2k+1}$: for $k=1$ by the previous
sentence, and for $k\ge2$ because $q_{2k+1}$ was until then only a
control of $\DOWN_{k-1}$. Likewise $q_{2k+2}$ and $q_{2k+3}$ hold their
initial bits. Hence $\DOWN_k$ leaves on $q_{2k+1}$ the bit
\begin{equation}\label{eq:helper-v}
 v_k=(1-c_{2k+1})\oplus c_{2k+2}c_{2k+3},
\end{equation}
which no later gate changes. For $k\ge2$ put $e_k=1-c_{2k}$. Until
the bottom or the up sweep writes onto $q_{2k}$, this qubit holds
$c_{2k}$ if $k\ge2$, having been only a control of $\DOWN_{k-1}$, and
$e_1$ if $k=1$. The $X$ gate on $q_{2k}$, which is present exactly when $k\ge2$,
therefore makes $q_{2k}$ hold $e_k$ just before it is written.

\emph{Bits written by the bottom and the up sweep.} Let $w_k$ be the
final bit on $q_{2k}$, for $1\le k\le K$. The cells are executed in
decreasing order of $k$, so when $\UP_k$ is executed, $q_{2k+1}$ holds
$v_k$ and $q_{2k+2}$ holds $w_{k+1}$. Hence
\begin{equation}\label{eq:helper-w}
 w_k=e_k\oplus v_kw_{k+1}\qquad(1\le k\le K-1).
\end{equation}
For even $n$ the bottom gives $w_K=e_K\oplus v_K$. For odd $n$, the
qubit $q_{2K+1}$ holds $c_{2K+1}$ when the bottom starts, by the
argument given for $\DOWN_k$, and $q_{2K+2},q_{2K+3},q_{2K+4}$ hold
their initial bits. The
first two gates of the bottom leave $u=(1-c_{2K+1})\oplus c_{2K+2}$
on $q_{2K+1}$. The next two leave
$s=(1-c_{2K+2})\oplus c_{2K+3}c_{2K+4}$ on $q_{2K+2}$, since the
CNOT read $q_{2K+2}$ before it was changed, and the last cell gives
$w_K=e_K\oplus us$.

\emph{Claim.} For $1\le k\le K$: if $e_k=0$ and $c_{2k+1}=1$, then
$w_k=\prod_{p=2k+2}^{n+1}c_p$.

We prove the claim by induction on $k$, downward from $k=K$. Let
$k=K$ and assume $e_K=0$ and $c_{2K+1}=1$. For even $n$, where
$n+1=2K+3$, Equation~\eqref{eq:helper-v} gives
$w_K=v_K=c_{2K+2}c_{2K+3}$. For odd $n$, where $n+1=2K+4$, we have
$u=c_{2K+2}$, and
$us=c_{2K+2}\bigl((1-c_{2K+2})\oplus c_{2K+3}c_{2K+4}\bigr)
=c_{2K+2}c_{2K+3}c_{2K+4}$,
because the bracket equals $c_{2K+3}c_{2K+4}$ when $c_{2K+2}=1$. In
both cases $w_K$ is the claimed product.

Now let $k<K$, assume the claim for $k+1$, and assume $e_k=0$ and
$c_{2k+1}=1$. By Equations~\eqref{eq:helper-v}
and~\eqref{eq:helper-w}, $v_k=c_{2k+2}c_{2k+3}$ and $w_k=v_kw_{k+1}$.
If $v_k=0$, then $w_k=0$, and the claimed product is also $0$ because
it contains $c_{2k+2}c_{2k+3}$. If $v_k=1$, then $c_{2k+2}=1$, which
is $e_{k+1}=0$, and $c_{2k+3}=1$. The induction hypothesis gives
$w_{k+1}=\prod_{p=2k+4}^{n+1}c_p$, and therefore
$w_k=c_{2k+2}c_{2k+3}\prod_{p=2k+4}^{n+1}c_p$. This proves the claim.

\emph{Conclusion.} If $c_3=1$, then $e_1=c_1(1-c_3)=0$, and the claim
for $k=1$ shows that $q_2$ holds $w_1=\prod_{p=4}^{n+1}c_p$. For the
last statement, if $c_1c_3=1$ the conjunction of the two bits is
$w_1$, which is then the product of the remaining controls. If
$c_1c_3=0$ it is $0$, and so is the conjunction of all controls.
\end{proof}

\begin{lemma}[Conjugation]\label{lem:helper-conjugation}
Let $\LADDER$ be a circuit on $q_1,\ldots,q_{n+1}$ that maps every basis
state $\ket{y}$ to $\varphi(y)\ket{\pi(y)}$, where $\pi$ is a
permutation and $|\varphi(y)|=1$. Then
$\LADDER,\;C^2(X)(q_1,q_2\to q_0),\;\LADDER^{-1}$ maps $\ket{x}\ket{y}$, with
$x$ the bit on $q_0$, to $\ket{x\oplus f(y)}\ket{y}$, where $f(y)$ is
the conjunction of the bits of $\pi(y)$ on $q_1$ and $q_2$.
\end{lemma}

\begin{proof}
The three steps give
\[
 \ket{x}\ket{y}\;\mapsto\;\varphi(y)\ket{x}\ket{\pi(y)}
 \;\mapsto\;\varphi(y)\ket{x\oplus f(y)}\ket{\pi(y)}
 \;\mapsto\;\varphi(y)\overline{\varphi(y)}\,\ket{x\oplus f(y)}\ket{y},
\]
since the exact Toffoli gate changes only $q_0$, and $\LADDER^{-1}$ maps
$\ket{\pi(y)}$ to $\overline{\varphi(y)}\ket{y}$. The factor
$\varphi(y)\overline{\varphi(y)}$ is one.
\end{proof}

\paragraph{Putting Everything Together.}
\begin{proof}[Proof of Theorem~\ref{thm:helper}]
The circuit is~\eqref{eq:helper-form}, with $\LADDER$ as defined above, the
Toffoli gate implemented by the cell $C^2(X)$ on $(q_0,q_1,q_2)$, and
$\LADDER^{-1}$ obtained by reversing the gate sequence of $\LADDER$ and inverting
each gate. By Lemma~\ref{lem:helper-cells}, $\LADDER$ has the form required
by Lemma~\ref{lem:helper-conjugation}. Let $y$ be a basis state of
$q_1,\ldots,q_{n+1}$ in which the helper qubit $q_2$ holds $0$. By
Lemma~\ref{lem:helper-flags}, $f(y)$ is the conjunction of the $n$
controls. Lemma~\ref{lem:helper-conjugation} therefore shows that the
circuit flips the target exactly when all controls are one, and
returns $q_1,\ldots,q_{n+1}$ to $y$ with phase one. In particular the
controls are unchanged and the helper qubit is again $\ket{0}$. Every
CNOT of $\RTOF$, $\RTOFE$, $\AND$, and $C^2(X)$ is between adjacent qubits, and so is
every CNOT of the bottom.

For the count, Lemma~\ref{lem:helper-cells} gives $4$ CNOTs for the
top and $5$ for each cell $\DOWN_k$ and $\UP_k$. For even $n=2K+2$, the
stages of $\LADDER$ use
$4+5K+1+5(K-1)=10K=5n-10$ CNOTs. For odd $n=2K+3$, they use
$4+5(K-1)+(1+5+5)+5(K-1)=10K+5=5n-10$. The inverse $\LADDER^{-1}$ has the
same number, and $C^2(X)$ has $8$. The total is
\[
 2(5n-10)+8=10n-12 .
\]
Reflecting the line, so that $q_p$ becomes $q_{n+1-p}$, maps adjacent
qubits to adjacent qubits and puts the target at the other end.
\end{proof}

\paragraph{Remarks.}
Theorem~\ref{thm:helper} is formalized in Lean~4 with Mathlib, with
the gate list of this appendix. We also checked the circuit
numerically. Each cell was
multiplied out as a matrix. The circuit was then simulated as a
permutation with phases on all $2^{n+1}$ basis states with the helper
qubit in $\ket{0}$, for every $n\le20$, and on sampled basis states
for every $n\le62$. We do not claim that $10n-12$ is optimal. A
search, in a model that records only which qubits hold flags and which
are in a known state, over all sequences of the three-qubit operations
used here
(conjunctions written at the middle or at an end of three adjacent
qubits, in place or not, single-CNOT copies, and exchanges of adjacent
qubits) found no circuit $\LADDER$ with fewer than $5n-10$ CNOTs for
$n=4,\ldots,7$. This bounds neither other cells nor larger $n$. With
unrestricted connectivity, the circuit of Khattar and Gidney uses
fewer CNOTs, because each conjunction can then be a three-CNOT cell.
On a line, only the top cell of our circuit has its workspace between
the two bits it combines.

\end{document}